\documentclass[11pt]{article}
\pdfoutput=1
\usepackage[utf8]{inputenc}
\usepackage{hyperref,dcolumn,bbm,url,booktabs,braket,microtype,aliascnt,mathtools,mathrsfs,etoolbox,cancel,capt-of,algpseudocode,float,newfloat,amsmath,amssymb,color,amsthm,fullpage}
\usepackage[T1]{fontenc}
\usepackage{authblk}
\usepackage[USenglish]{babel}
\usepackage{ marvosym }
\usepackage{tabularx}
\usepackage{array, ltablex, multirow}
\usepackage{fancyvrb}
\usepackage{adjustbox}
\usepackage{subcaption}
\usepackage{hyperref}
\usepackage{enumitem}
\usepackage{amsmath, amssymb, braket, mathrsfs}
\usepackage{physics}
\usepackage[style=numeric-comp,sorting=none,arxiv=abs,eprint=true]{biblatex}
\AtEveryBibitem{%
  \ifboolexpr{
    test {\iffieldundef{doi}}
    and test {\iffieldundef{journal}}
  }{}
  {%
    \clearfield{eprint}
    \clearfield{archivePrefix}
    \clearfield{primaryClass}
    \clearfield{url}
    \clearfield{urldate}
  }
}
\usepackage{graphicx}
\usepackage[margin=1in]{geometry}
\usepackage[percent]{overpic}
\usepackage{tikz}
\usepackage{authblk}
\usepackage{orcidlink}
\usepackage{xcolor}
\newcommand{\E}{\mathbb{E}}
\newcommand{\chimin}{\chi_{\min}}
\newcommand{\Cspread}{C_{\rm spread}}
\newcommand{\Hq}{\mathcal{H}_q}

\usepackage[capitalize,noabbrev]{cleveref}
\usepackage{quantikz}

\newtheorem{theorem}{Theorem}[subsection]

\newaliascnt{lemma}{theorem}
\newtheorem{lemma}[lemma]{Lemma}
\aliascntresetthe{lemma}

\newaliascnt{corollary}{theorem}
\newtheorem{corollary}[corollary]{Corollary}
\aliascntresetthe{corollary}

\newaliascnt{proposition}{theorem}
\newtheorem{proposition}[proposition]{Proposition}
\aliascntresetthe{proposition}

\newaliascnt{definition}{theorem}

\aliascntresetthe{definition}

\newaliascnt{notation}{theorem}

\aliascntresetthe{notation}

\newaliascnt{conjecture}{theorem}

\aliascntresetthe{conjecture}

\newaliascnt{assumption}{theorem}

\aliascntresetthe{assumption}

\newaliascnt{observation}{theorem}

\aliascntresetthe{observation}

\newaliascnt{fact}{theorem}

\aliascntresetthe{fact}

\newaliascnt{remark}{theorem}
\newtheorem{remark}[remark]{Remark}
\aliascntresetthe{remark}

\newaliascnt{claim}{theorem}

\aliascntresetthe{claim}

\newaliascnt{example}{theorem}

\aliascntresetthe{example}

\newaliascnt{problem}{theorem}

\aliascntresetthe{problem}

\newaliascnt{openprob}{theorem}

\aliascntresetthe{openprob}

\newaliascnt{hypothesis}{theorem}

\aliascntresetthe{hypothesis}

\newaliascnt{question}{theorem}

\aliascntresetthe{question}

\newcommand{\sid}[1]{{\color{blue}{\textbf{Sid}:} #1}}

\title{\textbf{Heuristic Quantum Advantage from the Butterfly Effect:}\\[-0.2em]
{\Large\bfseries OTOCs of Charge-Conserving Circuits on a Trapped-Ion Processor}}

\author[1]{Hrant Gharibyan}
\author[1]{Siddharth Hariprakash}
\author[1]{Nicholas E. Sherman}
\author[1]{Cheng-Ju Lin} 
\author[1]{Hovnatan Karapetyan}
\author[1]{Mohammed Zuhair Mullath}
\author[2]{Lukas Broers}
\author[2]{Seiji Yunoki}
\author[1]{Hayk Tepanyan}
\affil[1]{BlueQubit, San Francisco, CA 94105, USA}
\affil[2]{RIKEN Center for Computational Science (R-CCS), Hyogo 650-0047, Japan}

\date{\today}

\begin{document}

\maketitle

\begin{abstract}
Out-of-time-ordered correlators (OTOCs) quantify the quantum butterfly effect, the sensitivity of many-body dynamics to a local perturbation, and are leading candidates for a verifiable quantum advantage. In circuits without conservation laws, however, the butterfly signal decays with depth and falls below $10^{-2}$ by the time classical simulation becomes intractable. Here we show that a $U(1)$ conservation law removes this trade-off. For charge-conserving random circuits we obtain the late-time second- and fourth-order OTOC of every charge sector in closed form from a sector-wise Haar average, and find values of order one away from half filling, with the fourth-order correlator separating into a classical random walk of the charge and a coherent remainder that nearly cancel above half filling. The larger signal makes the protocol about a 1000 times more shot-efficient than without a conservation law, and thereby feasible on trapped-ion processors. We implement it on Helios, Quantinuum's 98-qubit trapped-ion quantum computer, and measure the fourth-order OTOC of a single circuit as a function of the initial charge $q$. This circuit is exactly solvable in its dilute and nearly full sectors, which calibrate a one-parameter error mitigation, and classically challenging in between, where the processor measures the butterfly signal to an accuracy that is beyond the reach of state-of-the-art classical methods, including Pauli-path and tensor-network simulation. Our results identify OTOCs of charge-conserving circuits as a viable path to shot-efficient practical quantum advantage.
\end{abstract}

\pagebreak

\section{Introduction}
\label{sec:intro}

A central goal of quantum computing is to perform a computation that is beyond the reach of classical machines and whose result can nonetheless be checked. Random circuit sampling~\cite{Arute2019,DeCross2025, Sedrakyan2026RCS} meets the first criterion but not the second, since verifying its output requires a classical computation as costly as the simulation itself. Two forms of verifiability have been pursued in response. The first is classical verifiability: the result is hard to find but easy to check on a classical computer. Peaked circuits~\cite{AaronsonZhang2024}, which appear random but concentrate a large part of their output probability on a single bit string known to whoever constructed them, have this property, and have been implemented on a trapped-ion processor~\cite{hqap_2025}.

The second is quantum verifiability: the result cannot be checked classically at scale, but it is the expectation value of an operator and not a sample from a distribution, so that a second quantum processor can reproduce it \cite{Leviatan2026Floquet} and exact numbers can test it wherever they exist. Among such observables, out-of-time-ordered correlators (OTOCs), which quantify how a local perturbation evolved forward and then backward in time disturbs a distant observable~\cite{LarkinOvchinnikov1969,ShenkerStanford2014,MaldacenaShenkerStanford2016}, have emerged as leading candidates~\cite{Abanin2025}. They have been measured with trapped ions and superconducting circuits~\cite{Garttner2017,Landsman2019,Joshi2020,Mi2021}, and their built-in time reversal keeps them sensitive to the details of a circuit at depths where ordinary correlation functions have decayed~\cite{Abanin2025}.

The recent demonstration of this idea on a two-dimensional superconducting processor~\cite{Abanin2025} also exposed its cost. In circuits without conservation laws, the circuit-to-circuit fluctuations that carry the OTOC signal decay with depth, and the fourth-order correlator was measured on 65 qubits at the largest depth for which its interference component remained above $10^{-2}$, with a projected signal-to-noise ratio between 2 and 3. Trapped-ion processors ease this tension between signal and hardness on one side and sharpen it on the other. All-to-all connectivity allows circuits on random regular graphs, for which tensor-network contraction becomes infeasible at shallow depth~\cite{DeCross2025}, and two-qubit gate infidelities below $10^{-3}$~\cite{Ransford:2025ksn} keep echoes of more than a thousand gates measurable. The repetition rate, however, is low: a shot of the circuits studied here takes about $1.7$\,s, so that a data point must be obtained from roughly $10^{3}$ shots and requires a signal of order $10^{-1}$ in the classically hard regime.

In this work, we obtain such a signal from a conservation law. We perform OTOC experiments on circuits that conserve a $U(1)$ charge, using 64 qubits of the 98-qubit trapped-ion processor Helios~\cite{Ransford:2025ksn}, and measure the correlator of a charge-changing perturbation with the local charge density, starting from bit strings of fixed total charge $q$. First, the late-time OTOC no longer vanishes, and we compute it in closed form in every charge sector. Second, a single circuit defines a family of problems indexed by initial charge $q$, trivially simulable at the dilute and nearly full ends and intractable in between, so that the solvable sectors calibrate the hard ones on identical gates. Third, above half filling the fourth-order OTOC is a near-cancellation between a classical and a coherent contribution, each of order one, which is where the approximate classical methods we tested lose accuracy.

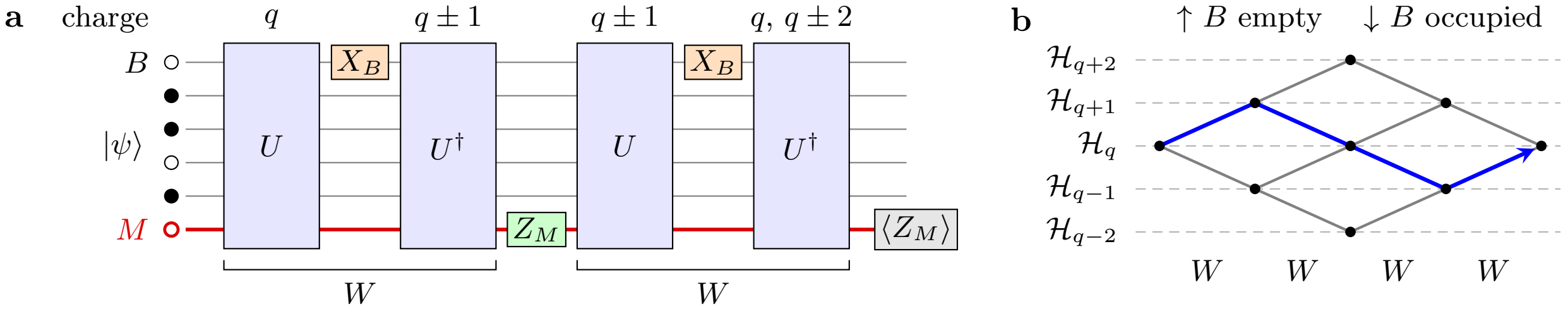
\begin{figure}[t]
\centering
\begin{tikzpicture}[x=1cm,y=1cm,font=\footnotesize,>=stealth]
\node[font=\small\bfseries] at (-1.8,2.2) {a};
\foreach \y/\f in {0/white,0.35/black,0.7/white,1.05/black,1.4/black,1.75/white}{
    \draw[gray] (0,\y) -- (7.55,\y);
    \draw[fill=\f] (-0.15,\y) circle (0.07);
}
\draw[red!85!black,line width=1.1pt] (0,0) -- (7.55,0);
\draw[red!85!black,line width=0.9pt,fill=white] (-0.15,0) circle (0.07);
\node[left] at (-0.25,1.75) {$B$};
\node[left,red!85!black] at (-0.25,0) {$M$};
\node[left] at (-0.3,0.875) {$\ket{\psi}$};
\foreach \x/\lab/\ch in {0.4/U/{q},2.25/U^\dagger/{q\pm1},4.1/U/{q\pm1},5.95/U^\dagger/{q,\,q\pm2}}{
    \draw[fill=blue!10] (\x,-0.2) rectangle ++(1.0,2.15);
    \node at (\x+0.5,0.875) {$\lab$};
    \node at (\x+0.5,2.2) {$\ch$};
}
\node[left] at (-0.25,2.2) {charge};
\foreach \x in {1.825,5.525}{\node[draw,fill=orange!25,inner sep=1.5pt] at (\x,1.75) {$X_B$};}
\node[draw,fill=green!20,inner sep=1.5pt] at (3.675,0) {$Z_M$};
\node[draw,fill=gray!20,inner sep=1.5pt] at (7.65,0) {$\langle Z_M\rangle$};
\foreach \x in {0.4,4.1}{
    \draw (\x,-0.32) -- (\x,-0.42) -- (\x+2.85,-0.42) -- (\x+2.85,-0.32);
    \node[below] at (\x+1.425,-0.42) {$W$};
}
\begin{scope}[shift={(10.2,0.875)}]
\node[font=\small\bfseries] at (-1.45,1.325) {b};
\foreach \s/\lab in {-2/q-2,-1/q-1,0/q,1/q+1,2/q+2}{
    \draw[gray!60,densely dashed] (-0.25,0.45*\s) -- (4.2,0.45*\s);
    \node[left] at (-0.3,0.45*\s) {$\mathcal{H}_{\lab}$};
}
\foreach \a/\b/\c/\d in {0/0/1/1,0/0/1/-1,1/1/2/2,1/1/2/0,1/-1/2/0,1/-1/2/-2,2/2/3/1,2/0/3/1,2/0/3/-1,2/-2/3/-1,3/1/4/0,3/-1/4/0}{
    \draw[gray,thick] (\a,0.45*\b) -- (\c,0.45*\d);
}
\draw[blue,very thick,->] (0,0) -- (1,0.45) -- (2,0) -- (3,-0.45) -- (3.93,-0.03);
\foreach \x/\y in {0/0,1/1,1/-1,2/2,2/0,2/-2,3/1,3/-1,4/0}{\fill (\x,0.45*\y) circle (0.055);}
\foreach \x in {0.5,1.5,2.5,3.5}{\node at (\x,-1.3) {$W$};}
\node at (2.1,1.325) {$\uparrow$ $B$ empty \quad $\downarrow$ $B$ occupied};
\end{scope}
\end{tikzpicture}
\caption{\textbf{OTOCs of a charge-conserving circuit.} \textbf{a,} Circuit that measures $\mathcal{C}^{(4)}$. A bit string $\ket\psi$ with $q$ occupied qubits (filled circles) is evolved by two echoes $W=U^\dagger X_BU$ separated by $Z_M$, after which $Z_M$ is read out. Whether the measured qubit $M$ (red line) starts empty or occupied, $0$ or $1$, sets the sign $z_\psi=\pm1$ that enters the calculation. The unitary $U$ conserves the charge and is the same for every $q$. \textbf{b,} Each factor of $W$ moves the state to a neighboring charge sector, upward if qubit $B$ is empty and downward if it is occupied. The late-time OTOC is a sum over closed walks of the charge, here the six walks that contribute to $\mathcal{C}^{(4)}$, one of them highlighted.}
\label{fig:schematic}
\end{figure}

We consider $N$ qubits with the conserved charge $Q =\sum_i n_i$, where $n_i\equiv\tfrac12(I-Z_i)$ is the occupation of qubit $i$. The Hilbert space splits into sectors $\Hq$ of dimension $D_q=\binom{N}{q}$, and a charge-conserving unitary is block diagonal, $U=\bigoplus_qU_q$. For two distinct qubits $B$ and $M$ we define, in the convention of Ref.~\cite{Abanin2025}, where $\mathcal{C}^{(2)}$ is the standard OTOC and $\mathcal{C}^{(4)}$ the second-order one,
\begin{equation}\label{eq:otoc_def}
    \mathcal{C}^{(2k)}_\rho \;\equiv\; \Tr\bigl[\rho\,(W\,Z_M)^{2k}\bigr], \qquad
    W \;\equiv\; U^\dagger\,X_B\,U ,
\end{equation}
where the butterfly operator $X_B$ changes the charge by $\pm1$, while the measurement operator $Z_M=I-2n_M$ reads the conserved density.

When the initial state is a computational basis state $\ket\psi$ of charge $q$, it is an eigenstate of $Z_M$ with eigenvalue $z_\psi=\pm1$, and \cref{eq:otoc_def} reduces to
\begin{align}
    \mathcal{C}^{(2k)}_\psi &\;=\; z_\psi\,\bra{\psi}(W Z_M)^{2k-1}\,W\ket{\psi} \;\in\;\mathbb{R} \label{eq:eigenstate_reduction}\\
    &\;=\; z_\psi\,\bra{\phi_k}Z_M\ket{\phi_k}, \qquad
    \ket{\phi_k}\;\equiv\;(W Z_M)^{k-1}\,W\ket{\psi}. \label{eq:eigenstate_otoc_verification}
\end{align}
The OTOC is therefore the expectation value of $Z_M$ after $k$ echoes $W$ separated by $Z_M$ (Fig.~\ref{fig:schematic}a), which is measured with a single circuit and without ancilla qubits or interferometric protocols~\cite{SwingleBentsenSchleierSmithHayden2016,YaoGrusdtSwingle2016}. The initial charge enters only through the layer of $X$ gates that prepares $\ket\psi$, but it sets the size of the problem: the sector dimension $D_q$ is small for $q$ near $0$ or $N$ and becomes large in between, for example $D_{32}=\binom{64}{32}\approx1.8\times10^{18}$ for $N=64$.

The effect of the conservation law on the signal can be understood from Fig.~\ref{fig:schematic}b. Without conserved quantities, the late-time OTOC of chaotic dynamics is exponentially small in $N$~\cite{vonKeyserlingkRakovszkyPollmannSondhi2018}, and an experiment must work on a signal that is still decaying. With a conserved charge, each application of $W$ moves the state to a neighboring charge sector, so that the OTOC becomes a sum over closed walks of the charge and remains of order one at late times away from $q=N/2$. At the depth of our experiment, the differences between one circuit and another, and between an exact and an approximate simulation, are of order $10^{-1}$, more than ten times the signal level of Ref.~\cite{Abanin2025}.

OTOCs also connect such demonstrations to applications. Because the evolved quantum butterfly operator $W$ remains sensitive to the microscopic parameters of the dynamics, these parameters can be inferred by comparing measured OTOCs with a quantum simulation, as shown for Hamiltonian learning~\cite{Abanin2025} and for the geometry of molecules probed by nuclear magnetic resonance~\cite{Zhang2025NMR}. This is a path toward practical quantum advantage in the near term. In this work the signal is made strong by a conservation law, which is native to nuclear spins in a strong magnetic field and to many other Hamiltonians of interest, and the all-to-all connectivity of trapped ions accommodates interaction graphs that are not confined to a planar lattice.

\section{Late-time values from a sector-wise Haar average}
\label{sec:theory}

We begin by determining the value that the OTOC approaches at late times. A charge-conserving circuit scrambles within each sector and never between sectors, and we therefore replace $U$ by independent Haar-random blocks $U_q$ and denote by $\E$ the average over them. Deep $U(1)$-symmetric random circuits approach this ensemble~\cite{HearthFlynnChandranLaumann2025,HulseLiuMarvian2024}, as do chaotic $U(1)$-symmetric Hamiltonians through eigenstate thermalization~\cite{FoiniKurchan2019,PappalardiFoiniKurchan2022,HahnLuitzChalker2024}. Writing $X_B=a_B^\dagger+a_B$, each factor $W$ moves the state from sector $s$ to $s+1$ if qubit $B$ is empty in the scrambled state and to $s-1$ if it is occupied. Resolving the identity into sectors between the $2k$ factors of $W$ therefore turns $\mathcal{C}^{(2k)}$ into a sum over closed walks $q=s_0\to s_1\to\dots\to s_{2k}=q$ with unit steps (Fig.~\ref{fig:schematic}b). A walk that visits a sector $n$ times contains $n$ copies of $U_s$ and of $U_s^\dagger$, so that every block is integrated with a Weingarten formula of order at most $k$ (\cref{thm:moment_stated}), and the integrals reduce to the sector averages $\mu_s\equiv1-2s/N$ of $Z_M$ and $\rho_s\equiv s/N$ of $n_B$.

For $k=1$ there are two walks, $q\to q\pm1\to q$, and first moments suffice (\cref{thm:c2_stated}):
\begin{equation}\label{eq:c2_infty_main}
    \E\bigl[\mathcal{C}^{(2)}\bigr] \;=\; z_\psi\,\mathcal{C}^2_\infty, \qquad
    \mathcal{C}^2_\infty \;\equiv\; (1-\rho_q)\,\mu_{q+1}+\rho_q\,\mu_{q-1} \;=\; \mu_q\Bigl(1-\frac{2}{N}\Bigr).
\end{equation}
This is one step of a classical random walk: with probability $1-\rho_q$ qubit $B$ is found empty, the charge increases, and $Z_M$ reads the magnetization $\mu_{q+1}$ of the new sector. The result depends on the initial bit string only through $z_\psi$. For $k=2$ there are six closed walks. Those that turn around in an outer sector $\mathcal{H}_{q\pm2}$ again require only first moments there, whereas those that return to $\Hq$ at the midpoint contain $U_q$ twice, and the second-moment Weingarten formula then generates a state-independent constant in addition to the term linear in $z_\psi$ (\cref{thm:c4_stated,cor:c4_largeDq}):
\begin{align}
    \E\bigl[\mathcal{C}^{(4)}\bigr] &\;=\; g+f\,z_\psi, \label{eq:c4_infty_main}\\
    g &\;=\; \bigl(\mathcal{C}^2_\infty\bigr)^2+O\bigl(D_q^{-2}\bigr), \label{eq:c4_factorization}
\end{align}
where $g$ and $f$ are explicit rational functions of $N$ and $q$. \Cref{eq:c4_factorization} states that the average of the fourth-order correlator over the two values of $z_\psi$ is the square of the second-order one, which is the parameter-free factorization expected for Gaussian eigenstate statistics~\cite{PappalardiFoiniKurchan2022}. The same structure persists at higher orders (\cref{thm:four_moments_stated}): for every $k$,
\begin{equation}\label{eq:two_bits_main}
    \E\bigl[\mathcal{C}^{(2k)}\bigr] \;=\; A_k+B_k\,z_\psi+C_k\,p_\psi+D_k\,z_\psi\,p_\psi ,
\end{equation}
with $p_\psi\equiv\bra\psi n_B\ket\psi$, so that the $D_q$ bit strings of a sector share at most four late-time values. The variance about these values is of order $D_q^{-1}$ at second order (\cref{lem:c2_variance}), and a single deep circuit therefore reproduces the average.

If the state between the two echoes is dephased in the computational basis, $\mathcal{C}^{(4)}$ reduces to the classical concatenation of two second-order echoes, which we refer to as its diagonal part; the remainder, carried by coherences between bit strings, is the off-diagonal part (\cref{app:diag_offdiag}). At large $N$ and fixed filling, with $\mu=1-2q/N$,
\begin{equation}\label{eq:thermo_main}
    \E\bigl[\mathcal{C}^{(4)}\bigr] \;\to\; \mu^2+z_\psi\,\mu\,(1-\mu^2)
    \;=\; \underbrace{z_\psi\,\mu}_{\text{diagonal}}
    \;+\; \underbrace{\mu^2\,(1-z_\psi\,\mu)}_{\text{off-diagonal}} ,
\end{equation}
and the diagonal part is two steps of the charge walk of \cref{eq:c2_infty_main}. On the branch $z_\psi=+1$ studied below, the walk accounts for roughly $80\%$ or more of the correlator below half filling. Above half filling $\mu<0$ and the two parts have opposite signs: for $N=64$ and $q=50$, the closed forms give $-0.53$ and $+0.45$, which sum to $-0.07$. A classical method that follows populations and truncates coherences retains the first number and loses the second. This observation indicates that the band $0.6N\lesssim q\lesssim0.8N$, toward the upper part of which both parts are of order one and largely cancel, is the natural place to look for a quantum advantage (\cref{app:diag_regimes}).

This situation differs from that of Ref.~\cite{Abanin2025}, where an analogous decomposition was made in the basis of Pauli strings. There, the diagonal part, in which the Pauli strings are paired and no interference occurs, is the part that classical Monte Carlo sampling of Pauli paths can reach, whereas the off-diagonal part suffers from a sign problem. The beyond-classical observable was accordingly the off-diagonal remainder, obtained by subtracting from $\mathcal{C}^{(4)}$ its average over random Pauli insertions. In charge-conserving circuits no subtraction is needed in the band $0.6N\lesssim q\lesssim0.8N$: the diagonal and off-diagonal parts are both of order one and of opposite sign, so that the diagonal part alone is a poor approximation to the correlator measured directly. The advantage is therefore stated for $\mathcal{C}^{(4)}$ itself, measured with a single circuit and without additional randomized measurements.

\section{Approach to the late-time values in a 34-qubit circuit}
\label{sec:exact34}\label{sec:circuits}\label{subsec:classical_verification}

\begin{figure}[t]
    \centering
    \includegraphics[width=\linewidth]{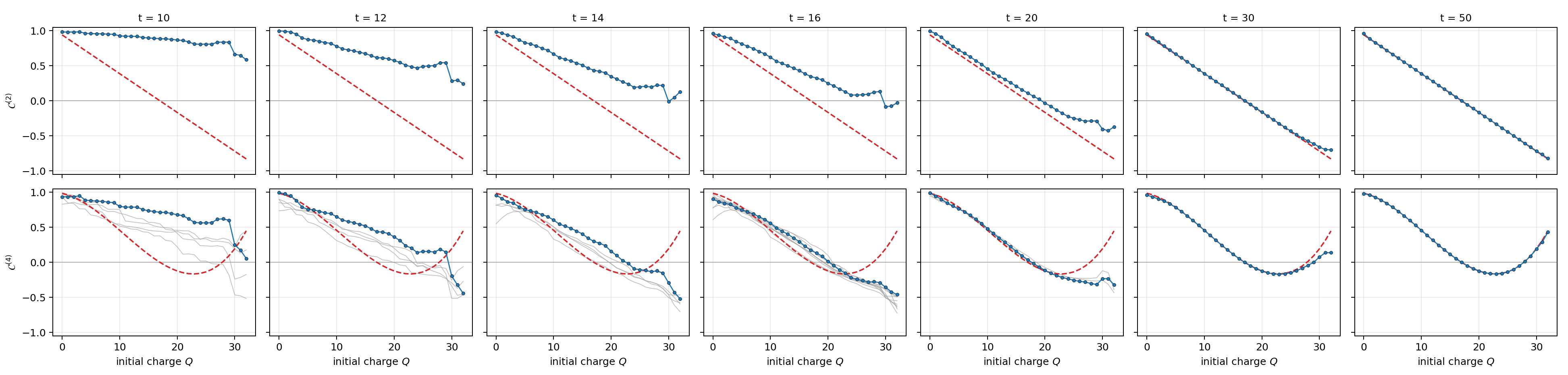}
    \caption[Exact second- and fourth-order OTOCs of a 34-qubit circuit.]{\textbf{Exact second- and fourth-order OTOCs of a 34-qubit circuit.} $\mathcal{C}^{(2)}$ (top row) and $\mathcal{C}^{(4)}$ (bottom row) from exact state-vector simulation of a circuit on $N=34$ qubits, as a function of the initial charge $q$\protect\footnotemark, on the branch $z_\psi=+1$ and for depths from $t=10$ to $t=50$ cycles. Blue circles, gate seed 11685. Grey lines (bottom row, $t\le20$), further gate seeds on the same graph. Dashed red lines, closed-form late-time values of \cref{thm:c2_stated,thm:c4_stated}.}
    \label{fig:n34}\label{fig:thermalization_c4}
\end{figure}
\footnotetext{In some figures and appendices the charge is denoted by the capital letter $Q$; there, $Q$ and $q$ refer to the same quantity.}

We next examine how these values are approached with depth, in the family of circuits used throughout this work and at a size for which both correlators can be computed exactly. The qubits are the vertices of a random 5-regular graph whose edges are colored into five matchings $L_0,\dots,L_4$. One cycle applies a random $R_z$ rotation to every qubit, followed by a two-qubit gate $\mathrm{diag}(e^{i\alpha},\,e^{i\beta}V,\,e^{i\gamma})$ on every edge of $L_{t\bmod5}$, where $V\in\mathrm{U}(2)$ is Haar random on the charge-1 subspace of the two qubits and $\alpha,\beta,\gamma$ are uniform on $[0,2\pi)$. For $N=34$ qubits, where the largest sector has dimension $D_{17}\approx2.3\times10^{9}$, we compute $\mathcal{C}^{(2)}$ and $\mathcal{C}^{(4)}$ by exact state-vector simulation for every initial charge from $q=0$ to $q=32$ and for depths from $t=10$ to $t=50$ cycles (\cref{fig:n34}). As in the experiment below, the charges occupy the $q$ vertices farthest from $M$, such that $z_\psi=+1$; the late-time values of the other branch follow from the particle--hole map $q\to N-q$ (\cref{app:diag_regimes}).

At $t=10$ the second-order correlator still exceeds $0.8$ for all $q\le29$, close to its value of one in the absence of scrambling (\cref{fig:n34}, top row). With increasing depth it approaches the straight line of \cref{eq:c2_infty_main} from above, first in the dilute sectors: at $t=20$ the difference is below $0.08$ for $q\le10$ but $0.45$ at $q=32$, and at $t=50$ the exact values agree with the closed form to within $0.02$ at every charge.

The fourth-order correlator relaxes toward a curve of a different shape (\cref{fig:n34}, bottom row). On this branch, the closed form of \cref{eq:c4_infty_main} crosses zero at half filling, reaches a minimum of $-0.17$ at $q=23\approx2N/3$, and rises again to $+0.45$ at $q=32$. This upturn is produced by the off-diagonal part in \cref{eq:thermo_main}, since the diagonal part decreases monotonically with $q$, and it is the last feature to form: at $t=14$, the depth of the experiment below, $\mathcal{C}^{(4)}$ still decreases monotonically with $q$ and reaches $-0.53$ at $q=32$, one unit below its late-time value. The upturn emerges between $t=20$ and $t=30$, and at $t=50$ the agreement is again within $0.02$ at every charge.

Before the late-time values are reached, the correlator depends on the gate realization. For further gate seeds on the same graph (grey lines in \cref{fig:n34}), $\mathcal{C}^{(4)}$ at fixed charge varies by up to $0.4$ at $t=12$ and by up to $0.3$ at $t=14$. At the depth of our experiment and above half filling, the closed forms are therefore a reference and not a prediction, and $\mathcal{C}^{(4)}$ can be obtained only by simulating the specific circuit. The experiment described next is deliberately placed in this regime.

\section{Fourth-order OTOC of a 64-qubit circuit}
\label{sec:quantum_sim}

The experiment is performed on $N=64$ qubits of Helios, on a random 5-regular graph and with $t=14$ cycles, with $B$ and $M$ placed at the two ends of a graph diameter. For each initial charge $q$, we prepare the bit string in which the charges occupy the $q$ vertices farthest from $M$, such that $z_\psi=+1$, apply the two echoes of \cref{eq:eigenstate_otoc_verification} at $k=2$, and measure all qubits. After removal of the gates that cannot affect the result (\cref{app:lightcone}), the circuit contains 1683 two-qubit $R_{ZZ}$ gates in 147 layers, and it is identical for every $q$ apart from the initial layer of $X$ gates. Every $R_{ZZ}$ gate is pseudo-twirled, and each charge is measured with 600 to 1800 shots, or 17 to 51 minutes of device time (Appendix~C). Outcomes with a charge other than $q$ or $q\pm2$ are certified errors.


\begin{figure}[t]
    \centering
    \includegraphics[width=\textwidth]{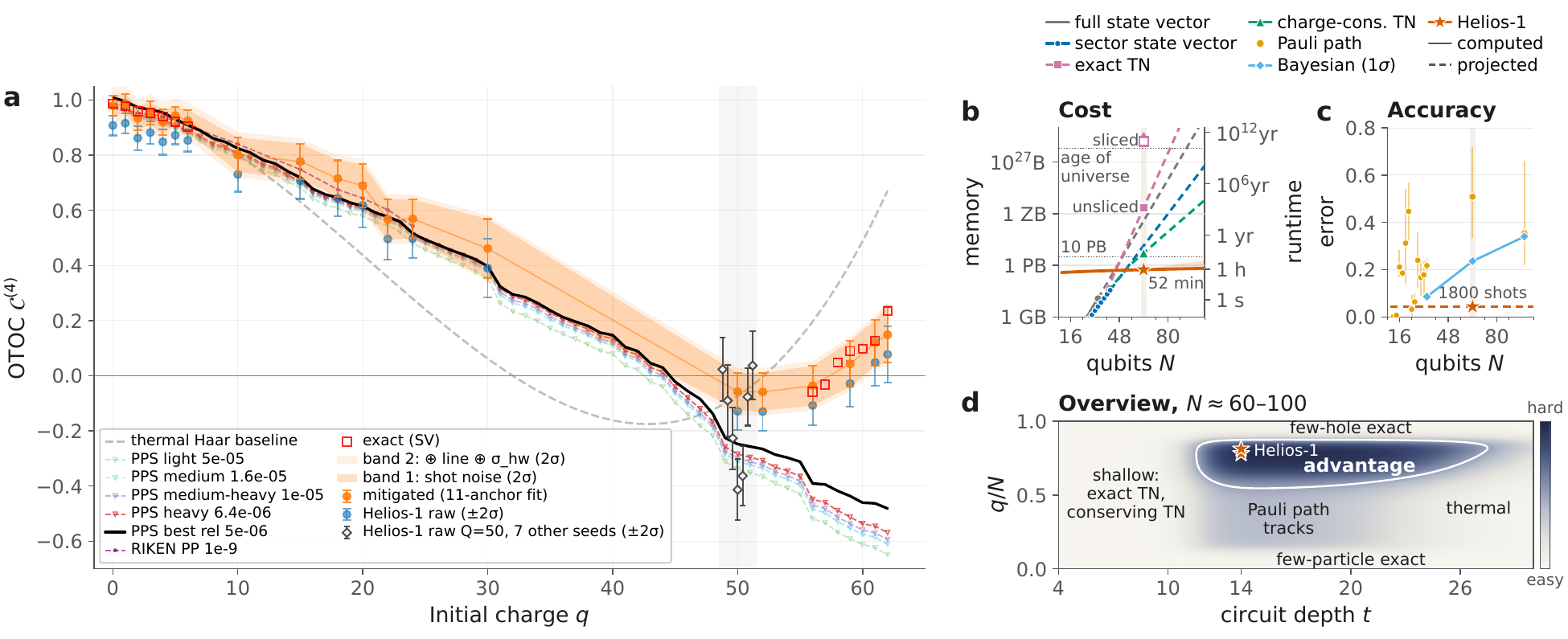}
\caption{\textbf{Fourth-order OTOC of a 64-qubit circuit and the reach of classical simulation.}
(a)~$\mathcal{C}^{(4)}$ of the $N=64$, $t=14$ circuit measured on Helios-1 versus the initial charge $q$: raw and mitigated values, exact values at small and large $q$, and Pauli-path estimates. Grey diamonds: seven other gate seeds at $q=50$, whose spread shows that the value is specific to the circuit.
(b--d)~The classical methods of \cref{tab:classical-methods} versus $N$ at $t=14$, $q/N\approx0.78$: (b)~memory and runtime per OTOC value, (c)~error per value, (d)~schematic map of classical reach for $N\approx60$--$100$. Every classical method either grows exponentially in cost or fails in accuracy inside the advantage region, while the quantum computer resolves each value in about an hour, at a cost and error that grow only slowly with $N$.}
    \label{fig:main}
\end{figure}

The conservation law also supplies the calibration of the experiment. For $q\le6$ and $q\ge56$ the sectors are small enough for exact state-vector simulation, and these charges are measured with the same gates and the same noise as all others. The raw data lie below the exact values by a nearly constant offset, as expected if leakage is the dominant error, and we therefore mitigate with the one-parameter model $\mathcal{C}^{(4)}_{\rm mit}=\mathcal{C}^{(4)}_{\rm raw}+b$. A weighted fit to the eleven charges $q=0$--$6$, $56$, $59$, $61$ and $62$ yields $b=0.071\pm0.007$ with $\chi^2=10.2$ for 10 degrees of freedom, and in a leave-one-out test each exact value lies within $1.7\sigma$ of the prediction obtained from the other ten (\cref{fig:loo}).

The exact values come from a state-vector simulator that stores only
the charge sectors visited by the echo circuit (\cref{app:sector-sv}). Every gate of $U$
conserves the charge and each $X_B$ changes it by one, so the state is
at all times a superposition of components with definite charge
between $q-2$ and $q+2$ (\cref{fig:schematic}a), and the memory is set
by the largest of these sectors, $D_{q+2}$ below half filling and
$D_{q-2}$ above it, and not by $2^N$. At $q=56$ this sector is
$D_{54}=\binom{64}{10}\approx1.5\times10^{11}$, which at 16 bytes per basis state (a single-precision amplitude and its
64-bit index) is $2.4$\,TB; the measured peak of $2.5$\,TB makes it the
largest exact computation in this work. Each further hole multiplies
the dimension by a factor of three to five. At the advantage charge
$q=50$ the largest sector is
$D_{48}=\binom{64}{16}\approx4.9\times10^{14}$, about $8$\,PB in double
precision and $3\times10^{3}$ times the computation at $q=56$. An exact
value there would therefore require a charge-sector simulation at the
scale of the largest state-vector computations performed to date, a
50-qubit register with $1.1\times10^{15}$
amplitudes~\cite{DeRaedt2025JUQCS50}, and three orders of magnitude
beyond those reported here. Besides anchoring the mitigation, the
exact values benchmark the Pauli-path estimates discussed below and
enter the training set of the statistical model of
\cref{sec:bayesian}.

\Cref{fig:main} shows the measured $\mathcal{C}^{(4)}$ as a function of $q$, together with the exact values and with Pauli-path simulation (PPS)~\cite{Mazumder2026, Gharibyan2025PPS, Lin2026PPS} retaining about $10^{9}$ Pauli strings. Three regimes can be distinguished. At small and large $q$ the correlator can be computed exactly. At intermediate $q$, PPS remains accurate. In the band $0.6N\lesssim q\lesssim0.8N$, neither holds. At $q=50$ we measure $\mathcal{C}^{(4)}_{\rm mit}=-0.058\pm0.043$, where the $1\sigma$ uncertainty combines shot noise, the uncertainty of the calibration and the $95\%$ upper limit $\sigma_{\rm hw}\le0.026$ on any additional hardware scatter. The best PPS estimates, $-0.248$ at $q=50$ and $-0.266$ at $q=52$, lie outside the $2\sigma$ hardware intervals by $0.099$ and $0.092$.

PPS evaluates the OTOC in the Heisenberg picture: the measured
operator is expanded in Pauli strings and propagated backward through
the echo circuit, and strings whose coefficient falls below a
threshold are discarded (\cref{app:pps}). The effort is measured by
the number of strings retained, about $10^{9}$ on a single 80\,GB GPU.
It is the strongest classical simulation of this experiment, for three
reasons. First, since this cost does not depend on the sector
dimension, PPS is the only simulation, exact or approximate, that
returns a value for the hardware circuit at every charge. The
tensor-network state of \cref{sec:other_classical} converges at $t=14$
only for $q\le6$ and within five holes of the full edge, where the
state vector is already exact, and exact contraction is infeasible at
this depth. Second, it is accurate where it can be tested and the
diagonal part dominates: against exact values for $N=12$--$34$ and
$t=10$--$20$ it is accurate at all charges for $N\le14$ and $t\le12$
(\cref{fig:pps_vs_exact}). Third, its error has a known origin and
sign. Truncation discards the low-weight strings that carry coherences
between bit strings, so that with growing $N$ and $t$ the estimate
keeps the classical charge walk and loses the off-diagonal part of
\cref{eq:thermo_main}. This is the displacement toward the diagonal
value seen in the band.

The same bias can be measured directly in the late tail of the
circuit, where exact values exist for eight gate seeds
(\cref{fig:pps_vs_exact_N64_T14_Q62}). At $q=62$, PPS with about
$10^{9}$ strings lies below the exact value for every seed, by $0.33$
to $1.15$, and follows the seed dependence only weakly ($r=0.46$): its
estimates span $[-0.74,-0.48]$, the exact values $[-0.34,+0.49]$. At
$q=56$, the exactly solvable charge nearest to the band, it lies below
the exact value for every seed, by $0.04$ to $0.69$ and by $0.34$ on
average ($r=0.67$). More effort helps only slowly. At $q=50$, going
from $8\times10^{6}$ to $1.3\times10^{9}$ strings moves the estimate by
$0.1$, and for $N=34$ runs with up to $1.7\times10^{11}$ strings on the
supercomputer Fugaku~\cite{Broers_2026b,Broers_2026}, about 150 times
more than on a GPU, remain below the exact values by $0.10$ to $0.44$
at $q=28$ and $32$ ($t=16$ and $20$). PPS is thus the best classical
estimate available in the band, and it is not converged there.

As for 34 qubits, the value at $t=14$ is specific to the gate realization. Seven further gate seeds on the same graph give raw values between $-0.41$ and $+0.04$ at $q=50$, a spread an order of magnitude larger than the statistical error of a single point 	(grey diamonds in \cref{fig:main}). The late-time value at this charge, $g+f=-0.07$, is therefore not a substitute for simulating the circuit, although the realization of \cref{fig:main} happens to lie close to it; at $q=62$, where exact values exist, eight seeds range from $-0.34$ to $+0.49$ while the late-time value is $+0.67$. A Bayesian model trained on about $75{,}000$ exact values across system sizes, depths and seeds, and conditioned
on the exact tails of this circuit, predicts $+0.071\pm0.191$ at $q=51$ (\cref{sec:bayesian}), an interval about four
times wider than that of the measurement.

\section{Further classical methods}
\label{sec:classical_sim}\label{sec:other_classical}\label{sec:classical-tns}\label{sec:classical-exact-tn}

\Cref{sec:quantum_sim} compared the measurement with the two classical computations that return values for the hardware circuit: exact charge-sector simulation in the tails and Pauli-path simulation at every charge. Three further routes complete the picture, and \cref{tab:classical-methods} summarizes all of them: an approximate
tensor-network state, exact tensor-network contraction, and statistical extrapolation from exactly solvable instances. The first two cannot reach the hardware circuit in the advantage band, and the third predicts its value there with an uncertainty several times that of the measurement. We state here what each establishes and refer to the appendices for methods and data.

\paragraph{Charge-conserving tensor-network states.}
We simulate the echo circuit with a $U(1)$-symmetric tensor-network
state on a tree, with accuracy controlled by the bond dimension $\chi$
and with the two $X_B$ operators handled by branching into up to four
states of definite charge (\cref{app:tns-method}). Convergence is
judged without a reference solution, from the spread of three
estimators of the OTOC that coincide as $\chi\to\infty$, and
$\chimin(q,t)$ denotes the smallest bond dimension at which this
spread falls below $1\%$. With bond dimensions up to several thousand,
the simulation at $t=14$ converges only for $q\le6$ and within five
holes of the full edge (\cref{app:tns-results}), that is, only where
the state vector is already exact. Beyond this range $\chimin$ grows
by a factor of roughly $2.2$ to $2.5$ per added charge or hole. Extrapolated to
$(q,t)=(20,14)$ it reaches $5\times10^{8}$ to $9\times10^{9}$,
depending on the fit, which a runtime model fitted to single-GPU runs
converts to $50$ to $1300$ years per OTOC value, and the mirror charge
$q=44$ inside the band gives $1.5\times10^{8}$ (\cref{app:tns-extrap}).
These numbers exceed the largest bond dimension that the tree admits,
$\approx2\times10^{6}$, at which the requirement must saturate. At the
advantage charge $q=50$, fourteen holes from the edge, the
extrapolation gives $\approx1.4\times10^{6}$, within a factor of $1.5$
of this ceiling: to the accuracy of the fit, the state cannot be
compressed appreciably below the full bond dimension of the tree.

\paragraph{Exact tensor-network contraction.}
We estimate the cost of contracting the OTOC tensor network of
\cref{eq:otoc_def} exactly, using the hyper-optimized contraction-tree
search of cotengra~\cite{Gray_2021} without performing the
contraction, at two operating points following Ref.~\cite{Abanin2025}
(\cref{app:exact-tn}). At $(q,t)=(20,14)$ the unconstrained optimum
costs $2^{78}\approx3\times10^{23}$ floating-point operations, a few
days on an exascale machine, but its largest intermediate tensor holds
$2^{68}$ elements, about $5\times10^{21}$ bytes or a million times the
memory of the largest existing supercomputer. Slicing the contraction
until every intermediate fits on a single node raises the cost to
$2^{239}\approx10^{72}$ operations. Exact contraction is thus blocked
by memory along the cheapest path and by time along any
memory-feasible path. The obstruction sets in sharply with depth. For
$t\le11$ the sliced cost stays below $2^{70}$ operations at every
charge examined, about twenty minutes at exascale, whereas at $q=20$
it rises from $2^{97}$ at $t=12$ to $2^{239}$ at $t=14$. The late side
behaves the same way: at the advantage instance $q=50$ the
unconstrained optimum again costs $2^{78}$ operations with a
$2^{68}$-element intermediate, and the sliced cost rises from $2^{100}$
at $t=12$ to $2^{225}\approx6\times10^{67}$ at $t=14$. At $t=14$ the
unconstrained cost is $2^{78\pm1}$ for every charge examined, $q\le20$
and $44\le q\le62$, because the charge enters the network only
through the initial layer of $X$ gates and the light-cone
cancellations that follow from it (\cref{app:lightcone}).

\paragraph{Statistical extrapolation from solvable instances.}
The third approach does not simulate the circuit. A two-stage Bayesian
model is trained on about $75{,}000$ exact values of
$\mathcal{C}^{(4)}$ for $N=6$--$200$ and $t=2$--$30$, typically with ten gate
seeds per point (\cref{sec:bayesian}). The first stage extrapolates the depth
dependence in $N$, anchored on the light-cone contact time and on the
closed-form late-time value of \cref{eq:c4_infty_main}. The second
conditions this prediction on the exact values of the given circuit in
its dilute and nearly full sectors. On held-out data the predictive
intervals are calibrated, and conditioning on the tails removes half
of the error variance in the band for $N=28$--$38$. For the hardware
circuit the model predicts $+0.071\pm0.191$ at $q=51$, against
$\pm0.043$ for the measurement at $q=50$. The interval is wide because
the value in the band depends on the gate realization, which the model
sees only through the tails, and the band lies about one correlation
length from the nearest exact charge. The approach weakens with system
size: the solvable tails stay within a few charges of the edges while
the band moves away from them in proportion to $N$, so that for
$N\ge98$ the conditioning no longer narrows the prediction.

\section{Discussion}
\label{sec:discussion}

In circuits without conservation laws, the scrambling that makes OTOCs
hard to simulate also erases their signal~\cite{Abanin2025}. A $U(1)$
conservation law removes this trade-off. The late-time OTOC of every
charge sector is of order one away from half filling, and at the depth
of our experiment the dependence of $\mathcal{C}^{(4)}$ on the gate
realization is of order $10^{-1}$, so that about $10^{3}$ shots per
point suffice. On 64 qubits of Helios, a single circuit supplied both
its own calibration, in the exactly solvable sectors, and a hard
instance: at $q=50$ the best classical simulation available to us lies
outside the $2\sigma$ interval of the measurement.

The advantage we report is heuristic. It rests on the failure of the
classical methods we tested, each for an identifiable reason, and not
on a complexity-theoretic argument. We therefore invite the community
to test other classical approaches on this instance. Its solvable
sectors validate a method before it is applied to the band, and the
value there depends on the gate realization, so that it cannot be
inferred from the ensemble.

We regard this experiment as a stepping stone toward quantum advantage
in problems of independent interest. Because OTOCs remain sensitive to
the microscopic parameters of the dynamics, they can be used to infer
them, as demonstrated for Hamiltonian learning~\cite{Abanin2025} and
for molecular structure in nuclear magnetic
resonance~\cite{Zhang2025NMR}. The conservation law is native to these
problems: the Hamiltonian of nuclear spins in a strong magnetic field
conserves the magnetization along the field, and many Hamiltonians of
interest conserve magnetization or particle number.

Charge-resolved OTOCs are also an instrument for physics. In
high-energy theory OTOCs quantify chaos and the scrambling of
information by black
holes~\cite{ShenkerStanford2014,MaldacenaShenkerStanford2016}; in
condensed matter they describe operator spreading in the presence of
conserved
charges~\cite{RakovszkyPollmannVonKeyserlingk2018,KhemaniVishwanathHuse2018}
and probe eigenstate correlations beyond the standard eigenstate
thermalization hypothesis~\cite{PappalardiFoiniKurchan2022}. Our
closed forms give the late-time reference values for such studies, and
the protocol demonstrated here extends them to sizes beyond exact
simulation.

\section*{Data availability}
The circuits of \cref{fig:n34} ($N = 34$, gate seed 11685, $\mathcal{C}^{(2)}$ and $\mathcal{C}^{(4)}$ at
$t = 10$--$50$) and of \cref{fig:main} (the $N = 64$, $t = 14$ circuit run on Helios-1), for every initial charge $q$,
are available in OpenQASM~2 format at Ref.~\cite{OTOCcircuits2026}, together with the exact values shown in
\cref{fig:n34}.

\section*{Acknowledgment}
 We are grateful to the Quantinuum team---particularly its Startup Partner Program---for sustained support and for facilitating access to the System Model Helios trapped-ion processor. We also thank Salvatore Mandr\`a, Michael Foss-Feig, Steve Shenker and John Preskill for valuable discussions and feedback. 
This work at RIKEN was supported by JST COI-NEXT (Grant No.~JPMJPF2221), the COE research grant in computational science from Hyogo Prefecture and Kobe City through the Foundation for Computational Science, and the RIKEN TRIP initiative (RIKEN Quantum).  
The majority of the discoveries and of the implementation in this work is due to AI agents: most of the design, coding, mathematical proofs and writing was carried out by Claude Code, an AI agent developed by Anthropic.

\clearpage

\printbibliography

\clearpage

\tableofcontents

\clearpage

\appendix

\appendix
\newaliascnt{appendix}{section}
\crefname{appendix}{Appendix}{Appendices}
\Crefname{appendix}{Appendix}{Appendices}
\makeatletter
\let\oldsection\section
\renewcommand{\section}[1]{%
  \refstepcounter{appendix}%
  \oldsection*{Appendix \thesection.\quad #1}%
  \addcontentsline{toc}{section}{Appendix \thesection.\quad #1}%
}
\makeatother

\section{Exact thermal values for OTOCs of charge-conserving circuits}
\label{app:theory}

This appendix collects the rigorous statements, hypotheses, and proofs underlying the predictions of \cref{sec:theory}, generalized from $Z_M$-eigenstate initializations to arbitrary mixed states $\rho$ supported on a fixed charge sector $\Hq$.  \Cref{app:notation} fixes notation.  \Cref{app:thm_statements} states the four main theorems for mixed states, together with corollaries specializing to $Z_M$-eigenstates (recovering and extending the main-text results \cref{eq:c2_infty_main,eq:c4_infty_main,eq:two_bits_main}) and to the infinite-temperature state $I_q / D_q$.  \Cref{app:proofs} contains the detailed proofs.  \Cref{app:infinite_temp} collects the infinite-temperature specializations and discusses their consistency with prior sector-resolved calculations.

\subsection{Notation and setup}
\label{app:notation}

We fix notation used throughout this appendix.

\begin{enumerate}

\item \textbf{Hilbert space, charge, and sectors.}  For a fixed integer $N \geq 2$, let $\mathcal{H} = (\mathbb{C}^2)^{\otimes N}$ and let $\{\ket{x}\}_{x \in \{0,1\}^N}$ denote the computational basis, with $Z_i \ket{x} = (-1)^{x_i}\ket{x}$ and site-$i$ occupation operator
\begin{equation}\label{eq:app_n_def}
    n_i \equiv \tfrac{1}{2}(I - Z_i), \qquad n_i\ket{x} = x_i\ket{x}.
\end{equation}
We say that site $i$ is \emph{occupied} in $\ket{x}$ when $x_i = 1$.  The total charge
\begin{equation}\label{eq:app_Q_def}
    Q \equiv \sum_{i=1}^N n_i
\end{equation}
has integer spectrum $\{0, 1, \ldots, N\}$ and induces the orthogonal decomposition
\begin{equation}\label{eq:app_sector_decomp}
    \mathcal{H} = \bigoplus_{q=0}^N \Hq, \qquad \Hq \equiv \mathrm{span}\bigl\{\ket{x} : |x| = q\bigr\}, \qquad \dim \Hq = D_q \equiv \binom{N}{q},
\end{equation}
where $|x| \equiv \sum_i x_i$ is the Hamming weight.  Let $\Pi_q$ denote the orthogonal projector onto $\Hq$, and for any operator $A$ on $\mathcal{H}$ write $\Tr_q(A) \equiv \Tr(\Pi_q A \Pi_q)$ for its sector-restricted trace.  We refer to the resolution of identity
\begin{equation}\label{eq:app_sector_resolution}
    I \;=\; \sum_{q=0}^N \Pi_q
\end{equation}
as the \emph{sector resolution}; inserting it between operators isolates contributions by intermediate charge sector and is the basic tool of the trajectory expansions used in \cref{app:proof_c4,app:proof_moment}.

\item \textbf{Charge-conserving unitaries.}  A unitary $U \in \mathcal{U}(2^N)$ is \emph{charge-conserving} if $[U, Q] = 0$, equivalently
\begin{equation}\label{eq:app_block_diag}
    U = \bigoplus_{q=0}^N U_q, \qquad U_q \equiv \Pi_q U \Pi_q \in \mathcal{U}(D_q).
\end{equation}
The charge-conserving subgroup $\mathcal{G} \equiv \prod_{q=0}^N \mathcal{U}(D_q) \subset \mathcal{U}(2^N)$ carries its product Haar measure.  We write $\E[\,\cdot\,]$ for the expectation under a specified ensemble on the block sequence $(U_0, U_1, \ldots, U_N)$.

\item \textbf{Butterfly and measurement operators.}  We fix two distinct sites $B \neq M$ in $\{1, \ldots, N\}$ and work with the single-site Pauli operators $X_B$ (butterfly / perturbation) and $Z_M$ (measurement), together with the site-$B$ occupation projectors
\begin{equation}\label{eq:app_PB_def}
    P_B \equiv n_B, \qquad \bar{P}_B \equiv I - n_B, \qquad P_B + \bar{P}_B = I, \qquad P_B\, \bar{P}_B = 0.
\end{equation}
Decomposing $X_B$ into local raising and lowering parts,
\begin{equation}\label{eq:app_aB_def}
    X_B = a_B^\dagger + a_B, \qquad a_B^\dagger \equiv \ket{1}\!\bra{0}_B \otimes I_{\bar B}, \qquad a_B \equiv \ket{0}\!\bra{1}_B \otimes I_{\bar B},
\end{equation}
so that $a_B^\dagger$ takes $\Hq \to \mathcal{H}_{q+1}$, $a_B$ takes $\Hq \to \mathcal{H}_{q-1}$, and
\begin{equation}\label{eq:app_aB_relations}
    a_B^\dagger a_B = P_B, \qquad a_B a_B^\dagger = \bar{P}_B, \qquad a_B^\dagger = a_B^\dagger \bar{P}_B = P_B a_B^\dagger, \qquad a_B = a_B P_B = \bar{P}_B a_B.
\end{equation}
Because $B \neq M$, all pairings of $X_B, P_B, \bar{P}_B$ with $Z_M$ commute,
\begin{equation}\label{eq:app_commutations}
    [X_B, Z_M] = 0, \qquad [P_B, Z_M] = 0, \qquad [\bar{P}_B, Z_M] = 0,
\end{equation}
and $X_B$ conjugates the local algebra by
\begin{equation}\label{eq:app_XB_conjugation}
    X_B^2 = I, \qquad X_B Z_M X_B = Z_M, \qquad X_B P_B X_B = \bar{P}_B, \qquad X_B \bar{P}_B X_B = P_B.
\end{equation}
Of the four operators $X_B, Z_M, P_B, \bar{P}_B$, only $X_B$ fails to commute with $Q$; it shifts charge by $\pm 1$.  The relations \cref{eq:app_aB_relations,eq:app_commutations,eq:app_XB_conjugation} are used repeatedly in \cref{app:proofs}.

\item \textbf{Initial state and state moments.}  The initial state is an arbitrary density operator $\rho$ supported on a fixed charge sector $\Hq$: $\rho \geq 0$, $\Tr\rho = 1$, and $\rho = \Pi_q \rho \Pi_q$.  The pure-state case $\rho = \ket{\psi}\!\bra{\psi}$ with $\ket{\psi} \in \Hq$ is included as a special case.  Three state moments play a distinguished role,
\begin{equation}\label{eq:app_state_moments}
    z_\rho \equiv \Tr[\rho\, Z_M], \qquad p_\rho \equiv \Tr[\rho\, P_B], \qquad r_\rho \equiv \Tr[\rho\, Z_M P_B],
\end{equation}
alongside the trivial moment $\Tr\rho = 1$.  Since $[Z_M, P_B] = 0$ the product $Z_M P_B$ is Hermitian, and all three moments are real, with ranges
\begin{equation}\label{eq:app_moment_ranges}
    z_\rho \in [-1, 1], \qquad p_\rho \in [0, 1], \qquad r_\rho \in [-p_\rho,\, p_\rho] \subset [-1, 1].
\end{equation}
(The bound $|r_\rho| \leq p_\rho$ follows from $r_\rho = \Tr\bigl[(P_B \rho P_B)\, Z_M\bigr]$, $P_B \rho P_B \geq 0$ with trace $p_\rho$, and $\|Z_M\|_\infty = 1$.)  Two families of states within this framework are distinguished:

\begin{itemize}
\item[(a)] \emph{Pure $Z_M$-eigenstates.}  If $\ket{\psi} \in \Hq$ satisfies $Z_M\ket{\psi} = z_\psi \ket{\psi}$ with $z_\psi \in \{+1, -1\}$, then $z_\rho = z_\psi$ and, using $[Z_M, P_B] = 0$,
\begin{equation}\label{eq:app_eigenstate_r}
    r_\rho = \bra{\psi}Z_M P_B\ket{\psi} = z_\psi\, \bra{\psi}P_B\ket{\psi} = z_\psi\, p_\rho,
\end{equation}
so $r_\rho$ is not an independent moment: the triple $(z_\rho, p_\rho, r_\rho)$ is determined by the pair $(z_\psi, p_\rho) \in \{\pm 1\} \times [0, 1]$.  In general $p_\rho$ is not a bit --- an $M$-eigenstate fixes only the occupation of site $M$, leaving $B$ (and the other $N-2$ sites) arbitrary.  Within this class, the canonical representatives are the \emph{computational basis states} $\ket{x} \in \Hq$, which are joint eigenstates of every $n_i$: for such states $p_\rho = p_\psi \in \{0, 1\}$ and $r_\rho = z_\psi p_\psi \in \{-1, 0, +1\}$, and the pair $(z_\psi, p_\psi)$ takes at most four distinct values over $\Hq$.  These states are the ones prepared in the protocol of \cref{sec:quantum_sim}.

\item[(b)] \emph{Sector infinite-temperature state.}  For $\rho = I_q / D_q$ (the maximally mixed state on $\Hq$),
\begin{equation}\label{eq:app_infinite_moments}
    z_{I_q/D_q} = \mu_q, \qquad p_{I_q/D_q} = \rho_q, \qquad r_{I_q/D_q} = \frac{\Tr_q(Z_M P_B)}{D_q} = \frac{q(N - 2q + 1)}{N(N-1)},
\end{equation}
with $\mu_q \equiv 1 - 2q/N$ and $\rho_q \equiv q/N$ (cf.\ \cref{eq:app_sector_scalars} below).  Unlike case (a), the three moments do not satisfy the eigenstate factorization
$r_\rho = z_\rho\, p_\rho$ (see \cref{lem:infinite_moments}).
\end{itemize}

\item \textbf{OTOC and echoed correlator.}  The $2k$-th order out-of-time-ordered correlator in state $\rho$ is
\begin{equation}\label{eq:app_otoc_def}
    \mathcal{C}^{(2k)}_\rho \equiv \Tr\bigl[\rho\, (W Z_M)^{2k}\bigr], \qquad W \equiv U^\dagger X_B U.
\end{equation}
The Heisenberg-evolved butterfly $W$ is Hermitian, $W^\dagger = W$, but does not commute with $Q$; the string $(W Z_M)^{2k}$ is generically non-Hermitian, and $\mathcal{C}^{(2k)}_\rho$ is a complex scalar.  Introducing the Hermitian operator
\begin{equation}\label{eq:app_Ok_def}
    \mathcal{O}_k \equiv \underbrace{W\, Z_M\, W\, Z_M \cdots W\, Z_M\, W}_{2k\ \text{factors of } W,\ 2k-1\ \text{factors of } Z_M},
\end{equation}
the identity $(W Z_M)^{2k} = \mathcal{O}_k\, Z_M$ yields the reformulation
\begin{equation}\label{eq:app_identity}
    \mathcal{C}^{(2k)}_\rho = \Tr\bigl[\rho\, \mathcal{O}_k\, Z_M\bigr].
\end{equation}
For a pure $Z_M$-eigenstate $\rho = \ket{\psi}\!\bra{\psi}$ with eigenvalue $z_\psi \in \{\pm 1\}$, the rightmost $Z_M$ collapses to a scalar:
\begin{equation}\label{eq:app_eigenstate_reduction}
    \mathcal{C}^{(2k)}_\rho = z_\psi\, \bra{\psi}\mathcal{O}_k\ket{\psi} \in \mathbb{R}.
\end{equation}
As the expectation of a Hermitian operator in a pure state, $\mathcal{C}^{(2k)}_\rho$ is real, which underlies the single-circuit readout scheme of \cref{sec:quantum_sim}.

\item \textbf{Ensembles and sector designs.}  Let $\nu$ be a probability measure on $\mathcal{G}$.  We say $\nu$ is a \emph{sector-wise $t$-design with independent marginals} if
\begin{enumerate}[label=(\roman*)]
    \item the blocks $(U_0, U_1, \ldots, U_N)$ are statistically independent under $\nu$; and
    \item each marginal $\nu_q$ on $\mathcal{U}(D_q)$ is a $t$-design, i.e.\ $\E_{U \sim \nu_q}\bigl[U^{\otimes t} \otimes (U^*)^{\otimes t}\bigr]$ agrees with the corresponding integral under the Haar measure on $\mathcal{U}(D_q)$.
\end{enumerate}
The product Haar measure on $\mathcal{G}$ is a sector-wise $t$-design for every $t$ and serves as the reference ensemble.

\emph{Edge-sector convention.}  Sectors $\mathcal{H}_s$ with $s \notin \{0, 1, \ldots, N\}$
do not exist. Whenever a trajectory expansion in this appendix formally references such a
sector, the corresponding term has no state to sum over and is absent from the expansion, so
we set its contribution to zero before any Haar averaging. Near the extreme edges $q = 0$ and
$q = N$ this exclusion coincides with the vanishing of an explicit prefactor, $\rho_q$ at
$q = 0$ and $1 - \rho_q$ at $q = N$. At the inner edges $q = 1$ and $q = N - 1$, where a
distance-two sector $\mathcal{H}_{q \mp 2}$ is referenced at fourth order, the closed-form
prefactor instead reduces to an indeterminate value; there the term is excluded
combinatorially rather than by a limit. In every case the exclusion is unambiguous, and edge
sectors require no limiting procedure.
\end{enumerate}

\medskip

Finally, throughout the appendix we use the sector-indexed scalars
\begin{equation}\label{eq:app_sector_scalars}
    \rho_s \equiv \frac{s}{N} = \frac{\Tr_s(P_B)}{D_s}, \qquad \mu_s \equiv 1 - \frac{2s}{N} = \frac{\Tr_s(Z_M)}{D_s}, \qquad 0 \leq s \leq N,
\end{equation}
i.e.\ the normalized occupation of any single site and the per-state trace of $Z_M$ within sector $s$.  Both expressions are independent of the choice of site by the permutation symmetry of $\Hq$, which is why we suppress the site label.  The subscripted scalar $\rho_s \in \mathbb{R}$ (indexed by an integer $s$) is distinct from the unsubscripted density operator $\rho$ (an operator on $\Hq$); the subscript disambiguates.

\subsection{Theorem statements}
\label{app:thm_statements}

We state the main results for arbitrary mixed states $\rho$ supported on $\Hq$.  The two closed-form thermal-value results --- at second order (\cref{thm:c2_stated}) and fourth order (\cref{thm:c4_stated}) --- are followed by a combinatorial moment-order bound (\cref{thm:moment_stated}) that identifies the design order required at each sector for general $k$. The structural four-moments theorem (\cref{thm:four_moments_stated}) characterizes the state-dependence pattern at all $k$ simultaneously. All proofs for these results are given in \cref{app:proofs}. Specializations to the sector infinite-temperature state $\rho = I_q / D_q$ are collected separately in \cref{app:infinite_temp}.

\begin{theorem}[$\mathcal{C}^{(2)}_\rho$ thermal value]\label{thm:c2_stated}
Fix $0 \leq q \leq N$.  Suppose that, under the ensemble $\nu$, the blocks $U_{q-1}, U_q, U_{q+1}$ are jointly independent with each a $1$-design on its unitary group (nonexistent neighbor blocks at the edges are dropped from this condition per the convention of item~6 in \cref{app:notation}).  Let $\rho$ be any density operator supported on $\Hq$ with $\Tr\rho = 1$.  Then
\begin{equation}\label{eq:c2_exact_stated}
    \E\bigl[\mathcal{C}^{(2)}_\rho\bigr] \;=\; z_\rho\,\cdot\,\mathcal{C}^2_\infty, \qquad \mathcal{C}^2_\infty \;\equiv\; (1 - \rho_q)\,\mu_{q+1} \;+\; \rho_q\,\mu_{q-1} \;=\; 1 - \frac{2q}{N} - \frac{2}{N} + \frac{4q}{N^2}.
\end{equation}
\end{theorem}
\begin{proof}
    See \cref{app:proof_c2}
\end{proof}

The $1$-design hypothesis is weaker than full Haar randomness: any ensemble satisfying the theorem's hypothesis (joint independence of $U_{q-1}, U_q, U_{q+1}$ with each block an exact $1$-design on its unitary group) reproduces $\mathcal{C}^2_\infty$ exactly.  Universal $U(1)$-preserving random circuits converge to approximate sector-wise $k$-designs in depth polynomial in system size, bounded below by the diffusion scale $\tau \gtrsim k L^2 \ln L$ set by charge hydrodynamics~\cite{HearthFlynnChandranLaumann2025}; the asymptotically achievable design order under symmetry constraints is characterized algebraically in~\cite{HulseLiuMarvian2024}.  Chaotic $U(1)$-symmetric Hamiltonian evolution past the Thouless time plays an analogous role, with ETH applied within each charge sector (formalized via microcanonical projections in~\cite{PappalardiFoiniKurchan2024}) supplying the residual randomness needed for the first sector moment of $Z_M$ to saturate to $\mu_{q\pm 1}$.

Specializing to pure $Z_M$-eigenstate initializations --- in particular, to the computational basis states prepared in the experimental protocol of \cref{sec:quantum_sim} --- \cref{thm:c2_stated} reduces to the following.

\begin{corollary}[Pure $Z_M$-eigenstate initialization]\label{cor:c2_eigen}
Under the hypotheses of \cref{thm:c2_stated}, if $\rho = \ketbra{\psi}$ for a pure $Z_M$-eigenstate $\ket{\psi} \in \Hq$ with eigenvalue $z_\psi \in \{+1, -1\}$, then
\begin{equation}\label{eq:c2_corollary}
    \E\bigl[\mathcal{C}^{(2)}\bigr] \;=\; z_\psi\,\cdot\,\mathcal{C}^2_\infty \;\in\; \{+\mathcal{C}^2_\infty,\, -\mathcal{C}^2_\infty\},
\end{equation}
with branch $z_\psi = +1$ (resp.\ $z_\psi = -1$) corresponding to site $M$ being unoccupied (resp.\ occupied) in $\ket{\psi}$.  Moreover, by \cref{eq:app_eigenstate_reduction} at $k = 1$,
\begin{equation}\label{eq:c2_echo_single_circuit}
    \mathcal{C}^{(2)} \;=\; z_\psi\,\bra{\phi_1}\,Z_M\,\ket{\phi_1}, \qquad \ket{\phi_1} \;\equiv\; W\ket{\psi},
\end{equation}
which reduces the two-point OTOC to the expectation of a single-site Pauli observable in the echoed state $\ket{\phi_1}$.
\end{corollary}


A sector-wise $1$-design is the minimal dynamical input that \cref{thm:c2_stated} requires, and reduces the averaged OTOC to the single state moment $z_\rho$ scaled by an $(N, q)$-dependent prefactor.  At fourth order the second Haar moment of $U_q$ enters, producing a $\rho$-independent constant term alongside the $z_\rho$-linear piece and yielding the closed form below.

\begin{theorem}[$\mathcal{C}^{(4)}_\rho$ thermal value]\label{thm:c4_stated}
Fix $0 \leq q \leq N$.  Suppose that, under the ensemble $\nu$, the five blocks $U_{q-2}, U_{q-1}, U_q, U_{q+1}, U_{q+2}$ are jointly independent, with $U_{q-1}, U_q, U_{q+1}$ each an exact $2$-design and $U_{q-2}, U_{q+2}$ each an exact $1$-design on their respective unitary groups (nonexistent neighbor blocks at the edges are dropped from this condition per the convention of item~6 in \cref{app:notation}).  Let $\rho$ be any density operator supported on $\Hq$ with $\Tr\rho = 1$.  Then
\begin{equation}\label{eq:c4_exact_stated}
    \E\bigl[\mathcal{C}^{(4)}_\rho\bigr] \;=\; g \;+\; f\, z_\rho,
\end{equation}
where we have defined
\begin{align}
    f &\equiv w_{q+2}\,\mu_{q+2} \;+\; w_{q-2}\,\mu_{q-2} \;+\; \frac{\mu_q\bigl(w_q\, D_q^2 - S\bigr)}{D_q^2 - 1}, \label{eq:f2_def} \\
    g &\equiv \frac{S - w_q}{D_q^2 - 1}. \label{eq:g2_def}
\end{align}
The sector weights $w_{q-2}, w_q, w_{q+2}$ and the second-moment scalar $S$ are explicit functions of $(N, q)$ derived in \cref{app:proof_c4}. 
\end{theorem}
\begin{proof}
    See \cref{app:proof_c4}
\end{proof}


Specializing \cref{thm:c4_stated} to pure $Z_M$-eigenstate initializations collapses the single-moment dependence on $z_\rho$ to a binary branch selection $z_\psi \in \{\pm 1\}$, with the two branches generically distinct.

\begin{corollary}[Pure $Z_M$-eigenstate initialization]\label{cor:c4_eigen_exact}
Under the hypotheses of \cref{thm:c4_stated}, if $\rho = \ketbra{\psi}$ for a pure $Z_M$-eigenstate $\ket{\psi} \in \Hq$ with eigenvalue $z_\psi \in \{+1, -1\}$, then
\begin{equation}\label{eq:c4_eigen_branches}
    \E\bigl[\mathcal{C}^{(4)}\bigr] \;=\; g \;+\; f\,z_\psi \;\in\; \{g + f,\; g - f\},
\end{equation}
with $f, g$ as in \cref{eq:f2_def,eq:g2_def}.
\end{corollary}

This is \cref{thm:c4_stated} evaluated at $z_\rho = \pm 1$, giving the two branch values
$g \pm f$ of the main-text form \cref{eq:c4_infty_main}, with $g$ the branch average and $f$ the
branch half-difference. The absence of a sign-flip symmetry between the two branches, i.e.\
$g \neq 0$, is the central new feature at fourth order. At $k = 1$ the two branches
$\pm \mathcal{C}^2_\infty$ share a common magnitude and the single bit $z_\psi$ determines only
the sign of $\E[\mathcal{C}^{(2)}]$. At $k = 2$ the branch magnitudes $|g + f|$ and $|g - f|$ are
generically unequal, so the same bit $z_\psi$ now imprints onto both the sign and the magnitude
of $\E[\mathcal{C}^{(4)}]$. One bit of initial-state information survives at both orders, but the
fourth-order signal carries it in a strictly richer form.

\begin{corollary}[Large-$D_q$ factorization of the branch average]\label{cor:c4_largeDq}
Under the hypotheses of \cref{thm:c4_stated}, the coefficients $g$ and $f$ admit the large-$D_q$ expansions
\begin{align}
    g &\;=\; (\mathcal{C}^2_\infty)^2 \;+\; O(D_q^{-2}), \label{eq:c4_g2_asymptotic} \\
    f &\;=\; \bar{\mu} \;-\; \mu_q\,(\mathcal{C}^2_\infty)^2 \;+\; O(D_q^{-2}), \label{eq:c4_f2_asymptotic}
\end{align}
where $\bar{\mu} \equiv w_{q-2}\,\mu_{q-2} + w_q\,\mu_q + w_{q+2}\,\mu_{q+2}$ is the trajectory-weighted average of $\mu_{s_2}$ over the three allowed midpoint sectors $s_2 \in \{q-2, q, q+2\}$.  For a pure $Z_M$-eigenstate $\rho = \ketbra{\psi}$ with $z_\psi \in \{+1, -1\}$, the branch average and branch difference are
\begin{align}
    \tfrac{1}{2}\Bigl(\E\bigl[\mathcal{C}^{(4)}\bigr]\big|_{z_\psi = +1} \;+\; \E\bigl[\mathcal{C}^{(4)}\bigr]\big|_{z_\psi = -1}\Bigr) &\;=\; (\mathcal{C}^2_\infty)^2 \;+\; O(D_q^{-2}), \label{eq:c4_sum} \\
    \tfrac{1}{2}\Bigl(\E\bigl[\mathcal{C}^{(4)}\bigr]\big|_{z_\psi = +1} \;-\; \E\bigl[\mathcal{C}^{(4)}\bigr]\big|_{z_\psi = -1}\Bigr) &\;=\; \bar{\mu} \;-\; \mu_q\,(\mathcal{C}^2_\infty)^2 \;+\; O(D_q^{-2}). \label{eq:c4_diff}
\end{align}
\end{corollary}
\begin{proof}
See \cref{app:proof_c4_cor}.
\end{proof}

The closed forms of \cref{thm:c2_stated,thm:c4_stated} are ensemble averages, yet the
classical verification of \cref{subsec:classical_verification} and the hardware protocol
of \cref{sec:quantum_sim} each read them off from a single scrambling realization. This is
legitimate only if the OTOC self-averages, that is, if its fluctuations about the ensemble
mean vanish as the sector grows. The following lemma establishes this at second order, at the
same $2$-design level already assumed at fourth order.

\begin{lemma}[Self-averaging of $\mathcal{C}^{(2)}$]\label{lem:c2_variance}
Fix $0 \leq q \leq N$ and a pure $Z_M$-eigenstate $\ket{\psi} \in \Hq$. Under the hypotheses
of \cref{thm:c4_stated} --- joint independence of $U_{q-1}, U_q, U_{q+1}$ with each an exact
sector-wise $2$-design --- the second-order OTOC concentrates about its mean,
\begin{equation}\label{eq:c2_variance}
    \mathrm{Var}\bigl[\mathcal{C}^{(2)}_\psi\bigr] \;=\; O(D_q^{-1}).
\end{equation}
\end{lemma}
\begin{proof}
See \cref{app:proof_c2_variance}.
\end{proof}

A single realization therefore reproduces $\E[\mathcal{C}^{(2)}_\psi] = z_\psi\,\mathcal{C}^2_\infty$
up to fluctuations of relative order $D_q^{-1/2}$, which at half filling is exponentially
small in $N$. The analogous statement at order $k$
controls the $2k$-th sector moment and hence requires a sector-wise $2k$-design. We establish the explicit rate only at $k = 1$.


\cref{thm:c2_stated} requires only the first Haar moment of each involved sector; \cref{thm:c4_stated} requires the second moment of $U_q, U_{q \pm 1}$ alongside the first moment of $U_{q \pm 2}$.  These cases sit within a general --- and sharp --- combinatorial bound on which sectors enter at each order $k$ and at what moment.

\begin{proposition}[Sector moment orders]\label{thm:moment_stated}
In the expansion of $\E[\mathcal{C}^{(2k)}_\rho]$ for $\rho$ supported on $\Hq$, only sector unitaries $U_{q+j}$ with $|j| \leq k$ enter, and each such $U_{q+j}$ appears at a Haar moment of order at most
\begin{equation}\label{eq:moment_bound}
    t_k(j) \;=\; \begin{cases}
        k & j = 0, \\
        k - |j| + 1 & 1 \leq |j| \leq k.
    \end{cases}
\end{equation}
Consequently, evaluation of $\E[\mathcal{C}^{(2k)}_\rho]$ requires joint independence of the blocks $U_{q+j}$, $|j| \leq k$, with each $U_{q+j}$ an exact $t_k(j)$-design on its unitary group.
\end{proposition}

\begin{proof}
See \cref{app:proof_moment}.
\end{proof}

\cref{thm:moment_stated} is purely combinatorial and characterizes which sector moments the Haar integrand depends on at order $k$. The following theorem uses this result to show that the averaged OTOC $\E[\mathcal{C}^{(2k)}_\rho]$ is an affine function of at most four specific state moments of $\rho$, and on pure computational basis states this collapses to a function of two classical bits.

\begin{theorem}[Four-moments theorem]\label{thm:four_moments_stated}
Fix $0 \leq q \leq N$ and $k \geq 1$.  Suppose that, under the ensemble $\nu$, the blocks $\{U_{q+j} : |j| \leq k\}$ are jointly independent, with each $U_{q+j}$ an exact $t_k(j)$-design on its unitary group, where $t_k(j)$ is the moment order of \cref{thm:moment_stated} (nonexistent neighbor blocks at the edges are dropped from this condition per the convention of item~6 in \cref{app:notation}).  Then for every density operator $\rho$ supported on $\Hq$ with $\Tr\rho = 1$,
\begin{equation}\label{eq:four_moments_stated}
    \E\bigl[\mathcal{C}^{(2k)}_\rho\bigr] \;=\; A_k \;+\; B_k\,z_\rho \;+\; C_k\,p_\rho \;+\; D_k\,r_\rho,
\end{equation}
with real scalar coefficients $A_k, B_k, C_k, D_k$ depending on $(N, q, k)$ and on $\nu$.
\end{theorem}

\begin{proof}
    See \cref{app:proof_four_moments}.
\end{proof}

The structural content of the theorem is that the four state moments $(1, z_\rho, p_\rho, r_\rho)$ exhaust the dependence of $\E[\mathcal{C}^{(2k)}_\rho]$ on the initial state, regardless of $k$.  This collapse has a clean physical origin: $B$ and $M$ are the only sites where local operators appear in the OTOC (the butterfly $X_B$ and the measurement $Z_M$); all other sites enter only through the charge-conserving unitary $U$, which scrambles charge degrees of freedom but does not distinguish one bulk site from another; and the only protected information under $U$ is the total charge $Q$, so once the charge sector $\Hq$ is fixed, nothing in the averaging can prefer any specific bulk occupation pattern.  Together these force $\Omega_k^{(q)}$ to reduce, after sufficient averaging, to an operator supported on $\{B, M\}$.  Given $Z_M^2 = I$, $P_B^2 = P_B$, and $[Z_M, P_B] = 0$ to eliminate redundant products, the only such operators are real linear combinations of the four operators $\{I,\,Z_M,\,P_B,\,Z_M P_B\}$.  The coefficients $A_k, B_k, C_k, D_k$ in \cref{eq:four_moments_stated} are the four scalars specifying this linear combination; tracing against $\rho\,Z_M$ pairs them with the state moments $(1, z_\rho, p_\rho, r_\rho)$.

\Cref{thm:four_moments_stated} encompasses \cref{thm:c2_stated,thm:c4_stated} as the $k = 1$ and $k = 2$ specializations.  At $k = 1$, the design hypothesis reduces to $1$-designs on $U_{q-1}, U_q, U_{q+1}$ (since $t_1(0) = t_1(\pm 1) = 1$), recovering \cref{thm:c2_stated} with $A_1 = C_1 = D_1 = 0$ and $B_1 = \mathcal{C}^2_\infty$.  At $k = 2$, it reduces to $2$-designs on $U_{q-1}, U_q, U_{q+1}$ together with $1$-designs on $U_{q \pm 2}$ (since $t_2(0) = t_2(\pm 1) = 2$ and $t_2(\pm 2) = 1$), recovering \cref{thm:c4_stated} with $C_2 = D_2 = 0$ and $A_2 = g$, $B_2 = f$ from \cref{eq:g2_def,eq:f2_def}; \cref{cor:c4_largeDq} further gives $A_2 = (\mathcal{C}^2_\infty)^2 + O(D_q^{-2})$.  At $k \geq 3$ the coefficient $B_k$ remains generically nonzero, but whether $C_k = D_k = 0$ persists is an open question.

For random $U(1)$-preserving circuits, the ensemble converges to a uniform sector-wise $k$-design at depth $\tau \gtrsim k L^2 \ln L$ set by charge diffusion, and to an exact $k$-design at depth $O(L^d)$ in $d$ spatial dimensions~\cite{HearthFlynnChandranLaumann2025}, which suffices for the theorem's $t_k(j)$-design hypothesis at every $|j| \leq k$.  For chaotic $U(1)$-symmetric Hamiltonian dynamics past the Thouless time, the corresponding randomness is supplied by ETH applied within each charge sector, formalized via microcanonical projections in~\cite{PappalardiFoiniKurchan2024} and via free cumulants in~\cite{PappalardiFoiniKurchan2022}.  Non-Gaussian corrections from full ETH shift the coefficients $A_k, B_k, C_k, D_k$ but do not introduce new state-dependence, since the reduction to the four-moment form relies only on the state-independent operator identities $Z_M^2 = I$, $P_B^2 = P_B$, and $[Z_M, P_B] = 0$.  An experimentally observed averaged OTOC whose state-dependence falls outside the span of $(1, z_\rho, p_\rho, r_\rho)$ would therefore signal a breakdown of charge conservation or of the locality of the probe operators.

Although the theorem is stated for single-site butterfly and measurement operators, it extends naturally to extended supports: for a perturbation on $|S_B|$ sites and a measurement on $|S_M|$ sites with $S_B \cap S_M = \emptyset$, an analogous argument forces $\Omega_k^{(q)}$ to act nontrivially only on $S_B \cup S_M$, giving an averaged OTOC that takes at most $2^{|S_B| + |S_M|}$ distinct values across all pure computational basis initializations (independent of $N$).

\begin{corollary}[Computational basis reduction]\label{cor:four_moments_eigen}
Under the hypotheses of \cref{thm:four_moments_stated}, if $\rho = \ketbra{\psi}$ for a computational basis state $\ket{\psi} \in \Hq$, then $r_\rho = z_\psi\,p_\psi$ and
\begin{equation}\label{eq:four_moments_basis}
    \E\bigl[\mathcal{C}^{(2k)}\bigr] \;=\; A_k \;+\; B_k\,z_\psi \;+\; C_k\,p_\psi \;+\; D_k\,z_\psi\,p_\psi,
\end{equation}
a bilinear function of the two bits $(z_\psi, p_\psi) \in \{\pm 1\} \times \{0, 1\}$.  The averaged OTOC therefore takes at most four distinct values across all computational basis states in $\Hq$, recovering \cref{eq:two_bits_main}.
\end{corollary}

The collapse from three moments to two bits has a direct origin: $[Z_M, P_B] = 0$ together with $Z_M\ket{\psi} = z_\psi\ket{\psi}$ gives $r_\rho = z_\psi\,p_\rho$ for any pure $Z_M$-eigenstate, and on a computational basis state $p_\rho$ further specializes to the bit $p_\psi \in \{0, 1\}$.  The $D_q = \binom{N}{q}$ computational basis states in $\Hq$ therefore partition into four groups according to the occupations of sites $M$ and $B$, with the averaged OTOC taking one of four values on each group.

\subsection{Proofs}
\label{app:proofs}

\subsubsection{Proof of \cref{thm:c2_stated}}
\label{app:proof_c2}

\begin{proof}
By linearity of both $\mathcal{C}^{(2)}_\rho$ and $z_\rho$ in $\rho$, it suffices to prove the pure-state case $\rho = \ketbra{\psi}$ for an arbitrary normalized $\ket{\psi} \in \Hq$; the mixed case then follows from any spectral decomposition $\rho = \sum_i \lambda_i \ketbra{\psi_i}$ via $z_\rho = \sum_i \lambda_i \bra{\psi_i}Z_M\ket{\psi_i}$.  Throughout the proof we write $z_\psi \equiv \bra{\psi}Z_M\ket{\psi} \in [-1, 1]$ for the state moment (which equals $z_\rho$ in the pure case, and reduces to an element of $\{\pm 1\}$ precisely when $\ket{\psi}$ is a $Z_M$-eigenstate).  We repeatedly invoke the first Haar moment, valid whenever $U$ is drawn from a $1$-design on $\mathcal{U}(D)$:
\begin{equation}\label{eq:app_haar1}
    \E_U\bigl[U\, A\, U^\dagger\bigr] \;=\; \frac{\Tr(A)}{D}\, I, \qquad A \in \mathrm{End}(\mathbb{C}^D).
\end{equation}

Since $[Z_M, Q] = 0$, $Z_M$ preserves $\Hq$, and
\begin{equation}\label{eq:app_tilde_psi}
    \ket{\tilde\psi} \;\equiv\; Z_M\ket{\psi} \;\in\; \Hq
\end{equation}
is a well-defined vector in the same sector (generically not proportional to $\ket{\psi}$).  The rightmost $Z_M$ in $\mathcal{C}^{(2)}_\rho = \bra{\psi}\, W Z_M W Z_M\ket{\psi}$ therefore absorbs into the right ket, giving the echo form
\begin{equation}\label{eq:app_c2_absorbed}
    \mathcal{C}^{(2)}_\rho \;=\; \bra{\psi}\, W\, Z_M\, W\,\ket{\tilde\psi}.
\end{equation}

We now decompose $W\ket{\psi}$ and $W\ket{\tilde\psi}$ into sector-shifted pieces.  Since $\ket{\psi} \in \Hq$ and $U$ is charge-conserving, $U\ket{\psi} = U_q\ket{\psi} \in \Hq$.  Decomposing $X_B = a_B^\dagger + a_B$, inserting $I = P_B + \bar P_B$ to the right of each factor, and using the annihilator identities $a_B^\dagger = a_B^\dagger\,\bar P_B$ and $a_B = a_B\, P_B$ from \cref{eq:app_aB_relations},
\begin{equation}
    X_B\, U_q\ket{\psi} \;=\; a_B^\dagger\,\bar P_B\, U_q\ket{\psi} \;+\; a_B\, P_B\, U_q\ket{\psi}\;\in\;\mathcal{H}_{q+1}\,\oplus\,\mathcal{H}_{q-1}.
\end{equation}
Applying $U^\dagger = \bigoplus_s U_s^\dagger$ block-diagonally yields
\begin{equation}\label{eq:app_Wpsi_decomp}
    W\ket{\psi} \;=\; U_{q+1}^\dagger\,\ket{v_+} \;+\; U_{q-1}^\dagger\,\ket{v_-},
\end{equation}
with sector-shifted vectors
\begin{equation}\label{eq:app_v_def}
    \ket{v_+}\;\equiv\;a_B^\dagger\,\bar P_B\, U_q\ket{\psi}\;\in\;\mathcal{H}_{q+1}, \qquad \ket{v_-}\;\equiv\;a_B\, P_B\, U_q\ket{\psi}\;\in\;\mathcal{H}_{q-1}.
\end{equation}
The same derivation with $\ket{\tilde\psi}$ in place of $\ket{\psi}$ gives
\begin{equation}\label{eq:app_Wtildepsi_decomp}
    W\ket{\tilde\psi} \;=\; U_{q+1}^\dagger\,\ket{\tilde v_+} \;+\; U_{q-1}^\dagger\,\ket{\tilde v_-},\qquad \ket{\tilde v_\pm}\;\equiv\;\ket{v_\pm}\big|_{\ket{\psi}\mapsto\ket{\tilde\psi}},
\end{equation}
and taking the Hermitian conjugate of \cref{eq:app_Wpsi_decomp} together with $W = W^\dagger$,
\begin{equation}\label{eq:app_braWpsi}
    \bra{\psi}\, W \;=\; \bra{v_+}\,U_{q+1} \;+\; \bra{v_-}\,U_{q-1}.
\end{equation}

Substituting \cref{eq:app_braWpsi} on the left and \cref{eq:app_Wtildepsi_decomp} on the right of \cref{eq:app_c2_absorbed} expands $\mathcal{C}^{(2)}_\rho$ into four terms indexed by $(\epsilon, \epsilon') \in \{+, -\}^2$.  The two cross terms vanish by charge-sector orthogonality: for the $(+,-)$ term,
\begin{equation}
    \bra{v_+}\,U_{q+1}\, Z_M\, U_{q-1}^\dagger\,\ket{\tilde v_-},
\end{equation}
reading right to left, $U_{q-1}^\dagger\ket{\tilde v_-} \in \mathcal{H}_{q-1}$, then $Z_M$ preserves the sector by \cref{eq:app_commutations}, so $Z_M\, U_{q-1}^\dagger\ket{\tilde v_-} \in \mathcal{H}_{q-1}$; but $\bra{v_+}\,U_{q+1}$ is supported in $\mathcal{H}_{q+1}^*$, and $\mathcal{H}_{q+1} \perp \mathcal{H}_{q-1}$ kills the overlap.  The $(-,+)$ term vanishes by the same argument.  Only the two diagonal terms survive:
\begin{equation}\label{eq:app_c2_diag}
    \mathcal{C}^{(2)}_\rho \;=\; \bra{v_+}\,U_{q+1}\, Z_M\, U_{q+1}^\dagger\,\ket{\tilde v_+} \;+\; \bra{v_-}\,U_{q-1}\, Z_M\, U_{q-1}^\dagger\,\ket{\tilde v_-}.
\end{equation}

Under the hypothesis that $U_{q\pm 1}$ is a $1$-design independent of $U_q$, \cref{eq:app_haar1} applied sector-wise gives
\begin{equation}
    \E\bigl[U_{q\pm 1}\, Z_M\, U_{q\pm 1}^\dagger\bigr] \;=\; \frac{\Tr_{q\pm 1}(Z_M)}{D_{q\pm 1}}\,I_{q\pm 1} \;=\; \mu_{q\pm 1}\,I_{q\pm 1}
\end{equation}
by \cref{eq:app_sector_scalars}, and thus:
\begin{equation}\label{eq:app_c2_outer_averaged}
    \E\bigl[\mathcal{C}^{(2)}_\rho\bigr] \;=\; \mu_{q+1}\,\E\bigl[\braket{v_+|\tilde v_+}\bigr] \;+\; \mu_{q-1}\,\E\bigl[\braket{v_-|\tilde v_-}\bigr].
\end{equation}

These overlaps reduce, via \cref{eq:app_v_def,eq:app_Wtildepsi_decomp} and the relations $a_B\, a_B^\dagger = \bar P_B$, $a_B^\dagger a_B = P_B$, and $P_B^{\,2} = P_B$, $\bar P_B^{\,2} = \bar P_B$ from \cref{eq:app_aB_relations,eq:app_PB_def}, to single-$U_q$ expressions:
\begin{equation}
    \braket{v_+|\tilde v_+} \;=\; \bra{\psi}\,U_q^\dagger\,\bar P_B\,U_q\, Z_M\ket{\psi}, \qquad \braket{v_-|\tilde v_-} \;=\; \bra{\psi}\,U_q^\dagger\,P_B\,U_q\, Z_M\ket{\psi},
\end{equation}
where we have used $\ket{\tilde\psi} = Z_M\ket{\psi}$.  Applying \cref{eq:app_haar1} to $U_q$ with traces $\Tr_q(\bar P_B) = (1 - \rho_q)\,D_q$ and $\Tr_q(P_B) = \rho_q\,D_q$ (permutation symmetry of $\Hq$),
\begin{equation}
    \E\bigl[U_q^\dagger\,\bar P_B\,U_q\bigr] \;=\; (1 - \rho_q)\,I_q, \qquad \E\bigl[U_q^\dagger\, P_B\,U_q\bigr] \;=\; \rho_q\,I_q.
\end{equation}
Since $Z_M\ket{\psi} \in \Hq$, the projector $I_q$ acts as the identity on it, giving
\begin{equation}
    \E\bigl[\braket{v_+|\tilde v_+}\bigr] \;=\; (1 - \rho_q)\,z_\psi, \qquad \E\bigl[\braket{v_-|\tilde v_-}\bigr] \;=\; \rho_q\,z_\psi.
\end{equation}

Using the independence of $U_q$ from $U_{q\pm 1}$, \cref{eq:app_c2_outer_averaged} becomes
\begin{equation}
    \E\bigl[\mathcal{C}^{(2)}_\rho\bigr]\Big|_{\rho = \ketbra{\psi}} \;=\; z_\psi\,\bigl[(1 - \rho_q)\,\mu_{q+1} \;+\; \rho_q\,\mu_{q-1}\bigr] \;=\; z_\psi\,\mathcal{C}^2_\infty.
\end{equation}
Edge sectors require no separate argument: at $q = 0$ one has $P_B\ket{\psi} = 0$ for any $\ket{\psi} \in \mathcal{H}_0$, so $\ket{v_-} = \ket{\tilde v_-} = 0$ and the $\mathcal{H}_{q-1}$ term never enters; the case $q = N$ is symmetric.  This is consistent with the edge-sector convention of item~6 in \cref{app:notation}, under which $\rho_0\,\mu_{-1} = 0$ and $(1 - \rho_N)\,\mu_{N+1} = 0$ by fiat.

By linearity in $\rho$, $\E[\mathcal{C}^{(2)}_\rho] = z_\rho\,\mathcal{C}^2_\infty$ for any density operator $\rho$ supported on $\Hq$, completing the proof.
\end{proof}

\subsubsection{Second-moment lemmas}
\label{app:lemmas}

The proofs of \cref{thm:c4_stated,cor:c4_largeDq,thm:four_moments_stated} reduce repeatedly to second Haar moments of products of the form $U A U^\dagger$.  Two integral identities cover every such reduction we need: one for a pure-state sandwich $\bra{v}(\cdot)\ket{v}$, one for a product of two traces.  Both follow from the $k = 2$ Weingarten formula~\cite{Weingarten1978,CollinsSniady2006,CollinsNechita2016},
\begin{equation}\label{eq:app_wg2}
    \E_{U \sim \mathrm{Haar}(\mathcal{U}(D))}\bigl[U_{ia}\,U^*_{jb}\,U_{kc}\,U^*_{ld}\bigr] = \frac{\delta_{ij}\delta_{ab}\,\delta_{kl}\delta_{cd} \,+\, \delta_{il}\delta_{ad}\,\delta_{kj}\delta_{cb}}{D^2 - 1} \,-\, \frac{\delta_{ij}\delta_{ad}\,\delta_{kl}\delta_{cb} \,+\, \delta_{il}\delta_{ab}\,\delta_{kj}\delta_{cd}}{D(D^2 - 1)},
\end{equation}
where $U_{ia}$ denotes the $(i,a)$ matrix element (row $i$, column $a$).  The four delta-product terms are the four combinations of row-pairing and column-pairing permutations in $S_2 \times S_2$, weighted by $+1/(D^2 - 1)$ when the two permutations agree and by $-1/[D(D^2 - 1)]$ when they differ.

\begin{lemma}[Pure-state second moment]\label{lem:formula_I}
Let $U$ be Haar-random on $\mathcal{U}(D)$, let $A_1, A_2, B$ be operators on $\mathbb{C}^D$,
and let $\ket{\phi}, \ket{\chi} \in \mathbb{C}^D$ be vectors. Then
\begin{equation}\label{eq:formula_I}
    \E\bigl[\bra{\phi}\, U A_1 U^\dagger\, B\, U A_2 U^\dagger\,\ket{\chi}\bigr]
    \;=\; \frac{(D\,b_{\phi\chi} - \sigma_{\phi\chi}\,T_B)\,t_1 t_2
    \,+\, (D\,\sigma_{\phi\chi}\,T_B - b_{\phi\chi})\,t_{12}}{D(D^2 - 1)},
\end{equation}
with $\sigma_{\phi\chi} \equiv \langle\phi | \chi \rangle$,
$b_{\phi\chi} \equiv \bra{\phi}B\ket{\chi}$, $T_B \equiv \Tr(B)$, $t_1 \equiv \Tr(A_1)$,
$t_2 \equiv \Tr(A_2)$, and $t_{12} \equiv \Tr(A_1 A_2)$.
\end{lemma}

No normalization of $\ket{\phi}$ or $\ket{\chi}$ is assumed, and the right-hand side is
bilinear in $\bra{\phi}$ and $\ket{\chi}$. In the diagonal case
$\ket{\phi} = \ket{\chi} = \ket{v}$ with $\ket{v}$ a unit vector, one has
$\sigma_{\phi\chi} = 1$ and $b_{\phi\chi} = \bra{v}B\ket{v}$, recovering the standard form.

\begin{proof}
Expanding in indices (all summed),
\begin{equation}
    \bra{\phi}\, U A_1 U^\dagger\, B\, U A_2 U^\dagger\,\ket{\chi}
    \;=\; \phi^*_i\, U_{ia}\,(A_1)_{ab}\, U^*_{jb}\, B_{jk}\, U_{kc}\,(A_2)_{cd}\, U^*_{ld}\, \chi_l.
\end{equation}
Applying \cref{eq:app_wg2} to the four-$U$ average produces the four contractions below,
with $\phi^*_i$ contracted on the left and $\chi_l$ on the right.

\emph{Contraction 1:} $\delta_{ij}\delta_{ab}\,\delta_{kl}\delta_{cd}$ gives
$t_1 t_2\,\bra{\phi}B\ket{\chi} = t_1 t_2\, b_{\phi\chi}$.

\emph{Contraction 2:} $\delta_{il}\delta_{ad}\,\delta_{kj}\delta_{cb}$ gives
$\langle\phi | \chi \rangle\,T_B\,t_{12} = \sigma_{\phi\chi}\, T_B\, t_{12}$.

\emph{Contraction 3:} $\delta_{ij}\delta_{ad}\,\delta_{kl}\delta_{cb}$ gives
$\bra{\phi}B\ket{\chi}\,t_{12} = b_{\phi\chi}\,t_{12}$.

\emph{Contraction 4:} $\delta_{il}\delta_{ab}\,\delta_{kj}\delta_{cd}$ gives
$\langle\phi | \chi \rangle\,T_B\,t_1 t_2 = \sigma_{\phi\chi}\,T_B\,t_1 t_2$.

Weighting the four contributions by the coefficients in \cref{eq:app_wg2}, namely
$+1/(D^2-1)$ for the first two and $-1/[D(D^2-1)]$ for the last two, and combining over the
common denominator $D(D^2-1)$ yields \cref{eq:formula_I}.
\end{proof}

The companion lemma replaces the pure-state sandwich with a product of two traces.

\begin{lemma}[Trace-product second moment]\label{lem:formula_II}
Let $U$ be Haar-random on $\mathcal{U}(D)$, and let $A_1, A_2, B_1, B_2$ be operators on $\mathbb{C}^D$.  Then
\begin{equation}\label{eq:formula_II}
    \E\bigl[\Tr(A_1\, U B_1 U^\dagger)\,\Tr(A_2\, U B_2 U^\dagger)\bigr] \;=\; \frac{a_1 a_2\, b_1 b_2 \,+\, \alpha \beta}{D^2 - 1} \,-\, \frac{a_1 a_2\, \beta \,+\, \alpha\, b_1 b_2}{D(D^2 - 1)},
\end{equation}
with $a_i \equiv \Tr(A_i)$, $b_i \equiv \Tr(B_i)$, $\alpha \equiv \Tr(A_1 A_2)$, and $\beta \equiv \Tr(B_1 B_2)$.
\end{lemma}

\begin{proof}
Expanding both traces in indices,
\begin{equation}
    \Tr(A_1\, U B_1 U^\dagger)\,\Tr(A_2\, U B_2 U^\dagger) \;=\; (A_1)_{ij}\,U_{ja}\,(B_1)_{ab}\,U^*_{ib}\,\cdot\,(A_2)_{kl}\,U_{lc}\,(B_2)_{cd}\,U^*_{kd}.
\end{equation}
The same four Weingarten contractions as in \cref{lem:formula_I} now evaluate against traces on both sides rather than a pure-state sandwich on the outside.

\emph{Contraction 1:} $\delta_{ji}\delta_{ab}\,\delta_{lk}\delta_{cd}\,$ gives $a_1\,a_2\,b_1\,b_2.$

\emph{Contraction 2:} $\delta_{jk}\delta_{ad}\,\delta_{li}\delta_{cb}\,$ gives $\alpha\,\beta.$

\emph{Contraction 3:} $\delta_{ji}\delta_{ad}\,\delta_{lk}\delta_{cb}\,$ gives $a_1\,a_2\,\beta.$

\emph{Contraction 4:} $\delta_{jk}\delta_{ab}\,\delta_{li}\delta_{cd}\,$ gives $\alpha\,b_1\,b_2.$

Weighting the four contributions by the coefficients in \cref{eq:app_wg2}
($+1/(D^2-1)$ for the first two, $-1/[D(D^2-1)]$ for the last two) yields
\cref{eq:formula_II}.
\end{proof}

\subsubsection{Proof of \cref{thm:c4_stated}}
\label{app:proof_c4}

\begin{proof}
By the operator identity \cref{eq:app_identity}, $\mathcal{C}^{(4)}_\rho = \Tr[\rho\,\mathcal{O}_2\,Z_M]$, so $\E[\mathcal{C}^{(4)}_\rho]$ is linear in $\rho$.  It therefore suffices to prove the theorem for pure states $\rho = \ketbra{\psi}$ with $\ket{\psi} \in \Hq$ arbitrary; the general case follows from $z_\rho = \sum_i \lambda_i\,\bra{\psi_i}Z_M\ket{\psi_i}$ for any spectral decomposition $\rho = \sum_i \lambda_i \ketbra{\psi_i}$.  For the pure case, we will show
\begin{equation}\label{eq:app_c4_pure_target}
    \E\bigl[\bra{\psi}\,\mathcal{O}_2\,Z_M\,\ket{\psi}\bigr] \;=\; g \;+\; f\,z_\psi,
\end{equation}
with $f, g$ given by \cref{eq:f2_def,eq:g2_def}; the mixed-state theorem follows immediately. For convenience, define $\ket{\tilde\psi} \equiv Z_M\ket\psi \in \Hq$ (cf.\ \cref{eq:app_tilde_psi}); the rightmost $Z_M$ in $\bra\psi\,\mathcal{O}_2\,Z_M\,\ket\psi$ then absorbs into the right ket, giving $\bra\psi\,\mathcal{O}_2\,Z_M\,\ket\psi = \bra\psi\,W Z_M W Z_M W Z_M W\,\ket{\tilde\psi}$.

The calculation is a trajectory expansion.  Writing $W = U^\dagger X_B U$ with $X_B = a_B^\dagger + a_B$, each $W$-factor either raises or lowers the charge by one.  Insert the sector resolution
\begin{equation}\label{eq:app_c4_resolution}
    I \;=\; \sum_{s=0}^N \Pi_s
\end{equation}
between adjacent $W$-factors in the string $\bra\psi\, W Z_M W Z_M W Z_M W \,\ket{\tilde\psi}$ (where $\ket{\tilde\psi} \equiv Z_M\ket\psi$ absorbs the rightmost $Z_M$).  The expansion produces a sum over sequences
\begin{equation}\label{eq:app_c4_traj}
    \tau \;=\; (s_0, s_1, s_2, s_3, s_4), \qquad s_0 \;=\; q, \qquad |s_{i+1} - s_i| \;=\; 1.
\end{equation}
Closure $s_4 = q$ is enforced by the bra contraction with $\bra\psi \in \Hq^*$: any sequence with $s_4 \neq q$ contracts a vector in $\mathcal{H}_{s_4}$ against a bra in $\Hq^*$ and vanishes by sector orthogonality.  Of the $2^4 = 16$ sign assignments for the four $W$-factors --- each contributing $a_B^\dagger$ (raising) or $a_B$ (lowering) --- only the $\binom{4}{2} = 6$ assignments with two raisings and two lowerings give a closed trajectory.

The averaging then proceeds independently per trajectory: the four interior $Z_M$ factors and the sector unitaries $U_{q + j}$ are mutually independent under $\nu$, and each produces scalar contributions through Haar moments.  It is useful to track where each $z_\psi$ factor in the final answer can come from.  The four interior $Z_M$ factors act within the sectors they land in: at outer sectors $s_2 = q \pm 2$, they contribute $\mu_{s}$ factors via first Haar moments of $U_s$; at the inner sector $s_2 = q$, they combine with $U_q$ via second Haar moments.  Only the rightmost $Z_M$, acting directly on $\ket\psi$ via the absorbed identity $\ket{\tilde\psi} = Z_M\ket\psi$, can produce a factor of
\begin{equation}\label{eq:app_z_psi_def}
    z_\psi \;\equiv\; \langle\psi | Z_M | \psi\rangle \;=\; \langle\psi | \tilde\psi \rangle,
\end{equation}
and hence the state-dependence of $\E\bigl[\bra\psi\mathcal{O}_2 Z_M\ket\psi\bigr]$ is at most linear in $z_\psi$.

We organize the trajectory sum by the midpoint $s_2 \in \{q - 2,\,q,\,q + 2\}$: trajectories with $s_2 = q + 2$ visit the outer sector $\mathcal{H}_{q+2}$, those with $s_2 = q - 2$ visit $\mathcal{H}_{q-2}$, and those with $s_2 = q$ return to $\Hq$ at the midpoint (with $s_1, s_3 \in \{q - 1, q + 1\}$).  We treat the three classes in turn.

\emph{Trajectories with $s_2 = q + 2$.}  Using the decomposition $W\ket{\psi} = U_{q+1}^\dagger\ket{v_+} + U_{q-1}^\dagger\ket{v_-}$ of \cref{eq:app_Wpsi_decomp}, the $s_2 = q + 2$ contribution to $\bra\psi\,\mathcal{O}_2\,Z_M\,\ket\psi$ takes the form
\begin{equation}\label{eq:app_class_qp2_form}
    T_{q+2} \;=\; \|v_+\|^2\,(1 - \pi_+)\,\mu_{q+2}\,z_\psi,
\end{equation}
with the three scalars $\mu_{q+2}$, $z_\psi$, and $\pi_+$ arising as follows.  The factor $\mu_{q+2}$ is the first Haar moment of $U_{q+2}$ acting on $Z_M$ at the trajectory midpoint.  The factor $z_\psi = \langle\psi|\tilde\psi\rangle$ emerges from the $U_q$-average of $\bra{\psi}\,U_q^\dagger\,\bar P_B\,U_q\,\ket{\tilde\psi}$ (recall $\ket{\tilde\psi} = Z_M\ket\psi$).  The factor $\pi_+ \equiv \bra{w_+}P_B\ket{w_+}$ is the $B$-occupation of the intermediate normalized state $\ket{w_+} \equiv U_{q+1}Z_M U_{q+1}^\dagger\ket{v_+}/\|v_+\|$ in $\mathcal{H}_{q+1}$.

To compute $\E[\pi_+]$, apply \cref{lem:formula_I} to the unit vector $\ket{v_+}/\|v_+\|$ with $A_1 = A_2 = Z_M$ and $B = P_B^{(q+1)}$ on $\mathcal{H}_{q+1}$.  The lemma's inputs are $D = D_{q+1}$, $T_B = \rho_{q+1}\,D_{q+1}$, $t_1 = t_2 = \mu_{q+1}\,D_{q+1}$, $t_{12} = D_{q+1}$, and $p_v = \bra{v_+}P_B\ket{v_+}/\|v_+\|^2 = 1$ (the last because $\ket{v_+} = a_B^\dagger \bar P_B U_q \ket\psi \in P_B\,\mathcal{H}_{q+1}$).  This gives
\begin{equation}\label{eq:app_pi_plus}
    \E[\pi_+] \;=\; \frac{D_{q+1}^2\,\bigl[\mu_{q+1}^2\,(1 - \rho_{q+1}) + \rho_{q+1}\bigr] \;-\; 1}{D_{q+1}^2 - 1},
\end{equation}
independent of $\ket{v_+}$ up to its norm.  The factor $\|v_+\|^2 = \bra\psi U_q^\dagger \bar P_B U_q \ket\psi$ then averages over $U_q$ via the first Haar moment, giving $\E[\|v_+\|^2] = \Tr_q(\bar P_B)/D_q = 1 - \rho_q$.  Combining gives the total $s_2 = q+2$ contribution $w_{q+2}\,\mu_{q+2}\,z_\psi$ with
\begin{equation}\label{eq:app_w_qp2}
    w_{q+2} \;\equiv\; \E\bigl[\|v_+\|^2\,(1 - \pi_+)\bigr] \;=\; (1 - \rho_q)\bigl(1 - \E[\pi_+]\bigr).
\end{equation}

\emph{Trajectories with $s_2 = q - 2$.}  This excursion is not the exact mirror of the
$q+2$ case, because the lowering operator $a_B$ carries a $P_B$ where the raising operator
carries a $\bar P_B$, so we record the derivation. The first lowering produces
$\ket{v_-} \equiv a_B P_B U_q \ket\psi \in \bar P_B\,\mathcal{H}_{q-1}$, a state in which
site $B$ is empty, so its normalized form has $B$-occupation $p_v = 0$. The second lowering
$\mathcal{H}_{q-1} \to \mathcal{H}_{q-2}$ requires site $B$ occupied at the intermediate
scrambled state $\ket{w_-} \equiv U_{q-1} Z_M U_{q-1}^\dagger \ket{v_-} / \|v_-\|$, so the
weight of the excursion is the $B$-occupation
\begin{equation}\label{eq:app_pi_minus_def}
    \pi_- \;\equiv\; \bra{w_-}\,P_B\,\ket{w_-}.
\end{equation}
Apply \cref{lem:formula_I} to the unit vector $\ket{v_-}/\|v_-\|$ with $A_1 = A_2 = Z_M$ and
$B = P_B^{(q-1)}$ on $\mathcal{H}_{q-1}$. The inputs are $D = D_{q-1}$,
$T_B = \rho_{q-1} D_{q-1}$, $t_1 = t_2 = \mu_{q-1} D_{q-1}$, $t_{12} = D_{q-1}$, and
$p_v = 0$, the last being the contrast with the $q+2$ case. This gives
\begin{equation}\label{eq:app_pi_minus}
    \E[\pi_-]
    \;=\; \frac{(D_{q-1}\cdot 0 - T_B)\,t_1 t_2 + (D_{q-1} T_B - 0)\,t_{12}}{D_{q-1}(D_{q-1}^2 - 1)}
    \;=\; \frac{\rho_{q-1}\,D_{q-1}^2\,\bigl(1 - \mu_{q-1}^2\bigr)}{D_{q-1}^2 - 1}.
\end{equation}
The first lowering averages over $U_q$ through the first Haar moment, contributing
$\E[\|v_-\|^2] = \Tr_q(P_B)/D_q = \rho_q$, so the total $s_2 = q-2$ contribution is
$w_{q-2}\,\mu_{q-2}\,z_\psi$ with
\begin{equation}\label{eq:app_w_qm2}
    w_{q-2} \;=\; \rho_q\,\E[\pi_-].
\end{equation}
The difference from $\E[\pi_+]$ in \cref{eq:app_pi_plus}, where $p_v = 1$ because
$a_B^\dagger$ produces a $B$-occupied state, traces entirely to occupation versus vacancy of
site $B$ at the turning point.

\emph{Trajectories with $s_2 = q$.}  These trajectories reach $\mathcal{H}_{q \pm 1}$ at $s_1$ and $s_3$ but return to $\Hq$ at the midpoint. The $s_2 = q$ contribution takes the form
\begin{equation}\label{eq:app_sector_q_raw}
    \bra{\psi}\,U_q^\dagger\,O^\dagger\,U_q\,Z_M\,U_q^\dagger\,O\,U_q\,\ket{\tilde\psi},
\end{equation}
where $O = B_+ + B_-$ is an operator on $\Hq$ with
\begin{align}
    B_+ &\equiv a_B\,P_B^{(q+1)}\,U_{q+1}\,Z_M\,U_{q+1}^\dagger\,a_B^\dagger\,\bar P_B, \label{eq:app_Bplus_def} \\
    B_- &\equiv a_B^\dagger\,\bar P_B^{(q-1)}\,U_{q-1}\,Z_M\,U_{q-1}^\dagger\,a_B\,P_B. \label{eq:app_Bminus_def}
\end{align}
$B_+$ has range $\bar P_B\,\Hq$ and $B_-$ has range $P_B\,\Hq$, which are orthogonal subspaces of $\Hq$, so $B_+^\dagger B_- = B_-^\dagger B_+ = 0$ and $O^\dagger O = B_+^\dagger B_+ + B_-^\dagger B_-$.

To match \cref{eq:app_sector_q_raw} to the pattern $U A_1 U^\dagger\, B\, U A_2 U^\dagger$
of \cref{lem:formula_I}, set $V_q \equiv U_q^\dagger$ and rewrite
\begin{equation}\label{eq:app_sector_q_matched}
    \bra{\psi}\,U_q^\dagger O^\dagger U_q\, Z_M\, U_q^\dagger O U_q\,\ket{\tilde\psi}
    \;=\;
    \bra{\psi}\,V_q\,O^\dagger\,V_q^\dagger\;Z_M\;V_q\,O\,V_q^\dagger\,\ket{\tilde\psi}.
\end{equation}
The lemma then applies with $U \mapsto V_q$, operators $A_1 = O^\dagger$, $A_2 = O$, and
$B = Z_M|_{\Hq}$, and outer vectors $\ket{\phi} = \ket{\psi}$, $\ket{\chi} = \ket{\tilde\psi}$.
The two state-dependent inputs are
\begin{equation}\label{eq:app_sigma_b}
    \sigma_{\phi\chi} \;=\; \langle\psi|\tilde\psi\rangle \;=\; \bra{\psi}Z_M\ket{\psi} \;=\; z_\psi,
    \qquad
    b_{\phi\chi} \;=\; \bra{\psi}\,Z_M\,\ket{\tilde\psi} \;=\; \bra{\psi}\,Z_M^2\,\ket{\psi} \;=\; 1,
\end{equation}
where the second equality uses $Z_M^2 = I$. That $b_{\phi\chi} = 1$ is a state-independent
constant is the structural reason the sector-$q$ contribution is affine, rather than
higher-order, in $z_\psi$. The formula \cref{eq:formula_I} is linear in $\sigma_{\phi\chi}$
and $b_{\phi\chi}$, so with $b_{\phi\chi} = 1$ fixed, all $z_\psi$-dependence enters through
$\sigma_{\phi\chi} = z_\psi$. With $T_B = \mu_q D_q$,
$t_1 t_2 = \Tr(O^\dagger)\Tr(O) = |\Tr(O)|^2$, and $t_{12} = \Tr(O^\dagger O)$,
\cref{lem:formula_I} gives
\begin{equation}
    \E_{U_q}\bigl[\text{(sector-$q$)}\bigr]
    \;=\; \frac{D_q\,(1 - \mu_q\,z_\psi)\,|\Tr(O)|^2
    \;+\; (D_q^2\,\mu_q\,z_\psi - 1)\,\Tr(O^\dagger O)}{D_q\,(D_q^2 - 1)}.
\end{equation}
Write $S \equiv \E[|\Tr(O)|^2]$ and $w_q D_q \equiv \E[\Tr(O^\dagger O)]$, both evaluated
below. Averaging over $U_{q\pm 1}$ yields
\begin{equation}\label{eq:app_sector_q_simplified}
    \E\bigl[\text{(sector-$q$)}\bigr]
    \;=\; \frac{S\,D_q\,(1 - \mu_q\,z_\psi) \;+\; w_q\,D_q\,(D_q^2\,\mu_q\,z_\psi - 1)}{D_q\,(D_q^2 - 1)},
\end{equation}
which is affine in $z_\psi$.

We evaluate the two expectations $S$ and $w_q D_q$. For $\E[\Tr(O^\dagger O)]$, the ranges of
$B_+$ and $B_-$ are orthogonal, so
\begin{equation}
    \Tr(O^\dagger O) \;=\; \Tr(B_+^\dagger B_+) + \Tr(B_-^\dagger B_-),
\end{equation}
and each summand is the trace of the sector-excursion operator from the outer-sector
analysis. Summing,
\begin{equation}\label{eq:app_wq_def}
    w_q \;\equiv\; \frac{\E[\Tr(O^\dagger O)]}{D_q}
    \;=\; (1 - \rho_q)\,\E[\pi_+] \;+\; \rho_q\,\bigl(1 - \E[\pi_-]\bigr).
\end{equation}
Thus $w_q$ is the probability that the walk returns to $\Hq$ at the midpoint without reaching
$\mathcal{H}_{q \pm 2}$, and combining \cref{eq:app_w_qp2,eq:app_w_qm2,eq:app_wq_def} gives the
conservation law
\begin{equation}\label{eq:app_w_sum}
    w_{q-2} \;+\; w_q \;+\; w_{q+2} \;=\; 1.
\end{equation}
For $S$, expand
\begin{equation}
    |\Tr(O)|^2 \;=\; \Tr(B_+)^2 + \Tr(B_-)^2 + 2\,\Tr(B_+)\,\Tr(B_-),
\end{equation}
and use independence of $U_{q+1}$ and $U_{q-1}$ for the cross term to obtain
\begin{equation}\label{eq:app_S_final}
    S \;=\; \mathcal{S}_+ \;+\; \mathcal{S}_- \;+\; 2\,\mathcal{M}_+\,\mathcal{M}_-,
    \qquad
    \mathcal{M}_\pm \equiv \E[\Tr(B_\pm)], \quad \mathcal{S}_\pm \equiv \E[\Tr(B_\pm)^2].
\end{equation}
Applying the first Haar moment \cref{eq:app_haar1} to $B_\pm$ and the second moment
\cref{lem:formula_II} to $\Tr(B_\pm)^2$ gives
\begin{align}
    \mathcal{M}_+ &\;=\; \rho_{q+1}\,\mu_{q+1}\,D_{q+1}, \\
    \mathcal{M}_- &\;=\; (1 - \rho_{q-1})\,\mu_{q-1}\,D_{q-1}, \\
    \mathcal{S}_+ &\;=\; \frac{\rho_{q+1}\,D_{q+1}^2\,\bigl[\rho_{q+1}\,\mu_{q+1}^2\,D_{q+1}^2 + 1 - \rho_{q+1} - \mu_{q+1}^2\bigr]}{D_{q+1}^2 - 1}, \\
    \mathcal{S}_- &\;=\; \frac{(1 - \rho_{q-1})\,D_{q-1}^2\,\bigl[(1 - \rho_{q-1})\,\mu_{q-1}^2\,D_{q-1}^2 + \rho_{q-1} - \mu_{q-1}^2\bigr]}{D_{q-1}^2 - 1}.
\end{align}

Summing the three trajectory classes,
\begin{equation}\label{eq:app_O2_ZM_expectation}
    \E\bigl[\bra{\psi}\,\mathcal{O}_2\,Z_M\,\ket{\psi}\bigr]
    \;=\; \underbrace{\bigl(w_{q+2}\,\mu_{q+2} + w_{q-2}\,\mu_{q-2}\bigr)\,z_\psi}_{\text{outer sectors } s_2 = q \pm 2}
    \;+\; \underbrace{\frac{S\,D_q\,(1 - \mu_q z_\psi) + w_q D_q\,(D_q^2 \mu_q z_\psi - 1)}{D_q(D_q^2 - 1)}}_{\text{inner sector } s_2 = q}.
\end{equation}
We collect powers of $z_\psi$. The $z_\psi$-independent part comes only from the inner
sector,
\begin{equation}\label{eq:app_g2_collect}
    \frac{(S - w_q)\,D_q}{D_q(D_q^2 - 1)} \;=\; \frac{S - w_q}{D_q^2 - 1} \;\eqqcolon\; g,
\end{equation}
and the $z_\psi$-linear part collects the outer-sector terms together with the inner-sector
$\mu_q$ piece,
\begin{align}\label{eq:app_f2_collect}
    w_{q+2}\mu_{q+2} + w_{q-2}\mu_{q-2}
    + \frac{(w_q D_q^2 - S)\,D_q\,\mu_q}{D_q(D_q^2 - 1)}
    \;&=\; w_{q+2}\mu_{q+2} + w_{q-2}\mu_{q-2} + \frac{\mu_q\,(w_q D_q^2 - S)}{D_q^2 - 1}
    \;\nonumber \\ &\eqqcolon\; f.
\end{align}
These match the definitions \cref{eq:g2_def,eq:f2_def} of $g$ and $f$. By linearity in
$\rho$, $\E[\mathcal{C}^{(4)}_\rho] = g + f\,z_\rho$ for every density operator $\rho$
supported on $\Hq$, with no $p_\rho$ or $r_\rho$ dependence.

Edge sectors require no separate treatment.  At $q = 0$, $\rho_q = 0$ kills $w_{q-2}$ and the entire $\mathcal{H}_{q-2}$ contribution; at $q = N$, $1 - \rho_q = 0$ kills $w_{q+2}$ and the $\mathcal{H}_{q+2}$ contribution.  At the inner edges $q = 1$ and $q = N - 1$ one of the outer sectors
$\mathcal{H}_{q \mp 2}$ does not exist, so the corresponding trajectory class is empty
before any averaging and contributes zero by construction. The formal expression
\cref{eq:app_pi_minus} at $q = 1$, or \cref{eq:app_pi_plus} at $q = N - 1$, has a vanishing
denominator $D_{q \mp 1}^2 - 1$, but it is never instantiated at the edge, because we
exclude the empty trajectory class combinatorially rather than taking a limit of an
indeterminate form. This matches the edge convention of item~6 in \cref{app:notation},
which sets $w_{q \mp 2} = 0$.
\end{proof}

\subsubsection{Proof of \cref{cor:c4_largeDq}}
\label{app:proof_c4_cor}

\begin{proof}
We first establish the asymptotic expansions \cref{eq:c4_g2_asymptotic,eq:c4_f2_asymptotic} of $g$ and $f$, then read off the branch formulas \cref{eq:c4_sum,eq:c4_diff} as specializations.  The central observation is that the trace second moment $S = \E[|\Tr(O)|^2]$ decomposes into a squared-mean piece and a sum of variances; the squared mean gives $D_q^2\,(\mathcal{C}^2_\infty)^2$ exactly, and the variances are uniformly $O(1)$ in $(N, q)$, so $S = D_q^2\,(\mathcal{C}^2_\infty)^2 + O(1)$.  This makes $g$ and $f$ asymptotically tractable.

The key ingredient is the exact identity $\mathcal{M}_+ + \mathcal{M}_- = D_q\,\mathcal{C}^2_\infty$.  This follows from the binomial cancellations $\rho_{q+1}\,D_{q+1} = (1 - \rho_q)\,D_q = \binom{N-1}{q}$ and $(1 - \rho_{q-1})\,D_{q-1} = \rho_q\,D_q = \binom{N-1}{q-1}$; substituting into the explicit forms $\mathcal{M}_+ = \rho_{q+1}\mu_{q+1}D_{q+1}$ and $\mathcal{M}_- = (1 - \rho_{q-1})\mu_{q-1}D_{q-1}$ from the proof of \cref{thm:c4_stated} gives
\begin{equation}\label{eq:app_MpMm}
    \mathcal{M}_+ + \mathcal{M}_- \;=\; (1 - \rho_q)\,\mu_{q+1}\,D_q \;+\; \rho_q\,\mu_{q-1}\,D_q \;=\; D_q\,\mathcal{C}^2_\infty.
\end{equation}
A direct computation of the variances from the explicit forms of $\mathcal{S}_\pm$ and $\mathcal{M}_\pm$ yields the common expression
\begin{equation}\label{eq:app_variance_B}
    \mathcal{S}_\pm \;-\; \mathcal{M}_\pm^2 \;=\; \frac{\rho_{q \pm 1}\,(1 - \rho_{q \pm 1})\,(1 - \mu_{q \pm 1}^2)\,D_{q \pm 1}^2}{D_{q \pm 1}^2 - 1},
\end{equation}
which is uniformly $O(1)$ in $(N, q)$: $\rho(1 - \rho) \leq 1/4$ gives $1 - \mu^2 = 4\rho(1-\rho) \leq 1$, and the prefactor ratio $D^2/(D^2 - 1) \leq 2$ for $D \geq 2$ (at the edges $q = 0, N$ the variance vanishes by $\rho(1-\rho) = 0$, so the indeterminate form is irrelevant).  Using \cref{eq:app_MpMm,eq:app_variance_B} together with \cref{eq:app_S_final},
\begin{equation}\label{eq:app_S_expansion}
    S \;=\; (\mathcal{M}_+ + \mathcal{M}_-)^2 \;+\; \bigl(\mathcal{S}_+ - \mathcal{M}_+^2\bigr) \;+\; \bigl(\mathcal{S}_- - \mathcal{M}_-^2\bigr) \;=\; D_q^2\,(\mathcal{C}^2_\infty)^2 \;+\; O(1).
\end{equation}
Substituting into \cref{eq:g2_def} (with $w_q$ bounded by the conservation law \cref{eq:app_w_sum}),
\begin{equation}
    g \;=\; \frac{D_q^2\,(\mathcal{C}^2_\infty)^2 \;+\; O(1)}{D_q^2 - 1} \;=\; (\mathcal{C}^2_\infty)^2 \cdot \frac{D_q^2}{D_q^2 - 1} \;+\; O(D_q^{-2}) \;=\; (\mathcal{C}^2_\infty)^2 \;+\; O(D_q^{-2}),
\end{equation}
where the last step uses $D_q^2/(D_q^2 - 1) = 1 + O(D_q^{-2})$ together with the uniform bound $|\mathcal{C}^2_\infty| \leq 1 + 2/N$, proving \cref{eq:c4_g2_asymptotic}.  Substituting into \cref{eq:f2_def} and treating the $\mu_q$-proportional term in the same manner,
\begin{align}
    f \;&=\; w_{q+2}\,\mu_{q+2} \;+\; w_{q-2}\,\mu_{q-2} \;+\; \mu_q \cdot \frac{w_q\,D_q^2 - D_q^2\,(\mathcal{C}^2_\infty)^2 + O(1)}{D_q^2 - 1} \nonumber \\
    &=\; w_{q+2}\,\mu_{q+2} \;+\; w_q\,\mu_q \;+\; w_{q-2}\,\mu_{q-2} \;-\; \mu_q\,(\mathcal{C}^2_\infty)^2 \;+\; O(D_q^{-2}) \nonumber \\
    &=\; \bar{\mu} \;-\; \mu_q\,(\mathcal{C}^2_\infty)^2 \;+\; O(D_q^{-2}),
\end{align}
where the asymptotics use $D_q^2/(D_q^2-1) = 1 + O(D_q^{-2})$ together with the uniform bounds $|\mathcal{C}^2_\infty| \leq 1 + 2/N$, $|\mu_q| \leq 1$, and $|w_q| \leq 1$ (the last by \cref{eq:app_w_sum}).  This proves \cref{eq:c4_f2_asymptotic}.

The branch formulas \cref{eq:c4_sum,eq:c4_diff} are immediate: for $\rho = \ketbra{\psi}$ with $z_\psi \in \{+1, -1\}$, \cref{thm:c4_stated} gives $\E[\mathcal{C}^{(4)}]\big|_{z_\psi = \pm 1} = g \pm f$, so the branch average is $g$ and the branch half-difference is $f$.  Substituting \cref{eq:c4_g2_asymptotic,eq:c4_f2_asymptotic} yields \cref{eq:c4_sum,eq:c4_diff}.
\end{proof}

\subsubsection{Proof of \cref{lem:c2_variance}}
\label{app:proof_c2_variance}

\begin{proof}
Since $\ket{\psi}$ is a $Z_M$-eigenstate, the rightmost $Z_M$ collapses to $z_\psi$ and
$Z_M^2 = I$ gives
\begin{equation}\label{eq:app_c2var_reduce}
    \mathcal{C}^{(2)}_\psi \;=\; z_\psi\,\bra{\psi}\,W Z_M W\,\ket{\psi}, \qquad z_\psi^2 = 1,
\end{equation}
so $\mathrm{Var}[\mathcal{C}^{(2)}_\psi] = \mathrm{Var}[\bra{\psi}W Z_M W\ket{\psi}]$ and it
suffices to bound the variance of the echoed correlator. The sector decomposition
\cref{eq:app_Wpsi_decomp,eq:app_braWpsi} and the orthogonality argument of \cref{app:proof_c2}
reduce it to two diagonal excursions,
\begin{equation}\label{eq:app_c2var_GpGm}
    \bra{\psi}\,W Z_M W\,\ket{\psi} \;=\; G_+ + G_-, \qquad
    G_\pm \;\equiv\; \bra{v_\pm}\,U_{q\pm 1}\,Z_M\,U_{q\pm 1}^\dagger\,\ket{v_\pm},
\end{equation}
with $\ket{v_\pm}$ as in \cref{eq:app_v_def}. Their squared norms depend only on $U_q$,
\begin{equation}\label{eq:app_c2var_norms}
    n_+ \;\equiv\; \|v_+\|^2 \;=\; \bra{\psi}\,U_q^\dagger\,\bar P_B\,U_q\,\ket{\psi}, \qquad
    n_- \;\equiv\; \|v_-\|^2 \;=\; \bra{\psi}\,U_q^\dagger\,P_B\,U_q\,\ket{\psi},
\end{equation}
and satisfy $n_+ + n_- = 1$, so $n_\pm \in [0, 1]$.

The single building block is the variance of a Haar-conjugated sandwich. For a unit vector
$\ket{u} \in \mathbb{C}^D$ and a Hermitian operator $A$, \cref{lem:formula_II} with
$A_1 = A_2 = \ketbra{u}$ and $B_1 = B_2 = A$ gives the second moment
$\E[(\bra{u}U A U^\dagger\ket{u})^2] = [(\Tr A)^2 + \Tr(A^2)]/[D(D+1)]$, which together with the
first moment $\E[\bra{u}U A U^\dagger\ket{u}] = \Tr(A)/D$ yields
\begin{equation}\label{eq:app_sandwich_var}
    \mathrm{Var}_U\bigl[\bra{u}\,U A U^\dagger\,\ket{u}\bigr]
    \;=\; \frac{D\,\Tr(A^2) - (\Tr A)^2}{D^2\,(D + 1)}.
\end{equation}
For a general vector $\ket{v} = \|v\|\,\ket{u}$ the right-hand side scales by $\|v\|^4$, and it
is unchanged under $U \mapsto U^\dagger$ since the Haar measure is inversion-invariant.

We condition on $U_q$, which fixes $\ket{v_\pm}$ and renders $G_+, G_-$ independent functions of
$U_{q+1}, U_{q-1}$. Applying \cref{eq:app_sandwich_var} with $A = Z_M|_{\mathcal{H}_{q\pm 1}}$,
for which $\Tr(Z_M^2) = D_{q\pm 1}$ and $\Tr Z_M = \mu_{q\pm 1}D_{q\pm 1}$, gives the conditional
moments
\begin{equation}\label{eq:app_c2var_cond}
    \E[G_\pm \mid U_q] \;=\; n_\pm\,\mu_{q\pm 1}, \qquad
    \mathrm{Var}[G_\pm \mid U_q] \;=\; n_\pm^2\,\frac{1 - \mu_{q\pm 1}^2}{D_{q\pm 1} + 1}.
\end{equation}
The law of total variance then separates the fluctuation into an inner part from
$U_{q\pm 1}$ at fixed branch weights and an outer part from $U_q$ reweighting the branches,
\begin{equation}\label{eq:app_c2var_split}
    \mathrm{Var}\bigl[\mathcal{C}^{(2)}_\psi\bigr]
    \;=\; \underbrace{\E_{U_q}\!\Bigl[\,n_+^2\,\tfrac{1 - \mu_{q+1}^2}{D_{q+1} + 1}
        + n_-^2\,\tfrac{1 - \mu_{q-1}^2}{D_{q-1} + 1}\Bigr]}_{\text{(I)}}
    \;+\; \underbrace{\mathrm{Var}_{U_q}\!\bigl[\,n_+\,\mu_{q+1} + n_-\,\mu_{q-1}\,\bigr]}_{\text{(II)}}.
\end{equation}

We bound the two terms in turn. For (I), the bounds $n_\pm \in [0, 1]$ give $\E[n_\pm^2] \leq 1$,
so
\begin{equation}\label{eq:app_c2var_I_bound}
    \text{(I)} \;\leq\; \frac{1 - \mu_{q+1}^2}{D_{q+1} + 1} + \frac{1 - \mu_{q-1}^2}{D_{q-1} + 1}.
\end{equation}
Writing $1 - \mu_{q+1}^2 = 4\rho_{q+1}(1 - \rho_{q+1})$ and $D_q/D_{q+1} = (q+1)/(N-q)$,
\begin{equation}\label{eq:app_c2var_I_scale}
    D_q\,\frac{1 - \mu_{q+1}^2}{D_{q+1}}
    \;=\; \frac{4\,(q+1)^2\,(N-q-1)}{N^2\,(N-q)} \;\leq\; 4,
\end{equation}
and the $q-1$ summand obeys the mirror bound under $q \mapsto N - q$, so (I) is $O(D_q^{-1})$.
For (II), substituting $n_- = 1 - n_+$ and $\mu_{q+1} - \mu_{q-1} = -4/N$ collapses the bracket
to $n_+\mu_{q+1} + n_-\mu_{q-1} = \mu_{q-1} - (4/N)\,n_+$, hence
\begin{equation}\label{eq:app_c2var_II_reduce}
    \text{(II)} \;=\; \frac{16}{N^2}\,\mathrm{Var}_{U_q}[n_+].
\end{equation}
Taking $A = \bar P_B|_{\Hq}$, $D = D_q$, and $\ket{u} = \ket{\psi}$ in \cref{eq:app_sandwich_var},
with $\Tr_q(\bar P_B) = (1 - \rho_q)D_q$, gives
$\mathrm{Var}_{U_q}[n_+] = \rho_q(1 - \rho_q)/(D_q + 1)$, so
\begin{equation}\label{eq:app_c2var_II_bound}
    \text{(II)} \;=\; \frac{16\,\rho_q(1 - \rho_q)}{N^2\,(D_q + 1)} \;=\; O\bigl(N^{-2} D_q^{-1}\bigr),
\end{equation}
smaller than (I) by a factor $1/N^2$. Both terms are $O(D_q^{-1})$, which proves
\cref{eq:c2_variance}.
\end{proof}

\subsubsection{Proof of \cref{thm:moment_stated}}
\label{app:proof_moment}

\begin{proof}
Expand $W = U^\dagger X_B U$ and insert the sector resolution $I = \sum_s \Pi_s$ between
adjacent factors in $\bra{\psi}(WZ_M)^{2k}\ket{\psi}$. Each $W$-factor shifts the charge by
$\pm 1$ through $X_B$, so the expansion is a sum over sequences
\begin{equation}\label{eq:app_traj_def}
    \tau \;=\; (s_0,\, s_1,\, \ldots,\, s_{2k}), \qquad |s_{i+1} - s_i| \;=\; 1,
    \qquad s_0 = s_{2k} = q.
\end{equation}
Both endpoint constraints are forced. We have $s_0 = q$ because $\ket\psi \in \Hq$, and
$s_{2k} = q$ because any term with $s_{2k} \neq q$ contracts a vector in
$\mathcal{H}_{s_{2k}}$ against the bra $\bra\psi \in \Hq^*$ and vanishes by sector
orthogonality. The $Z_M$ factors preserve sectors and contribute only scalar trace data,
and the sector unitaries enter solely through the $2k$ $W$-factors.

The $W$-factor at position $i \in \{1, \ldots, 2k\}$ acts right-to-left on a vector in $\mathcal{H}_{s_{i-1}}$ and produces a vector in $\mathcal{H}_{s_i}$.  The $U$ on the right of $W$ acts first on the input, picking up the sector-$s_{i-1}$ block and contributing a factor $U_{s_{i-1}}$.  The $U^\dagger$ on the left then projects out the output, picking up the sector-$s_i$ block and contributing a factor $U_{s_i}^\dagger$.  Summing over the $2k$ positions, the total counts of $U_s$ and $U_s^\dagger$ factors are
\begin{equation}\label{eq:app_U_counts}
    \#\{U_s\} \;=\; \bigl|\{j \in [0, 2k - 1] : s_j = s\}\bigr|, \qquad \#\{U_s^\dagger\} \;=\; \bigl|\{j \in [1, 2k] : s_j = s\}\bigr|.
\end{equation}
Define the interior visit count
\begin{equation}\label{eq:app_v_int_def}
    v_s^{\mathrm{int}}(\tau) \;\equiv\; \bigl|\{j \in [1, 2k - 1] : s_j = s\}\bigr|.
\end{equation}
For $s \neq q$, the endpoints $s_0 = s_{2k} = q$ contribute nothing to either sum in \cref{eq:app_U_counts}, so both counts equal $v_s^{\mathrm{int}}(\tau)$.  For $s = q$, each endpoint contributes one to the respective sum, so both counts equal $1 + v_q^{\mathrm{int}}(\tau)$.  The two counts agree for every $s$, and we denote the common value $n_s(\tau)$ --- the Haar moment order at which $U_s$ enters the trajectory's Weingarten integrand:
\begin{equation}\label{eq:app_ns_tau}
    n_q(\tau) \;=\; 1 + v_q^{\mathrm{int}}(\tau), \qquad n_{q+j}(\tau) \;=\; v_{q+j}^{\mathrm{int}}(\tau) \quad (j \neq 0).
\end{equation}

We now bound $v_s^{\mathrm{int}}(\tau)$ for each $s$.  Since each step changes the charge by $\pm 1$, the walk cannot visit the same sector at two consecutive indices, so successive visits to any fixed sector are separated by at least two indices.  This separation constraint alone bounds the maximum packing of visits into the range of allowed indices.

For $s = q$, the endpoints $s_0 = q$ and $s_{2k} = q$ force $s_1 \neq q$ and $s_{2k-1} \neq q$, so all interior visits to $q$ lie in
\begin{equation}\label{eq:app_q_range}
    I_0 \;\equiv\; \{2,\, 3,\, \ldots,\, 2k - 2\}.
\end{equation}
Combined with the separation constraint, the densest packing of visits in $I_0$ places them at the alternating subset
\begin{equation}\label{eq:app_q_packing}
    \{2,\, 4,\, \ldots,\, 2k - 2\} \;\subset\; I_0,
\end{equation}
which has $k - 1$ elements.  Thus
\begin{equation}\label{eq:app_q_bound}
    v_q^{\mathrm{int}}(\tau) \;\leq\; k - 1, \qquad n_q(\tau) \;\leq\; k \;=\; t_k(0).
\end{equation}

For $s = q + j$ with $1 \leq |j| \leq k$, the walk needs at least $|j|$ steps to reach $q + j$ and at least $|j|$ more to return.  The earliest interior visit to $q + j$ is therefore at index $|j|$, and the latest at index $2k - |j|$, so all interior visits lie in
\begin{equation}\label{eq:app_j_range}
    I_j \;\equiv\; \{|j|,\, |j| + 1,\, \ldots,\, 2k - |j|\}.
\end{equation}
Combined with the separation constraint, the densest packing of visits in $I_j$ places them at the alternating subset
\begin{equation}\label{eq:app_j_packing}
    \{|j|,\, |j| + 2,\, \ldots,\, 2k - |j|\} \;\subset\; I_j,
\end{equation}
which has $k - |j| + 1$ elements.  Thus
\begin{equation}\label{eq:app_j_bound}
    v_{q+j}^{\mathrm{int}}(\tau) \;\leq\; k - |j| + 1, \qquad n_{q+j}(\tau) \;\leq\; k - |j| + 1 \;=\; t_k(j).
\end{equation}
For $|j| > k$ the range $I_j$ is empty and no trajectory visits $q + j$.

\begin{remark}[Tightness of the index bound]\label{rem:moment_sharp}
The index bounds \cref{eq:app_q_bound,eq:app_j_bound} are achieved with equality by
explicit walks, so the design orders $t_k(j)$ cannot be lowered by any argument that uses
the visit counts alone. The alternating walk
\begin{equation}\label{eq:app_alt_traj_plus}
    \tau_\alpha \;=\; (q,\, q+1,\, q,\, q+1,\, \ldots,\, q+1,\, q)
\end{equation}
gives $v_q^{\mathrm{int}} = k-1$ and $v_{q+1}^{\mathrm{int}} = k$, which saturates both
$t_k(0) = k$ and $t_k(+1) = k$, and its mirror saturates $t_k(-1) = k$. For
$2 \leq |j| \leq k$ the out-and-bounce walk climbs from $q$ to $q+|j|$ in $|j|$ steps,
bounces $q+|j| \to q+|j|-1 \to q+|j|$ a total of $k - |j|$ times, and descends in $|j|$
steps, as in
\begin{equation}\label{eq:app_out_and_bounce_example}
    q \to q+1 \to q+2 \to q+1 \to q+2 \to q+1 \to q \qquad (k = 3,\; |j| = 2),
\end{equation}
visiting $q+|j|$ exactly $k - |j| + 1$ times and saturating $t_k(\pm|j|)$. Only the upper
bound enters the sequel. A sector-wise $t_k(j)$-design suffices to reproduce the Haar value
of $\E[\mathcal{C}^{(2k)}_\rho]$, and this is the hypothesis of \cref{thm:four_moments_stated}.
\end{remark}

In summary, $U_q$ and $U_{q \pm 1}$ each enter $\E[\mathcal{C}^{(2k)}_\rho]$ at Haar moment order $k$, each $U_{q \pm |j|}$ with $2 \leq |j| \leq k$ enters at moment order $k - |j| + 1$, and sectors at distance $|j| > k$ do not enter.  A sector-wise $k$-design on $\{U_{q-1},\, U_q,\, U_{q+1}\}$ together with $(k - |j| + 1)$-designs on the more distant $U_{q \pm |j|}$ therefore suffices to reproduce the Haar value of $\E[\mathcal{C}^{(2k)}_\rho]$.
\end{proof}

\subsubsection{Proof of \cref{thm:four_moments_stated}}
\label{app:proof_four_moments}

\begin{proof}
We argue in two steps. First we show that the averaged operator
\begin{equation}\label{eq:app_omega_def}
    \Omega_k^{(q)} \;\equiv\; \E[\mathcal{O}_k]\big|_{\Hq} \;=\; \Pi_q\,\E[\mathcal{O}_k]\,\Pi_q
\end{equation}
lies in the four-dimensional subspace
\begin{equation}\label{eq:app_target_span}
    \mathcal{F} \;\equiv\; \mathrm{span}\bigl\{I_q,\; Z_M|_{\Hq},\; P_B|_{\Hq},\; (Z_M P_B)|_{\Hq}\bigr\}.
\end{equation}
Tracing $\Omega_k^{(q)}$ against $\rho\,Z_M$ then yields the claimed dependence on the four
moments $(1, z_\rho, p_\rho, r_\rho)$.

Expand $W = U^\dagger X_B U$ with $X_B = a_B^\dagger + a_B$ in
$\mathcal{O}_k = W Z_M W Z_M \cdots W Z_M W$, which has $2k$ factors of $W$ and $2k-1$
interleaved factors of $Z_M$, and insert the sector resolution $I = \sum_s \Pi_s$ between
adjacent $W$-factors. A $W$-factor mediating the transition $s_{i-1} \to s_i$ with
$|s_i - s_{i-1}| = 1$ contributes
\begin{equation}\label{eq:app_W_block}
    W \;\to\; U_{s_i}^\dagger\, R_i\, U_{s_{i-1}}, \qquad
    R_i \;=\; \begin{cases} a_B^\dagger\,\bar P_B, & s_i = s_{i-1} + 1, \\[2pt]
                            a_B\,P_B,           & s_i = s_{i-1} - 1, \end{cases}
\end{equation}
where we used $a_B^\dagger = a_B^\dagger\,\bar P_B$ and $a_B = a_B\,P_B$ from
\cref{eq:app_aB_relations}. The two projectors $\Pi_q$ in
$\Omega_k^{(q)} = \Pi_q\,\E[\mathcal{O}_k]\,\Pi_q$ pin both endpoints of the resulting walk,
\begin{equation}\label{eq:app_traj_endpoints}
    s_0 \;=\; q, \qquad s_{2k} \;=\; q,
\end{equation}
the second because the left projector $\Pi_q$ annihilates any vector in
$\mathcal{H}_{s_{2k}}$ with $s_{2k} \neq q$. The expansion is therefore a sum over closed
trajectories,
\begin{equation}\label{eq:app_traj_sum}
    \mathcal{O}_k\big|_{\Hq} \;=\; \sum_\tau \mathcal{T}_\tau, \qquad
    \tau \;=\; (s_0,\, s_1,\, \ldots,\, s_{2k}), \qquad s_0 \;=\; s_{2k} \;=\; q,
\end{equation}
\begin{equation}\label{eq:app_traj_term}
    \mathcal{T}_\tau \;=\; U_{s_{2k}}^\dagger\, R_{2k}\, U_{s_{2k-1}}\, Z_M\,
    U_{s_{2k-1}}^\dagger\, R_{2k-1}\, U_{s_{2k-2}}\, Z_M \cdots Z_M\, U_{s_1}^\dagger\, R_1\, U_{s_0}.
\end{equation}
The $Z_M$ factors and the projectors $P_B, \bar P_B$ preserve charge, so closure of the walk
is enforced entirely by the $a_B, a_B^\dagger$ steps.

By the joint-independence hypothesis the expectation factorizes over the blocks,
\begin{equation}\label{eq:app_factorize}
    \E[\mathcal{T}_\tau] \;=\; \prod_s \E\bigl[\,U_s\text{-content of } \mathcal{T}_\tau\,\bigr].
\end{equation}
By \cref{thm:moment_stated}, the block $U_s$ enters $\mathcal{T}_\tau$ at moment order at most
$t_k(s - q)$, so each $t_k(s-q)$-design block reproduces the corresponding Haar integral. For
$U_s \sim \mathrm{Haar}(\mathcal{U}(D_s))$ at moment order $n$, that integral is the Weingarten
formula~\cite{Weingarten1978,CollinsSniady2006},
\begin{equation}\label{eq:app_haar_n}
    \E\bigl[U_s^{\otimes n} \otimes (U_s^*)^{\otimes n}\bigr]
    \;=\; \sum_{\sigma,\,\pi \in S_n} \mathrm{Wg}(\sigma\pi^{-1}, D_s)\, P_\sigma \otimes P_\pi,
\end{equation}
a linear combination of permutation operators on $\mathcal{H}_s^{\otimes n}$. Contracting each
permutation operator against the fixed content $R_i, Z_M$ that sits between the $U_s$-factors
either closes a loop on $\mathcal{H}_s$, contributing a scalar trace, or threads the content
into a residual word on $\Hq$. Collecting terms,
\begin{equation}\label{eq:app_weingarten_form}
    \E[\mathcal{T}_\tau] \;=\; \sum_\alpha c_\alpha(\tau)\, V_\alpha,
\end{equation}
where each coefficient $c_\alpha(\tau)$ is a product of scalar traces and each $V_\alpha$ is a
word in the alphabet
\begin{equation}\label{eq:app_alphabet}
    \mathcal{A} \;\equiv\; \{Z_M,\; a_B,\; a_B^\dagger,\; P_B,\; \bar P_B\}.
\end{equation}
All dependence on the $N-2$ sites other than $B$ and $M$ resides in the scalars
$c_\alpha(\tau)$. Because the trajectory is closed, $\mathcal{T}_\tau$ maps $\Hq$ into itself,
so each $V_\alpha$ preserves charge, that is, it contains equally many $a_B^\dagger$ and
$a_B$ factors.

We show that every charge-preserving word $V$ in $\mathcal{A}$, restricted to $\Hq$, lies in
$\mathcal{F}$. The argument uses the local identities
\begin{gather}
    a_B^\dagger\, a_B \;=\; P_B, \qquad a_B\, a_B^\dagger \;=\; \bar P_B, \label{eq:app_aB_pair_collapse} \\
    a_B^\dagger\, P_B \;=\; 0, \qquad a_B\, \bar P_B \;=\; 0, \label{eq:app_aB_kill} \\
    P_B\, a_B^\dagger \;=\; a_B^\dagger, \qquad \bar P_B\, a_B \;=\; a_B, \label{eq:app_aB_preserve} \\
    [Z_M,\, a_B] \;=\; [Z_M,\, a_B^\dagger] \;=\; 0 \quad (B \neq M), \label{eq:app_ZM_commute_aB} \\
    Z_M^2 \;=\; I, \quad P_B^2 \;=\; P_B, \quad \bar P_B^2 \;=\; \bar P_B, \quad P_B \bar P_B \;=\; 0. \label{eq:app_local_relations}
\end{gather}
We induct on the number $m \geq 0$ of $a_B^\dagger$ factors in $V$, which equals the number of
$a_B$ factors by charge conservation. Throughout we write $Z_M^{\,c}$ for $c \in \{0, 1\}$,
with the convention $Z_M^{\,0} \equiv I$ and $Z_M^{\,1} \equiv Z_M$.

For the base case $m = 0$, the word $V$ contains only factors from
$\{Z_M, P_B, \bar P_B\}$, which mutually commute. Reordering and applying
\cref{eq:app_local_relations} reduces $V$ to a single product
\begin{equation}\label{eq:app_G_collapse}
    Z_M^{\,c}\,\Pi, \qquad c \in \{0, 1\}, \quad \Pi \in \{I,\, P_B,\, \bar P_B\},
\end{equation}
any mixed factor $P_B \bar P_B$ vanishing. Substituting $\bar P_B = I - P_B$ expresses $V$ as a
linear combination of $\{I,\, Z_M,\, P_B,\, Z_M P_B\}$, hence $V \in \mathcal{F}$.

For the inductive step, assume the claim for words with $m - 1$ pairs and let $V$ have
$m \geq 1$ pairs, so $V$ contains at least two ladder factors, where a ladder factor is an
occurrence of $a_B^\dagger$ or $a_B$. Let $X$ be the rightmost ladder factor in $V$ and $Y$
the nearest ladder factor to its left. The factors strictly between $Y$ and $X$ lie in
$\{Z_M, P_B, \bar P_B\}$ and mutually commute. If both $P_B$ and $\bar P_B$ occur among them
their product vanishes, whence $V = 0 \in \mathcal{F}$; otherwise they collapse to a single
factor $G = Z_M^{\,c}\,\Pi$ of the form \cref{eq:app_G_collapse}.

The segment $Y\,G\,X$ then takes one of four forms. When $Y$ and $X$ are of the same type the
segment vanishes,
\begin{align}
    a_B^\dagger\, G\, a_B^\dagger
    &\;=\; Z_M^{\,c}\, a_B^\dagger\,\bar P_B\,\Pi\,P_B\, a_B^\dagger \;=\; 0,
    \label{eq:app_ind_same_up}\\
    a_B\, G\, a_B
    &\;=\; Z_M^{\,c}\, a_B\,P_B\,\Pi\,\bar P_B\, a_B \;=\; 0,
    \label{eq:app_ind_same_down}
\end{align}
since $\Pi$ commutes with $P_B$ and $\bar P_B$ while $P_B \bar P_B = 0$ forces
$\bar P_B\,\Pi\,P_B = P_B\,\Pi\,\bar P_B = 0$; here we inserted
$a_B^\dagger = a_B^\dagger \bar P_B = P_B a_B^\dagger$ and $a_B = a_B P_B = \bar P_B a_B$ from
\cref{eq:app_aB_relations}. When $Y$ and $X$ are of opposite types the segment collapses to a
single projector,
\begin{align}
    a_B^\dagger\, G\, a_B &\;=\; Z_M^{\,c}\, a_B^\dagger\,\Pi\, a_B
    \;\in\; \{\,0,\; Z_M^{\,c} P_B\,\}, \label{eq:app_ind_opp_up}\\
    a_B\, G\, a_B^\dagger &\;=\; Z_M^{\,c}\, a_B\,\Pi\, a_B^\dagger
    \;\in\; \{\,0,\; Z_M^{\,c} \bar P_B\,\}, \label{eq:app_ind_opp_down}
\end{align}
the nonzero outcome being $Z_M^{\,c} P_B$ when $\Pi \in \{I, \bar P_B\}$ and
$Z_M^{\,c} \bar P_B$ when $\Pi \in \{I, P_B\}$, by $a_B^\dagger a_B = P_B$ and
$a_B a_B^\dagger = \bar P_B$ respectively. In every nonvanishing case $Y\,G\,X$ becomes a
ladder-free operator, $Z_M^{\,c} P_B$ or $Z_M^{\,c} \bar P_B$, leaving a charge-preserving word
with $m - 1$ pairs. That word lies in $\mathcal{F}$ by the inductive hypothesis, and therefore
so does $V$.

Each $V_\alpha$ in \cref{eq:app_weingarten_form} lies in $\mathcal{F}$ and $\mathcal{F}$ is a
subspace, so
\begin{equation}\label{eq:app_omega_in_F}
    \Omega_k^{(q)} \;=\; \sum_\tau \E[\mathcal{T}_\tau]
    \;=\; \sum_\tau \sum_\alpha c_\alpha(\tau)\, V_\alpha \;\in\; \mathcal{F}.
\end{equation}
We may therefore write
\begin{equation}\label{eq:app_omega_expansion}
    \Omega_k^{(q)} \;=\; \alpha_k\, I_q \;+\; \beta_k\, Z_M \;+\; \gamma_k\, P_B \;+\; \delta_k\, Z_M P_B,
\end{equation}
with all restrictions to $\Hq$ understood. The coefficients are real because
$\Omega_k^{(q)}$ is Hermitian (a consequence of the palindromic structure of $\mathcal{O}_k$
in \cref{eq:app_Ok_def}) and the four basis operators are themselves Hermitian. For
$2 \leq q \leq N - 2$ these operators are linearly independent on $\Hq$, since all four
configurations $(x_M, x_B) \in \{0, 1\}^2$ are realized in the sector, so the coefficients are
unique. At $q = 1$ the configuration $(1, 1)$ is unavailable and at $q = N - 1$ the
configuration $(0, 0)$ is unavailable, so $P_B|_{\Hq}$ and $(Z_M P_B)|_{\Hq}$ become linearly
dependent and $\gamma_k, \delta_k$ are no longer individually fixed; the expansion
\cref{eq:app_omega_expansion} itself persists.

Finally, since $\rho = \Pi_q \rho \Pi_q$ and $[Z_M, \Pi_q] = 0$, the operator identity
\cref{eq:app_identity} gives $\E[\mathcal{C}^{(2k)}_\rho] = \Tr[\rho\,\Omega_k^{(q)}\,Z_M]$.
Using $Z_M^2|_{\Hq} = I_q$ and $[Z_M, P_B] = 0$,
\begin{align}
    \E\bigl[\mathcal{C}^{(2k)}_\rho\bigr]
    \;=\; \Tr[\rho\,\Omega_k^{(q)}\,Z_M]
    \;&=\; \alpha_k\,\Tr[\rho\,Z_M] \;+\; \beta_k\,\Tr[\rho]
    \;+\; \gamma_k\,\Tr[\rho\,P_B Z_M] \;+\; \delta_k\,\Tr[\rho\,Z_M P_B Z_M] \nonumber \\
    \;&=\; \beta_k \;+\; \alpha_k\, z_\rho \;+\; \delta_k\, p_\rho \;+\; \gamma_k\, r_\rho,
    \label{eq:app_four_moments_read_off}
\end{align}
where $\Tr[\rho\,P_B Z_M] = r_\rho$ since $[Z_M, P_B] = 0$, and
$\Tr[\rho\,Z_M P_B Z_M] = \Tr[\rho\,P_B] = p_\rho$ since in addition $Z_M^2 = I$. Renaming
$A_k = \beta_k$, $B_k = \alpha_k$, $C_k = \delta_k$, and $D_k = \gamma_k$, all real and
depending only on $(N, q, k)$ and $\nu$, completes the proof.
\end{proof}

\subsection{Infinite-temperature results}
\label{app:infinite_temp}

A natural mixed-state choice is the infinite-temperature state within a fixed charge sector,
the maximally mixed state $I_q / D_q$ on $\Hq$. This is the microcanonical, sector-resolved
analogue of the ensemble studied in prior work on $U(1)$-symmetric
OTOCs~\cite{RakovszkyPollmannVonKeyserlingk2018,KhemaniVishwanathHuse2018}, which focuses on
the full-space infinite-temperature state $I/2^N$ and on chemical-potential Gibbs states
$\rho_\mu = e^{-\mu Q}/Z(\mu)$. We work out the specializations of our mixed-state theorems
to $I_q/D_q$ and describe the relation to these prior settings at the end of the subsection.

The three state moments of $I_q/D_q$ follow from elementary counting on weight-$q$
bitstrings.

\begin{lemma}[Moments of $I_q/D_q$]\label{lem:infinite_moments}
For $0 \leq q \leq N$ and distinct sites $B, M$,
\begin{equation}\label{eq:infinite_moments_derived}
    z_{I_q/D_q} \;=\; \mu_q, \qquad p_{I_q/D_q} \;=\; \rho_q,
    \qquad r_{I_q/D_q} \;=\; \frac{q(N - 2q + 1)}{N(N-1)},
\end{equation}
with $\mu_q = 1 - 2q/N$ and $\rho_q = q/N$.
\end{lemma}

\begin{proof}
The state $I_q/D_q$ is the uniform distribution on computational basis states of Hamming
weight $q$. The single- and two-site occupation marginals are, for $i \neq j$,
\begin{equation}\label{eq:marginals}
    \pi_i \;\equiv\; \frac{\Tr_q(P_i)}{D_q} \;=\; \frac{\binom{N-1}{q-1}}{\binom{N}{q}} \;=\; \frac{q}{N},
    \qquad
    \pi_{ij} \;\equiv\; \frac{\Tr_q(P_i P_j)}{D_q} \;=\; \frac{\binom{N-2}{q-2}}{\binom{N}{q}} \;=\; \frac{q(q-1)}{N(N-1)},
\end{equation}
where the traces count weight-$q$ bitstrings with the marked sites occupied. Using
$Z_M = I - 2 P_M$,
\begin{align}
    p_{I_q/D_q} &\;=\; \pi_B \;=\; \rho_q, \\
    z_{I_q/D_q} &\;=\; 1 - 2\,\pi_M \;=\; \mu_q, \\
    r_{I_q/D_q} &\;=\; \pi_B - 2\,\pi_{BM}
    \;=\; \frac{q}{N} - \frac{2q(q-1)}{N(N-1)} \;=\; \frac{q(N - 2q + 1)}{N(N-1)}.
\end{align}
\end{proof}

A key contrast with the pure $Z_M$-eigenstate case of \cref{cor:four_moments_eigen} is that
the factorization $r_\rho = z_\rho\, p_\rho$, which there follows from
$Z_M\ket{\psi} = z_\psi\ket{\psi}$, fails for $I_q/D_q$. A direct computation from
\cref{eq:infinite_moments_derived} gives
\begin{equation}\label{eq:nonfactorization}
    r_{I_q/D_q} \;-\; z_{I_q/D_q}\,p_{I_q/D_q}
    \;=\; \frac{2q(N - q)}{N^2(N-1)} \;>\; 0 \qquad (0 < q < N).
\end{equation}

Substituting the moments of \cref{eq:infinite_moments_derived} into the mixed-state theorems gives closed-form infinite-temperature OTOC values.

\begin{corollary}[Infinite-temperature OTOCs]\label{cor:infinite_temp}
Under the hypotheses of \cref{thm:c2_stated,thm:c4_stated,thm:four_moments_stated} respectively,
\begin{align}
    \E\bigl[\mathcal{C}^{(2)}_{I_q/D_q}\bigr] &\;=\; \mu_q\,\mathcal{C}^2_\infty, \label{eq:c2_infty} \\
    \E\bigl[\mathcal{C}^{(4)}_{I_q/D_q}\bigr] &\;=\; g \;+\; f\,\mu_q, \label{eq:c4_infty} \\
    \E\bigl[\mathcal{C}^{(2k)}_{I_q/D_q}\bigr] &\;=\; A_k \;+\; B_k\,\mu_q \;+\; C_k\,\rho_q \;+\; D_k\,\frac{q(N - 2q + 1)}{N(N-1)}. \label{eq:c2k_infty}
\end{align}
In the large-$D_q$ limit, \cref{eq:c4_infty} reads
\begin{equation}\label{eq:c4_infty_largeDq}
    \E\bigl[\mathcal{C}^{(4)}_{I_q/D_q}\bigr] \;=\; (\mathcal{C}^2_\infty)^2\,(1 - \mu_q^2) \;+\; \mu_q\,\bar\mu \;+\; O(D_q^{-2}),
\end{equation}
with $\bar\mu = w_{q-2}\,\mu_{q-2} + w_q\,\mu_q + w_{q+2}\,\mu_{q+2}$ as in \cref{cor:c4_largeDq}.
\end{corollary}

\begin{proof}
\Cref{eq:c2_infty,eq:c4_infty,eq:c2k_infty} are \cref{thm:c2_stated,thm:c4_stated,thm:four_moments_stated} evaluated at the three moments $(z_\rho, p_\rho, r_\rho) = (\mu_q,\,\rho_q,\,q(N-2q+1)/[N(N-1)])$ of \cref{lem:infinite_moments}.  For \cref{eq:c4_infty_largeDq}, substituting the large-$D_q$ asymptotics from \cref{cor:c4_largeDq},
\begin{equation}
    g \;=\; (\mathcal{C}^2_\infty)^2 \;+\; O(D_q^{-2}), \qquad f \;=\; \bar\mu \;-\; \mu_q\,(\mathcal{C}^2_\infty)^2 \;+\; O(D_q^{-2}),
\end{equation}
into \cref{eq:c4_infty} gives
\begin{equation}
    \E\bigl[\mathcal{C}^{(4)}_{I_q/D_q}\bigr] \;=\; (\mathcal{C}^2_\infty)^2 \;+\; \bigl(\bar\mu - \mu_q\,(\mathcal{C}^2_\infty)^2\bigr)\mu_q \;+\; O(D_q^{-2}),
\end{equation}
which regroups as \cref{eq:c4_infty_largeDq} via $1 - \mu_q^2$.
\end{proof}

\subsubsection{Relation to prior work.}
\cite{RakovszkyPollmannVonKeyserlingk2018,KhemaniVishwanathHuse2018} study $\mathcal{C}^{(2)}$ OTOCs in $U(1)$-conserving random circuits at full-space infinite temperature ($\rho = I/2^N$), focusing on the spatiotemporal wave-front shape, the asymmetric diffusive tails, and the power-law (rather than exponential) approach to late-time saturation; \cite{RakovszkyPollmannVonKeyserlingk2018} extends the analysis to Gibbs states $\rho_\mu = e^{-\mu Q}/Z(\mu)$ with $Z(\mu) = \sum_q e^{-\mu q} D_q$, as a way to tune mean charge density.  We observe that both ensembles mix charge sectors.

Our results are complementary, since prior work characterizes how the OTOC evolves toward saturation and our sector-resolved theorems compute what that saturation value is as a closed-form function of $(N, q)$ within each charge sector.  The two settings overlap only at the late-time endpoint. Since  $I/2^N$ and $\rho_\mu$ are themselves mixtures of the sector states,
\begin{equation}\label{eq:state_decompositions}
    \frac{I}{2^N} \;=\; \sum_{q=0}^N \frac{D_q}{2^N}\,\frac{I_q}{D_q}, \qquad \rho_\mu \;=\; \frac{1}{Z(\mu)}\sum_{q=0}^N e^{-\mu q}\, D_q\,\frac{I_q}{D_q},
\end{equation}
so the corresponding OTOC expectations decompose into weighted sector sums:
\begin{equation}\label{eq:otoc_recovery}
    \E\bigl[\mathcal{C}^{(2k)}_{I/2^N}\bigr] \;=\; \sum_{q=0}^N \frac{D_q}{2^N}\, \E\bigl[\mathcal{C}^{(2k)}_{I_q/D_q}\bigr], \qquad \E\bigl[\mathcal{C}^{(2k)}_{\rho_\mu}\bigr] \;=\; \frac{1}{Z(\mu)}\sum_{q=0}^N e^{-\mu q}\, D_q\, \E\bigl[\mathcal{C}^{(2k)}_{I_q/D_q}\bigr].
\end{equation}

Substituting our sector formulas \cref{eq:c2_infty,eq:c4_infty,eq:c2k_infty} on the right-hand sides of \cref{eq:otoc_recovery} yields exact closed forms for the sector-mixed saturations.  At $k = 1$, $\mathcal{C}^2_\infty = \mu_q(1 - 2/N)$ with $\mu_q = 1 - 2q/N$ gives $\E[\mathcal{C}^{(2)}_{I_q/D_q}] = \mu_q^2\,(1 - 2/N)$, and \cref{eq:otoc_recovery} reads
\begin{equation}
    \E\bigl[\mathcal{C}^{(2)}_{I/2^N}\bigr] \;=\; \left(1 - \frac{2}{N}\right)\,\sum_{q=0}^N \frac{D_q}{2^N}\,\mu_q^2 \;=\; \left(1 - \frac{2}{N}\right)\,\E_{q \sim \mathrm{Bin}(N, 1/2)}\bigl[\mu_q^2\bigr],
\end{equation}
where the second equality uses $D_q/2^N = \binom{N}{q}/2^N$, the binomial$(N, 1/2)$ probability mass.  Since $q$ is binomial with mean $N/2$ and variance $N/4$, $\E[\mu_q^2] = (2/N)^2\,\mathrm{Var}(q) = 1/N$, giving
\begin{equation}\label{eq:c2_full_space}
    \E\bigl[\mathcal{C}^{(2)}_{I/2^N}\bigr] \;=\; \frac{N-2}{N^2}.
\end{equation}
The $1/N$ residual for large $N$ is exponentially larger than the $\sim 1/2^N$ residual that unconstrained chaotic dynamics would give~\cite{vonKeyserlingkRakovszkyPollmannSondhi2018} and is the structural signature of the single conserved charge in~\cite{RakovszkyPollmannVonKeyserlingk2018,KhemaniVishwanathHuse2018}. 

A sector-resolved calculation close in spirit to ours appears in
\cite{GistiLuitzDebertolis2025}, who study the symmetry-projected $ZZ$ squared-commutator OTOC
of the integrable Heisenberg chain and obtain its late-time saturation by the same device we
use here, replacing the late-time dynamics within a charge sector by a Haar-random unitary on
that sector and integrating it out with the second-moment Weingarten formula. Their probe is
the charge-preserving operator $\sigma^z$, so the Heisenberg-evolved operator remains within a
single sector of fixed particle number $n$ and the average is a single-block Haar integral over
$\mathcal{U}(D_n)$, giving a saturation value $(1 - \mu_n^2)^2$ at leading order in the inverse
sector dimension, controlled by the magnetization of that one sector alone. Our butterfly $X_B$
instead shifts the charge by one, so the same late-time average couples the neighboring sectors
$\mathcal{H}_{q \pm 1}$ and produces the dependence of $\mathcal{C}^2_\infty$ on $\mu_{q \pm 1}$
that has no counterpart in the single-sector case. The two calculations therefore share a
method and a physical setting while describing genuinely different observables. On the
numerical side, their projected matrix-product-operator simulations show that the integrable
chain reaches this random-matrix prediction in every sector of more than one particle once the
operator front has reflected from the open boundary, evidence that the late-time Haar
description applies sector by sector even in a system that remains integrable.

\section{Diagonal and off-diagonal terms in $\mathcal{C}^{(4)}$}
\label{app:diag_offdiag}

The fourth-order OTOC is measured as the expectation of $Z_M$ after two
successive echoes $W = U^\dagger X_B U$ (\cref{eq:eigenstate_otoc_verification}).
This appendix splits $\mathcal{C}^{(4)}$ into the part that survives when the two
echoes are connected \emph{incoherently}, by a classical bitstring rather than by
a quantum state (the \emph{diagonal} term), and the remainder carried by
coherences between bitstrings (the \emph{off-diagonal} term). Both are
measurable with the circuits of \cref{sec:quantum_sim} at zero additional
depth, instance by instance and without assuming thermalization. We define the
decomposition, derive its late-time closed forms under the hypotheses of
\cref{thm:c4_stated}, contrast the two terms below and above half filling, and
give the measurement protocol. This is the theoretical baseline for future
experiments.

\subsection{Definition}
\label{app:diag_def}

Fix a computational basis state $\ket\psi \in \Hq$ with $Z_M\ket\psi = z_\psi\ket\psi$.
By \cref{eq:eigenstate_reduction} at $k = 2$ and $W^2 = I$,
\begin{equation}\label{eq:app_c4_two_echoes}
    \mathcal{C}^{(4)}_\psi
    \;=\; z_\psi\,\bra{\phi_1}\,Z_M\,\bigl(W Z_M W\bigr)\,Z_M\,\ket{\phi_1},
    \qquad \ket{\phi_1} \equiv W\ket\psi ,
\end{equation}
the expectation, in the state produced by the first echo, of the operator
$WZ_MW$ produced by the second. With $\mathcal{D}[A] \equiv \sum_x \ketbra{x}A\ketbra{x}$
the dephasing channel in the computational basis, define
\begin{align}
    \mathcal{C}^{(4)}_{\rm diag}
    &\equiv z_\psi\,\bra{\phi_1}Z_M\,\mathcal{D}\bigl[W Z_M W\bigr]Z_M\ket{\phi_1}
    = z_\psi \sum_{x} p_\psi(x)\,\bra{x}WZ_MW\ket{x},
    \qquad p_\psi(x) \equiv \bigl|\bra{x}W\ket{\psi}\bigr|^2,
    \label{eq:app_c4_diag_def}\\
    \mathcal{C}^{(4)}_{\rm off}
    &\equiv \mathcal{C}^{(4)}_\psi - \mathcal{C}^{(4)}_{\rm diag}
    = z_\psi \!\sum_{x \neq x'}\! \langle\phi_1|x\rangle\, z_x
          \bra{x}WZ_MW\ket{x'} z_{x'} \langle x'|\phi_1\rangle ,
    \label{eq:app_c4_off_def}
\end{align}
where $z_x = \pm1$ is the $Z_M$-eigenvalue of $\ket x$. Both terms are real.
Since $\bra{x}WZ_MW\ket{x} = z_x\,\mathcal{C}^{(2)}_x$ by \cref{eq:eigenstate_reduction}
at $k = 1$,
\begin{equation}\label{eq:app_c4_diag_classical}
    \mathcal{C}^{(4)}_{\rm diag} \;=\; \sum_x p_\psi(x)\,\bigl(z_\psi z_x\bigr)\,\mathcal{C}^{(2)}_x :
\end{equation}
run the first echo, \emph{measure} the bitstring $x$, re-prepare $\ket x$, and
run a second-order OTOC from it. The diagonal term is the classical
concatenation of two second-order echoes; the off-diagonal term is the
interference between distinct bitstrings of $\ket{\phi_1}$ in the second echo,
the part of $\mathcal{C}^{(4)}$ that is irreducibly fourth-order and the
natural casualty of classical approximations that propagate populations but
truncate coherences (cf.\ the Pauli-path discussion in \cref{sec:quantum_sim}).
The dephasing may instead be placed after $t_{\rm cut}$ cycles inside each
echo (in the basis rotated by those cycles, with independent layers in the two
echoes); the late-time values below then change only by $O(1/D_{q\pm1})$.

\subsection{Late-time closed forms}
\label{app:diag_haar}

We use the notation of \cref{app:notation} and two Haar identities: for a
$1$-design, $\E[UAU^\dagger] = (\Tr A/D)\,I$; for a $2$-design on $\mathcal{U}(D)$,
unit vectors $\ket a, \ket b$ and any $A$,
\begin{equation}\label{eq:app_two_design_identities}
    \E\Bigl[\bigl|\bra{a}U\ket{b}\bigr|^2\,\bra{a}UAU^\dagger\ket{a}\Bigr]
    = \frac{\Tr A + \bra{b}A\ket{b}}{D(D+1)}, \qquad
    \E\Bigl[\bra{a}UAU^\dagger\ket{a}^2\Bigr] = \frac{(\Tr A)^2 + \Tr(A^2)}{D(D+1)},
\end{equation}
both from $\E[(U^\dagger\ketbra{a}U)^{\otimes2}] = (I + \mathrm{SWAP})/(D(D+1))$.

\begin{proposition}[Thermal value of the diagonal term]\label{prop:app_diag}
Under the hypotheses of \cref{thm:c4_stated}, for a computational basis state
$\ket\psi \in \Hq$ with $Z_M$-eigenvalue $z_\psi$,
\begin{equation}\label{eq:app_diag_closed}
    \E\bigl[\mathcal{C}^{(4)}_{\rm diag}\bigr]
    = z_\psi\Bigl\{
        (1 - \rho_q)\bigl[(1 - \kappa_+)\,\mu_{q+2} + \kappa_+\,\zeta_q\bigr]
      + \rho_q\bigl[(1 - \kappa_-)\,\mu_{q-2} + \kappa_-\,\zeta_q\bigr]
    \Bigr\},
\end{equation}
\begin{equation}\label{eq:app_kappa_zeta}
    \kappa_+ \equiv \frac{\rho_{q+1} D_{q+1} + 1}{D_{q+1} + 1}, \qquad
    \kappa_- \equiv \frac{(1 - \rho_{q-1}) D_{q-1} + 1}{D_{q-1} + 1}, \qquad
    \zeta_q \equiv \frac{\mu_q D_q + z_\psi}{D_q + 1},
\end{equation}
and $\E[\mathcal{C}^{(4)}_{\rm off}] = g + f z_\psi - \E[\mathcal{C}^{(4)}_{\rm diag}]$
with $g, f$ as in \cref{thm:c4_stated}.
\end{proposition}

\begin{proof}
In \cref{eq:app_c4_diag_def}, $p_\psi(x) \neq 0$ only for $|x| = q \pm 1$.
\emph{Raising branch}, $x \in \mathcal{H}_{q+1}$: let $\ket{u_x} = U_{q+1}\ket x$,
$\pi_x = \bra{u_x}P_B\ket{u_x}$ and $\ket{w_x} = a_B\ket{u_x} \in \Hq$, so
$\|w_x\|^2 = \pi_x$ and $p_\psi(x) = |\langle w_x|U_q|\psi\rangle|^2$. By sector
orthogonality,
\begin{equation}\label{eq:app_proof_split}
    \bra{x}WZ_MW\ket{x}
    = \bra{w_x}U_q Z_M U_q^\dagger\ket{w_x}
    + \bra{u_x}a_B\,U_{q+2} Z_M U_{q+2}^\dagger\,a_B^\dagger\ket{u_x},
\end{equation}
a return to $\Hq$ plus an excursion to $\mathcal{H}_{q+2}$. The excursion
averages to $(1 - \pi_x)\mu_{q+2}$ by the first moment of $U_{q+2}$, and
multiplies $\E_{U_q}[p_\psi(x)] = \pi_x/D_q$. The return term shares
$\ket{w_x}$ with $p_\psi(x)$; the first identity in
\cref{eq:app_two_design_identities} with $\ket a = \ket{w_x}/\sqrt{\pi_x}$,
$\ket b = \ket\psi$, $A = Z_M|_{\Hq}$, $\Tr_q Z_M = \mu_q D_q$ and
$\bra\psi Z_M\ket\psi = z_\psi$ gives $\pi_x^2\,\zeta_q/D_q$. Summing over
$x$ with the second identity (for $A = P_B$ on $\mathcal{H}_{q+1}$),
$\sum_x\E[\pi_x] = \rho_{q+1}D_{q+1}$ and
$\sum_x\E[\pi_x^2] = \rho_{q+1}D_{q+1}\kappa_+$; since
$\rho_{q+1}D_{q+1} = \binom{N-1}{q} = (1-\rho_q)D_q$ this is the first bracket of
\cref{eq:app_diag_closed}. \emph{Lowering branch}: identical with
$a_B^\dagger \leftrightarrow a_B$, $P_B \leftrightarrow \bar P_B$ and
$(1-\rho_{q-1})D_{q-1} = \binom{N-1}{q-1} = \rho_q D_q$, giving the second
bracket. The overall $z_\psi$ is that of \cref{eq:app_c4_diag_def}. The design
requirements ($2$-designs on $U_{q}, U_{q\pm1}$, $1$-designs on $U_{q\pm2}$)
coincide with those of \cref{thm:c4_stated}; at $q = 1$ and $q = N-1$,
$D_0 = D_N = 1$ gives $\kappa_\mp = 1$ and removes the non-existent excursion,
consistent with the edge convention of \cref{app:notation}.
\end{proof}

The formula is an exact rational function of $(N, q)$ (to be evaluated in
exact arithmetic for $N \gtrsim 30$, since $\E[\mathcal{C}^{(4)}_{\rm off}]$ is a
near-cancellation close to half filling). We checked it against direct sampling
of block-Haar unitaries at $N \le 8$, and it obeys the particle--hole relation
$\E[\mathcal{C}^{(4)}_{\rm diag}]|_{(q,z_\psi)} = \E[\mathcal{C}^{(4)}_{\rm diag}]|_{(N-q,-z_\psi)}$
identically, as it must.

\begin{corollary}[Classical charge random walk]\label{cor:app_diag_largeD}
Under the same hypotheses,
\begin{equation}\label{eq:app_diag_largeD}
    \E\bigl[\mathcal{C}^{(4)}_{\rm diag}\bigr]
    = z_\psi\,\mu_q\Bigl(1 - \frac{2}{N}\Bigr)^{2} + O\bigl(D_{q\pm1}^{-1}\bigr)
    = z_\psi\Bigl(1 - \frac{2}{N}\Bigr)\mathcal{C}^2_\infty + O\bigl(D_{q\pm1}^{-1}\bigr),
\end{equation}
and in the thermodynamic limit $N \to \infty$ at fixed filling $\nu = q/N$,
with $\mu \equiv 1 - 2\nu$,
\begin{equation}\label{eq:app_thermo_limit}
    \E\bigl[\mathcal{C}^{(4)}\bigr] \to \mu^2 + z_\psi\,\mu\,(1 - \mu^2), \qquad
    \E\bigl[\mathcal{C}^{(4)}_{\rm diag}\bigr] \to z_\psi\,\mu, \qquad
    \E\bigl[\mathcal{C}^{(4)}_{\rm off}\bigr] \to \mu^2\,(1 - z_\psi\,\mu).
\end{equation}
\end{corollary}

\begin{proof}
$\kappa_+ = \rho_{q+1} + O(D_{q+1}^{-1})$, $\kappa_- = 1 - \rho_{q-1} + O(D_{q-1}^{-1})$,
$\zeta_q = \mu_q + O(D_q^{-1})$. Dropping these, the braces in
\cref{eq:app_diag_closed} become the expectation of $\mu_{s_2}$ after two steps
of the classical walk $s \to s+1$ with probability $1 - \rho_s$ ($B$ empty),
$s \to s-1$ with probability $\rho_s$ ($B$ occupied). Each step multiplies the
expected magnetization by $(1 - 2/N)$, $(1-\rho_s)\mu_{s+1} + \rho_s\mu_{s-1} = \mu_s(1 - 2/N)$,
which at $s = q$ is $\mathcal{C}^2_\infty$ of \cref{eq:c2_infty_main}; two steps
give \cref{eq:app_diag_largeD}. \Cref{eq:app_thermo_limit} follows from
$\mathcal{C}^2_\infty, \mu_{q\pm2} \to \mu$ and the large-$N$ limits of the
trajectory weights of \cref{app:proof_c4}, which give $g \to \mu^2$,
$f \to \mu(1-\mu^2)$.
\end{proof}

The diagonal term is thus the \emph{classical} part of the fourth-order
plateau, each echo a random step of the total charge, and $\mathcal{C}^2_\infty$
is the one-step version of the same walk. The off-diagonal term is everything
the walk misses, including the factorized piece
$(\mathcal{C}^2_\infty)^2 \approx \mu^2$ of \cref{eq:c4_factorization}: the
Gaussian-ETH signature of the main text lives entirely in the off-diagonal
term. At half filling ($\mu_q = 0$,
$\kappa_+ = \kappa_- \equiv \kappa$) \cref{eq:app_diag_closed} collapses to
$\E[\mathcal{C}^{(4)}_{\rm diag}] = \kappa/(D_q+1) \simeq 1/(2D_q)$ while
$\E[\mathcal{C}^{(4)}] = 0$ exactly, so the walk and the coherences cancel to
exponential accuracy and only an exponentially small coherence
$\E[\mathcal{C}^{(4)}_{\rm off}] \simeq -1/(2D_q)$ survives.

\subsection{Below and above half filling}
\label{app:diag_regimes}

\begin{figure}[H]
    \centering
    \includegraphics[width=\linewidth]{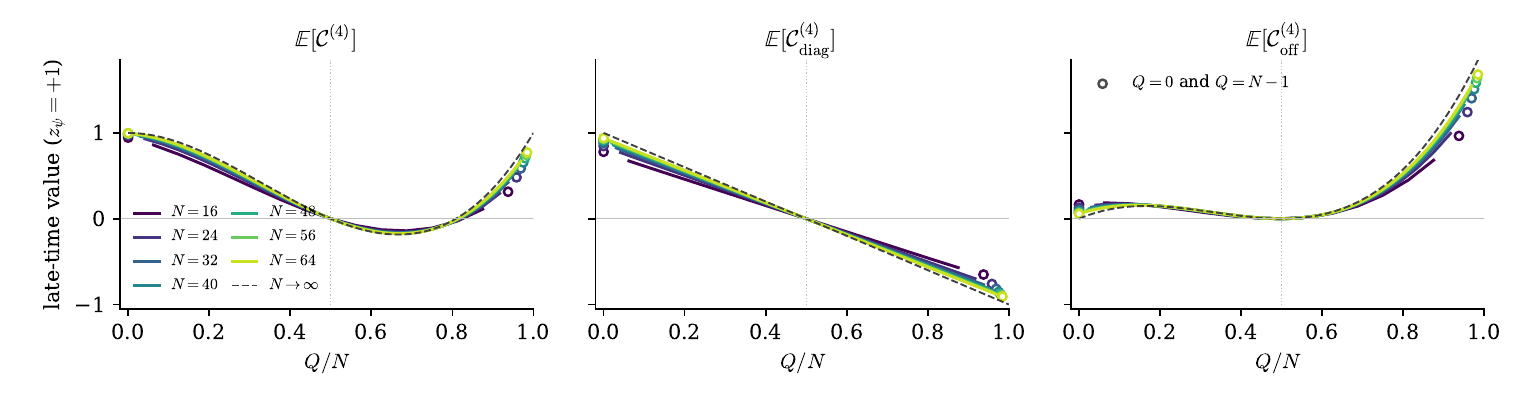}
    \caption{Late-time decomposition of the fourth-order OTOC on the branch
    $z_\psi = +1$ versus filling $q/N$, from the exact closed forms
    (\cref{thm:c4_stated,prop:app_diag}) for $N = 16, 24, \ldots, 64$ (solid; edge
    sectors $q = 0$ and $q = N-1$ as open circles) and in the thermodynamic limit
    \cref{eq:app_thermo_limit} (dashed). Left: bare $\E[\mathcal{C}^{(4)}]$.
    Middle: the diagonal term, the classical two-step charge walk
    $\simeq\mu_q(1-2/N)^2$. Right: the off-diagonal term, a $\le 20\%$ correction
    below half filling that grows to order one above it, where it cancels
    against the negative diagonal term.}
    \label{fig:app_diag_offdiag}
\end{figure}

We focus on the branch $z_\psi = +1$ prepared in \cref{sec:quantum_sim}; the
branch $z_\psi = -1$ is its particle--hole mirror $q \to N-q$, which exchanges
the two regimes below. \Cref{fig:app_diag_offdiag} shows the exact closed forms
for $N = 16$ to $64$ with the thermodynamic limit \cref{eq:app_thermo_limit}:
the curves collapse in $\nu = q/N$ up to $O(1/N)$ corrections of a few percent.

\paragraph{$q < N/2$: the diagonal term dominates.}
Here $\mu > 0$ and both terms are positive,
$\E[\mathcal{C}^{(4)}_{\rm diag}] \to \mu$ and
$\E[\mathcal{C}^{(4)}_{\rm off}] \to \mu^2(1-\mu) = 2\nu(1-2\nu)^2$. The
off-diagonal term vanishes at dilute filling, where the charge walk has nowhere
to go and $\mathcal{C}^{(4)} \to 1$ is reproduced classically, and at half
filling; it peaks at $\nu = 1/6$ with the $N$-independent height
$4/27 \approx 0.15$. Its share of the total is
\begin{equation}
    \frac{\E[\mathcal{C}^{(4)}_{\rm off}]}{\E[\mathcal{C}^{(4)}]}
    \to \frac{\mu(1-\mu)}{1 + \mu(1-\mu)} \le \frac15 ,
\end{equation}
with the maximum at quarter filling. Below half filling the plateau is
therefore ``classical to $80\%$'': an approximation that reproduces the charge
walk but discards all coherences is wrong by at most a fifth of the signal,
consistent with the accuracy of Pauli-path simulation at intermediate $q$ noted
in \cref{sec:quantum_sim}. This band is also where $\mathcal{C}^{(4)}_{\rm off}$
has its largest signal \emph{without} cancellation, the natural place to first
demonstrate the decomposition on a device.

\paragraph{$Q > N/2$: cancellation between two order-one terms.}
Here $\mu < 0$ and the terms have opposite signs,
$\E[\mathcal{C}^{(4)}_{\rm diag}] \to -|\mu|$ and
$\E[\mathcal{C}^{(4)}_{\rm off}] \to \mu^2(1+|\mu|) > 0$: a majority-occupied
sector reads a negative magnetization at $M$ after the walk, exactly as
$\mathcal{C}^2_\infty$ does, while the coherent term is positive and grows
monotonically toward the fully occupied edge. The total
$\mu^2 - |\mu|(1-\mu^2)$ is a near-cancellation: it reaches its minimum
$-5/27 \approx -0.19$ at $\nu = 2/3$ and crosses zero at $|\mu| = (\sqrt5-1)/2$,
$\nu \approx 0.81$. The off-diagonal term exceeds the total in magnitude for
$\nu > 0.68$ ($q \ge 44$ at $N = 64$) and exceeds the diagonal term for
$\nu > 0.81$, where it also decides the sign of $\mathcal{C}^{(4)}$. Across
the band $q \in [0.6N, 0.8N]$ of \cref{sec:quantum_sim} one has
$|\E[\mathcal{C}^{(4)}]| \lesssim 0.19$ while each component is between $0.2$
and $0.6$ in magnitude. Three consequences follow. (i)~An approximation that
captures the charge walk but truncates coherences returns $\approx -|\mu|$,
off by $\E[\mathcal{C}^{(4)}_{\rm off}] \in [0.1, 0.6]$ across the band and with
the wrong sign for $\nu > 0.81$; the late-$q$ errors of classical baselines in
\cref{sec:quantum_sim} are of this size. (ii)~The thermodynamic forms depend on
$(q, N)$ only through $\nu$, so the cancellation band does not shrink with
system size while the sector dimensions inside it grow exponentially. (iii)~For
$\nu > 0.68$ the off-diagonal term is larger than the total it is extracted
from, so the decomposition turns a near-null measurement into two order-one
measurements, and $\mathcal{C}^{(4)}_{\rm off}$ is resolved to a given relative
precision with fewer shots than $\mathcal{C}^{(4)}$ itself. The same
cancellation is visible in \cref{fig:thermalization_c4}: by the particle--hole
map, the $z_\psi = -1$ branch at $q < N/2$ is the mirror of this regime, which is
why it is concave with its minimum near $q \approx N/3$ (the image of
$\nu = 2/3$) while the $z_\psi = +1$ branch decreases monotonically.

\subsection{Measurement protocol}
\label{app:diag_protocol}

The diagonal term is measured without mid-circuit measurement by inserting a
random layer of diagonal phases. With $S = \mathrm{diag}(1, i)$ and
$\mathbf k \in \{0,1,2,3\}^N$ drawn uniformly, let
$\Phi_{\mathbf k} \equiv \bigotimes_j S^{k_j}$ (gate set $\{I, S, Z, S^\dagger\}$
per qubit). Since
$\bra{x}\Phi_{\mathbf k}^\dagger A\Phi_{\mathbf k}\ket{y} = \prod_j i^{\,k_j(y_j - x_j)}\bra{x}A\ket{y}$
and $\E_{k_j}[i^{\,k_j d}] = \delta_{d,0}$ for $d \in \{-1,0,1\}$,
\begin{equation}\label{eq:app_mask_lemma}
    \E_{\mathbf k}\bigl[\Phi_{\mathbf k}^\dagger A\,\Phi_{\mathbf k}\bigr] = \mathcal{D}[A].
\end{equation}
Since $\Phi_{\mathbf k}$ commutes with $Z_M$, replacing the second echo by
$\Phi_{\mathbf k}^\dagger W\Phi_{\mathbf k}$ in the circuit $\ket{\phi_2} = WZ_MW\ket\psi$
gives a measured value whose $\mathbf k$-average is
$\mathcal{C}^{(4)}_{\rm diag}/z_\psi$ by \cref{eq:app_mask_lemma}; the
off-diagonal term is the difference between the bare and the phase-inserted
expectation values. In practice:
\begin{itemize}[leftmargin=*,itemsep=1pt]
    \item \emph{Masks.} $Z$-only masks ($k_j \in \{0,2\}$) remove only coherences
    at odd Hamming distance; full Pauli masks inject charge and spoil the
    post-selection below. The $\mathbb{Z}_4$ set is the smallest charge-conserving
    set that dephases completely, costs no depth (virtual $Z$), and merges with
    any pseudo-twirling layer if the draws are independent. The inverse half
    must carry $\Phi_{\mathbf k}^\dagger$ (dagger the forward gate list including
    the mask) and every qubit must be covered. For a cut inside $U$ both echoes
    need independent masks; a shared mask does not implement the dephasing.
    \item \emph{Sampling.} Refresh the mask every shot, so the estimator is
    unbiased from the first draw and the mask variance folds into shot noise;
    if batching is forced, use $\gtrsim 200$ masks, since the draw-to-draw
    spread of the inserted value is several times the off-diagonal signal and
    sets a floor $\sigma_{\rm mask}/\sqrt{n_{\rm masks}}$ that shots cannot
    reduce. Interleave bare and inserted circuits in one randomized stream
    (identity mask with probability $1/2$) so both arms see the same drift.
    \item \emph{Estimator.} For initial bitstring $x$ ($|x| = q$) and outcome $y$,
    keep the shot if $|y| \in \{q, q\pm2\}$ and record $(-1)^{x_M}(-1)^{y_M}$;
    the filter is valid in both arms because the masks conserve charge, and the
    rejected shots are certified errors whose rate is a noise diagnostic.
    $\mathcal{C}^{(4)}$, $\mathcal{C}^{(4)}_{\rm diag}$, $\mathcal{C}^{(4)}_{\rm off}$ are
    the bare mean, the inserted mean and their difference, per instance and
    sector. With $n$ post-selected shots per arm the uncertainty on
    $\mathcal{C}^{(4)}_{\rm off}$ is $\simeq\sqrt{2/n}$; resolving it to $10\%$
    of itself needs $n \approx 200/(F|\mathcal{C}^{(4)}_{\rm off}|)^2$ per arm,
    with $F$ the post-selected noise damping. Noiseless checks: no output
    weight outside $\{Q, Q\pm2\}$ in inserted circuits, the all-zero mask
    reproducing the bare $\mathcal{C}^{(4)}$, and deep-circuit instance averages
    approaching \cref{thm:c4_stated,prop:app_diag}.
\end{itemize}

\section{Experimental Details} 
\subsection{Circuit construction}
All hardware experiments use the circuit family of Section~2.3 at $N=64$ and $t=14$ cycles. The qubits are the
vertices of a random 5-regular graph whose edges are colored into five matchings; each
cycle applies random single-qubit $R_z$ rotations followed by charge-conserving two-qubit gates
$\mathrm{diag}(e^{i\alpha}, e^{i\beta}V, e^{i\gamma})$ on one matching. The advantage instance uses gate seed
11685; the seed-to-seed study at $q=50$ uses seven further gate seeds on the same graph. The butterfly $B$ and
measurement site $M$ sit at the two ends of a graph diameter (qubits 33 and 17). The initial state is the
computational basis state with the $q$ charges on the $q$ vertices farthest from $M$ (branch $z_\psi=+1$),
prepared by a single layer of $X$ gates on $|0\cdots0\rangle$.

By Eq.~(10), the fourth-order OTOC is the expectation of $Z_M$ after the forward-then-echo sequence
$U^\dagger X_B U\, Z_M\, U^\dagger X_B U$ applied to $|\psi\rangle$, so a single circuit followed by a computational
basis measurement suffices, with no ancilla. We remove every gate that cannot affect the measured value
(Appendix~D.1): gates outside the causal cone of each sandwiched operator cancel between $U$ and $U^\dagger$, and
gates outside the backward light cone of $M$ are dropped. The charge-layer reduction is not applied, so the circuit
is identical for every charge $q$ apart from the initial $X$ layer. The reduced circuit is transpiled to the
$\{U_3, R_{ZZ}\}$ basis, giving 1683 $R_{ZZ}$ gates and depth 295 (147 two-qubit layers). It is then submitted to Helios-1 through Quantinuum Nexus. Each shot takes about 1.7\,s of device time.

\subsection{Pseudo-twirling and shot allocation}
To convert coherent two-qubit errors into stochastic noise, we pseudo-twirl every $R_{ZZ}(\theta)$ gate. A
two-qubit Pauli $P = P_0 \otimes P_1$ is drawn uniformly at random and placed on both sides of the gate. Because
$P\,R_{ZZ}(\theta)\,P = R_{ZZ}(\pm\theta)$, with the minus sign when $P$ anticommutes with $Z\otimes Z$, the gate is
replaced by $P\,R_{ZZ}(\pm\theta)\,P$, which implements the same unitary. The Paulis are merged into the adjacent
single-qubit gates, so twirling adds no gates and no depth. Each hardware run consists of 10 independently twirled
instances of the circuit, with 20 shots each (200 shots per run), and every run uses a fresh twirl seed. A charge
is measured in three or more runs (600--1800 shots). The raw estimate at a given charge is the mean over twirled
instances of the per-instance average of $z_\psi (-1)^{x_M}$, where $x_M$ is the measured bit at $M$. Its
uncertainty combines the between-instance spread with shot noise.

\subsection{Readout and leakage}
All qubits are measured at the end of the circuit. Later runs (most of the $q=50$ data, $q=56$, $q=61$, and all
other seeds) use heralded leakage detection, which flags each qubit found outside the computational subspace. For
consistency with runs taken without detection, whose standard readout reports leaked ions mostly as $1$, flagged
qubits are assigned the value $1$. Because the circuit conserves charge, the measured total charge of each shot is
also an error diagnostic. Shots outside $\{q, q\pm2\}$ are certified errors, although discarding them costs about
half of the shots (Appendix~C.2). Exact reference values at the early ($q=0$--$6$) and late ($q=56$--$63$) charges
come from our charge-sector statevector simulator. The late-tail values are memory-intensive: $q=56$ alone requires about 2.5\,TB (\cref{sec:quantum_sim}).

\subsection{Results and advantage claim}
\label{app:experiment-results} 
The $N=64$, $t=14$ instance places the dynamics in a pre-thermalized regime with substantial seed-to-seed
variability, and is therefore expected to be challenging for classical simulation. We measure many values of $q$
for the advantage seed and, in addition, seven further seeds at $q=50$.
Figure~\ref{fig:main} shows the raw and mitigated hardware data together with the exact tails and the
strongest available classical baseline, Pauli-path simulation tracking about $10^9$ paths. The results separate
into three regimes:
\begin{enumerate}
    \item \textbf{Exactly calculable:} at early and late $q$ the relevant charge sectors are small enough for exact
    simulation.
    \item \textbf{Approximately tractable:} at intermediate $q$, Pauli-path simulation is accurate because
    $\mathcal{C}^{(4)}$ is dominated by its diagonal part (Appendix~B).
    \item \textbf{Quantum advantage:} at late $q$, classical methods no longer give reliable estimates and the
    hardware is the most informative predictor of the exact value. For $N=64$ this regime is
    $q \approx [0.6N, 0.8N]$; for larger $N$ it extends arbitrarily close to $q\approx N$.
\end{enumerate}

We formulate our quantum-advantage claim as follows: without a quantum computer, the value of $\mathcal{C}^{(4)}$
cannot be computed for an OTOC circuit drawn from our $(N, t, q, \mathrm{seed})$ instance family. The specific
advantage instance is $N=64$, $t=14$, $q=50$, seed 11685. In this regime the strongest classical approaches are
(i) Pauli-path simulation and (ii) a Bayesian model that extrapolates from smaller instances
(Appendix~\ref{sec:bayesian}). Pauli-path simulation differs from our quantum estimate by about $0.2$, while the
Bayesian extrapolation gives an uncertainty interval roughly three times wider than the quantum one.

The claim requires that the instance family show seed-to-seed variability beyond what the Bayesian model already
captures; that model is trained across several $N$, $t$ and seeds and so already contains partial information about
seed dependence. To test this directly on hardware, we measure seven further seeds at $q=50$
(grey diamonds in Fig.~\ref{fig:main}). The raw values span roughly $[-0.41, 0.04]$, consistent with the seed-to-seed spread built into the Bayesian
prior (\cref{fig:advantage-prior}, which we call the ``sperm whale'' plot after its shape). As $N$ grows, this
extrapolation is expected to degrade
further: its exactly computable late-$q$ anchors move further from the advantage regime, and its prediction
uncertainty grows.

\textbf{Future work:} a more rigorous validation would collect a large ensemble of hardware measurements at fixed
$q$ over many seeds and estimate the corresponding signal-to-noise ratio. We plan this analysis for larger system
sizes.

\subsection{Error mitigation} 

\begin{figure}[!htb]
  \centering
  \includegraphics[width=\linewidth]{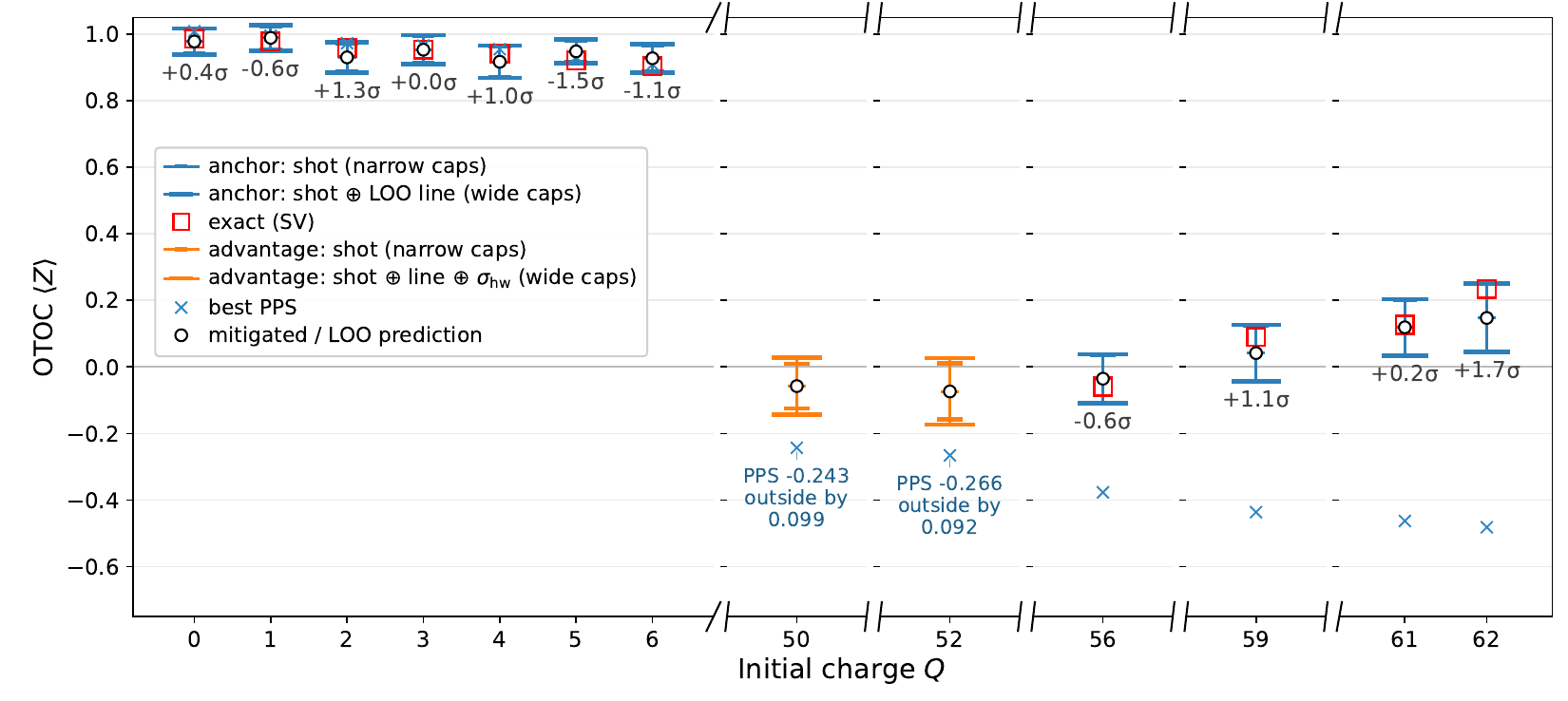}
  \caption{Leave-one-out validation of the constant-shift error mitigation $\mathcal{C}^{(4)}_{\rm mit} =
  \mathcal{C}^{(4)}_{\rm raw} + b$ for $N=64$, $t=14$, gate seed 11685. At each anchor charge (blue), the white dot
  is the prediction from a fit to the other ten anchors, the red square is the exact value, and the number below is
  the pull of the exact value against that prediction. Narrow caps show $\pm2\sigma$ shot noise; wide caps add the
  calibration-line uncertainty. At the advantage charges $q=50, 52$ (orange), the white dot is the mitigated value
  from the fit to all 11 anchors, and the wide caps show $\pm2\sigma$ of shot noise $\oplus$ calibration uncertainty
  $\oplus$ the 95\% upper limit on intrinsic hardware scatter, $\sigma_{\rm hw} \le 0.026$. Crosses mark the best
  Pauli-path estimate, which lies outside the $2\sigma$ interval by $0.099$ at $q=50$ and $0.092$ at $q=52$.}
  \label{fig:loo}
\end{figure}

We mitigate the raw hardware values with a one-parameter constant-shift model,
$\mathcal{C}^{(4)}_{\rm mit} = \mathcal{C}^{(4)}_{\rm raw} + b$. Our experimental data indicate that the dominant
error on Helios is leakage, which to leading order shifts the measured $\langle Z_M\rangle$ by an offset rather
than rescaling it; qubits flagged as leaked by heralded leakage detection are read as $1$, matching the standard
readout. We learn the single parameter $b$ by a weighted least-squares fit to the 11 charges at which both
hardware data and exact values are available: the early charges $q=0$--$6$ and the late charges $q=56, 59, 61, 62$,
with exact $\mathcal{C}^{(4)}$ from our charge-sector statevector simulator. The fit gives
$b = 0.071 \pm 0.007$ with $\chi^2 = 10.2$ for 10 degrees of freedom. To test how well the model predicts charges
it was not trained on, we perform a leave-one-out (LOO) analysis: for each anchor charge we refit $b$ on the
remaining ten and compare the resulting prediction with the exact value (Fig.~\ref{fig:loo}). All 11 held-out
exact values lie within $1.7\sigma$ of their predictions, with $\chi^2_{\rm LOO} = 11.2$ over 11 points
(RMS pull $1.01$), consistent with shot noise alone. The maximum-likelihood estimate of any additional intrinsic
hardware scatter $\sigma_{\rm hw}$ is zero; we nevertheless include its 95\% upper limit, $\sigma_{\rm hw} \le 0.026$,
in the error budget. At the advantage charge $q=50$ the mitigated value is $-0.058 \pm 0.043$ ($1\sigma$, shot noise
$\oplus$ calibration $\oplus$ $\sigma_{\rm hw}$), and the $2\sigma$ intervals at $q=50$ and $q=52$ exclude the best
Pauli-path estimate by $0.099$ and $0.092$, respectively. We do observe that the gap between raw and exact values is
larger at late charges (mean $-0.100$ over $q=56$--$62$) than at early charges (mean $-0.072$ over $q=0$--$6$),
which appears as a small, statistically insignificant positive LOO residual on the late anchors
($+0.021 \pm 0.021$). We attribute this to the asymmetry of leakage on Helios: the state $|1\rangle$ is more likely to
leak than $|0\rangle$, so the leakage-induced shift grows with the number of occupied qubits, i.e.\ with charge $q$.

\section{Classical simulation methods: overview}
\label{app:classical-overview}

We use six classical approaches to the OTOC of the hardware circuit,
summarized in \cref{tab:classical-methods}.  Three are exact: state-vector
simulation, restricted to the charge sectors the echo visits
(\cref{app:sector-sv}) or, at $N = 34$, over the full Hilbert space, and
exact tensor-network contraction, for which we estimate the cost without
performing it (\cref{app:exact-tn}).  Two are approximate: Pauli-path
simulation (\cref{app:pps}) and a charge-conserving tensor-network state
(\cref{app:tns-results}).  The last, a Bayesian model trained on exact
values, does not simulate the circuit (\cref{sec:bayesian}).  The exact
state-vector values serve three purposes: they calibrate the error
mitigation of the experiment (\cref{app:experiment-results}), they
benchmark the approximate methods, and they train the Bayesian model.
The approximate methods and the cost estimate for exact contraction bound
what a classical computation can achieve inside the advantage band.  All
simulations act on a light-cone-reduced circuit (\cref{app:lightcone}).

\begin{table}[!htbp]
\centering
\small
\renewcommand{\arraystretch}{1.25}
\setlength{\tabcolsep}{4pt}
\begin{tabular}{@{}>{\raggedright\arraybackslash}p{2.5cm}
  >{\raggedright\arraybackslash}p{1.3cm}
  >{\raggedright\arraybackslash}p{2.9cm}
  >{\raggedright\arraybackslash}p{3.2cm}
  >{\raggedright\arraybackslash}p{3.6cm}
  c@{}}
\toprule
Method & Type & Reach at $N = 64$, $t = 14$ & Limited by & Role in this work & App. \\
\midrule
Charge-sector state vector & exact & $q \le 6$ and $q \ge 56$ &
  memory of the largest visited sector, $D_{q\pm2}$ &
  exact tails, calibration, benchmarks, training data & \ref{app:sector-sv} \\
Few-particle state vector & exact & tails of $N > 64$ circuits &
  as above &
  training data up to $N = 200$ & \ref{app:sector-sv} \\
Full state vector (GPU) & exact & $N \le 34$, every $q$ &
  $2^{N}$ amplitudes &
  full charge scans at $N = 34$ (\cref{fig:n34}) & -- \\
Pauli-path simulation & approx. & every $q$; error grows inside the band &
  Pauli strings kept ($\sim 10^{9}$ per GPU) &
  strongest classical estimate at $q = 50$ & \ref{app:pps} \\
$U(1)$ tensor-network state & approx. & converges only for $q \le 6$ and $N - q \le 5$ &
  bond dimension (tree ceiling $2^{21}$) &
  hardness: $\chimin(50, 14) \approx 1.4 \times 10^{6}$ & \ref{app:tns-results} \\
Exact tensor-network contraction & exact & feasible only for $t \le 11$ &
  memory ($2^{68}$ elements) or time (sliced, $2^{225}$ FLOPs at $q = 50$) &
  hardness: frontier between $t = 11$ and $t = 12$ & \ref{app:exact-tn} \\
Bayesian extrapolation & statistical & any $(N, t, q)$ &
  width of the prediction &
  $+0.07 \pm 0.22$ at $q = 51$, vs.\ $\pm 0.04$ measured & \ref{sec:bayesian} \\
\bottomrule
\end{tabular}
\caption{Classical methods used for the OTOC of the hardware circuit.}
\label{tab:classical-methods}
\end{table}

\subsection{Light-cone reduction of the OTOC circuit}
\label{app:lightcone}

Every classical computation in this work acts on a reduced circuit, from
which gates that provably do not affect the measured value have been
removed.
Reading the operator string of Eq.~\eqref{eq:otoc_def} from left to
right as $Q\mbox{-}U\mbox{-}B\mbox{-}U^{\dagger}\mbox{-}M\mbox{-}U\mbox{-}B\mbox{-}U^{\dagger}\mbox{-}M$,
three cancellations apply.  First, for the internal $B$ and $M$
operators, which are sandwiched between $U$ and $U^{\dagger}$, every
gate outside the causal cone of the sandwiched operator cancels
directly between the two circuit copies.  Second, only gates inside
the reverse light-cone of the final measurement site $M$ can affect
the measured expectation value, so gates outside it are removed.
Third, the initial charge layer induces a forward light-cone: the
input state is $\ket{0 \cdots 0}$ and charge creation $Q$ is set by a single layer of
$X$ gates, and since every two-qubit gate of $U$ is
$U(1)$-symmetric, it acts trivially (up to a global phase) on the
product inputs $\ket{00}$ and $\ket{11}$.  A gate therefore acts
non-trivially only once the state it acts on has support on
$\ket{01}$ or $\ket{10}$, which first occurs inside the forward
light-cones emanating from the $X$ gates of the charge layer.

The first two cancellations depend only on the positions of $B$ and
$M$.  At $N = 64$, $t = 14$ they reduce the echo circuit from $1612$
to $565$ two-qubit gates, and the same reduced gate list serves every
charge.  The third cancellation depends on the charge: at $q = 0$
the entire first $U$ block is removed, and as $q$ grows the removed
region shrinks.  It is the origin of the mild $q$-dependence of the
effective gate count at fixed $t$ noted in
Appendix~\ref{app:exact-tn}.  The tensor-network calculations apply
it in addition to the first two.  The state-vector simulators do not
need it, since the gates it removes act trivially on the state.

\section{Exact charge-sector state-vector simulation}
\label{app:sector-sv}

The exact values of $\mathcal{C}^{(4)}$ used in this work (the
calibration charges of the experiment, the benchmarks of the
approximate methods, and the training data of the Bayesian model) come
from a state-vector simulator that exploits charge conservation.  This
appendix describes the algorithm, its precision and validation, and its
measured and projected cost.

\subsection{Algorithm}
\label{app:sector-sv-algorithm}

Every gate of $U$ conserves the charge, and each of the two $X_B$ gates
changes it by one, so the state is at all times a superposition of
components of definite charge between $q - 2$ and $q + 2$.  The
simulator stores one dense amplitude vector per populated sector.  The
basis of the sector with charge $k$ is the set of $N$-bit strings with
$k$ ones in ascending order, which is the colexicographic order, so a
basis state's position in its vector is its combinatorial rank and no
lookup table is needed.  The sectors present are $\{q\}$ before the
first $X_B$, $\{q \pm 1\}$ between the two, and $\{q - 2, q, q + 2\}$
after the second, so the memory peaks in the last segment at
$D_{q-2} + D_q + D_{q+2}$ amplitudes, where
$D_k = \binom{N}{k}$.

Each gate is a single parallel pass over a sector.  A two-qubit
$U(1)$ gate applies phases to the states with $\ket{00}$ or $\ket{11}$
on its two qubits and mixes each state with $\ket{10}$ there with its
partner with $\ket{01}$.  Partners are found by a monotone two-cursor
walk, since the pairing preserves the order.  $R_z$ and $Z$ are
diagonal passes, and $X_B$ scatters every amplitude by rank into the
neighbouring sector.  We use two implementations.  The \emph{indexed}
one stores each sector's basis as $64$-bit masks next to the
amplitudes, $16$ bytes per basis state in single precision.  The
\emph{basis-free} one generates the masks on the fly in rank order
(Gosper's hack) and stores only the amplitudes, $8$ bytes per state.
Both are compiled loops (numba) parallelized over threads, and both
are bound by memory bandwidth rather than arithmetic.  Since a $64$-bit
mask limits them to $N \le 64$, the training data for $N > 64$ come
from a few-particle variant that indexes the tail sectors (a few
charges or a few holes) combinatorially without masks.  At $N = 98$ it
evaluates the five-hole charge $q = 93$ with $207$~GB of memory in
about five minutes.

\subsection{Precision and validation}
\label{app:sector-sv-validation}

Amplitudes are stored in single precision (complex64).  Over about
$2800$ points of the $N \le 64$ campaigns the norm of the final state
stays within $1.1 \times 10^{-5}$ of one, and within
$2.5 \times 10^{-6}$ at $N = 64$, $q = 56$, which is well below the
precision to which we quote $\mathcal{C}^{(4)}$.  The implementations
were validated against each other and against independent codes:

\begin{itemize}[noitemsep]
\item the indexed simulator in double precision agrees with a sparse
  double-precision sector simulator to $5 \times 10^{-16}$ for
  $N = 12$--$26$;
\item the basis-free and indexed simulators agree to $10^{-12}$ in
  double precision for $N = 12$--$26$;
\item the circuit with and without the second light-cone cancellation
  agree to $3 \times 10^{-15}$;
\item in single precision, the simulator agrees with stored
  double-precision values to $7 \times 10^{-7}$ at $N = 40$--$64$, and
  with BlueQubit's GPU state-vector simulator~\cite{Mazumder2026} to $3 \times 10^{-5}$.
\end{itemize}

\subsection{Measured and projected cost}
\label{app:sector-sv-cost}\label{app:sector-sv-projection}

\Cref{tab:sector-sv-cost} lists the largest computations, all for the hardware circuit at $N = 64$, $t = 14$ on
the late side, and extends the memory model to the charges we could not reach.  The largest computation is
$q = 56$, whose final segment holds $1.6 \times 10^{11}$ amplitudes: $2.5$~TB with the indexed simulator on an
$8$~TB node and $1.25$~TB with the basis-free one, about two hours either way.  Because the kernels are
bandwidth-bound, a single job on all cores of a multi-socket node runs only a few times faster than on one
socket, so we evaluate several seeds side by side, one per socket.  Each additional hole multiplies the populated
dimension, and with it the memory, by three to five.  At $q = 55$ the basis-free simulator would need $6$~TB, more
than any machine available to us could hold with headroom, and at the advantage charge $q = 50$ it would need
$4.3$~PB.  The projected run times assume the per-core rate of the basis-free $q = 56$ runs and perfect scaling
to $1000$ cores, which the bandwidth limit makes optimistic; even so, $q = 50$ takes three weeks per OTOC value.
Memory, not arithmetic, therefore sets the reach of exact state-vector simulation, and the advantage band lies
about three orders of magnitude in memory beyond the largest computation we performed.

\begin{table}[t]
\centering
\small
\begin{tabular}{@{}rrrlrrr@{}}
\toprule
$q$ & holes & populated dim. & implementation & threads & peak memory & wall clock \\
\midrule
\multicolumn{7}{@{}l}{\emph{measured}} \\
$60$ & $4$  & $7.6 \times 10^{7}$  & indexed    & $20$  & $1.2$~GB  & $19$~s \\
$59$ & $5$  & $6.3 \times 10^{8}$  & indexed    & $20$  & $10.5$~GB & $1.4$~min \\
$58$ & $6$  & $4.5 \times 10^{9}$  & indexed    & $32$  & $72$~GB   & $9.4$~min \\
$57$ & $7$  & $2.8 \times 10^{10}$ & indexed    & $192$ & $451$~GB  & $20$~min \\
$56$ & $8$  & $1.6 \times 10^{11}$ & indexed    & $416$ & $2.5$~TB  & $140$~min \\
$56$ & $8$  & $1.6 \times 10^{11}$ & basis-free & $56$  & $1.25$~TB & $105$--$117$~min \\
\midrule
\multicolumn{7}{@{}l}{\emph{projected}} \\
$55$ & $9$  & $7.7 \times 10^{11}$ & basis-free & $10^{3}$ & $6.2$~TB & $32$~min \\
$54$ & $10$ & $3.4 \times 10^{12}$ & basis-free & $10^{3}$ & $28$~TB  & $2.5$~h \\
$52$ & $12$ & $5.1 \times 10^{13}$ & basis-free & $10^{3}$ & $410$~TB & $43$~h \\
$50$ & $14$ & $5.4 \times 10^{14}$ & basis-free & $10^{3}$ & $4.3$~PB & $22$~days \\
$48$ & $16$ & $4.1 \times 10^{15}$ & basis-free & $10^{3}$ & $33$~PB  & $190$~days \\
\bottomrule
\end{tabular}
\caption{Cost of one OTOC value of the hardware circuit ($N = 64$, $t = 14$) with the charge-sector simulator.
The populated dimension is that of the final segment, $D_{q-2} + D_q + D_{q+2}$.  Measured rows: the indexed runs
at $q = 57$ and $56$ used a whole $2$~TB or $8$~TB node; the basis-free runs used one socket of the $8$~TB node
each, four running at a time.  Projected rows: memory from the measured model, $8$ bytes per populated basis
state for the basis-free simulator (the indexed one needs twice as much), and run time from the per-core rate of
the basis-free $q = 56$ runs scaled linearly to $10^{3}$ cores.}
\label{tab:sector-sv-cost}
\end{table}

\section{Pauli path simulation approach}
\label{app:pps}

\subsection{Method}
Pauli-path simulation (PPS) evaluates the OTOC in the Heisenberg picture. The measured observable is expanded in
Pauli strings and propagated backward through the circuit; each non-Clifford gate splits a string into several,
and strings whose coefficient falls below a threshold are discarded. The threshold is either absolute, or relative
to the norm of the observable at that point in the circuit. We use BlueQubit's GPU implementation~\cite{Mazumder2026}, which holds
about $10^9$ Pauli strings on a single 80\,GB GPU; the number of strings tracked at the peak of the propagation,
not the threshold, is the measure of computational effort we quote. 
We run PPS on the light-cone-reduced circuit of \cref{app:lightcone}, with both absolute and
relative thresholds, and quote for each point the best value over thresholds.

\begin{figure}
    \centering
    \includegraphics[width=0.75\linewidth]{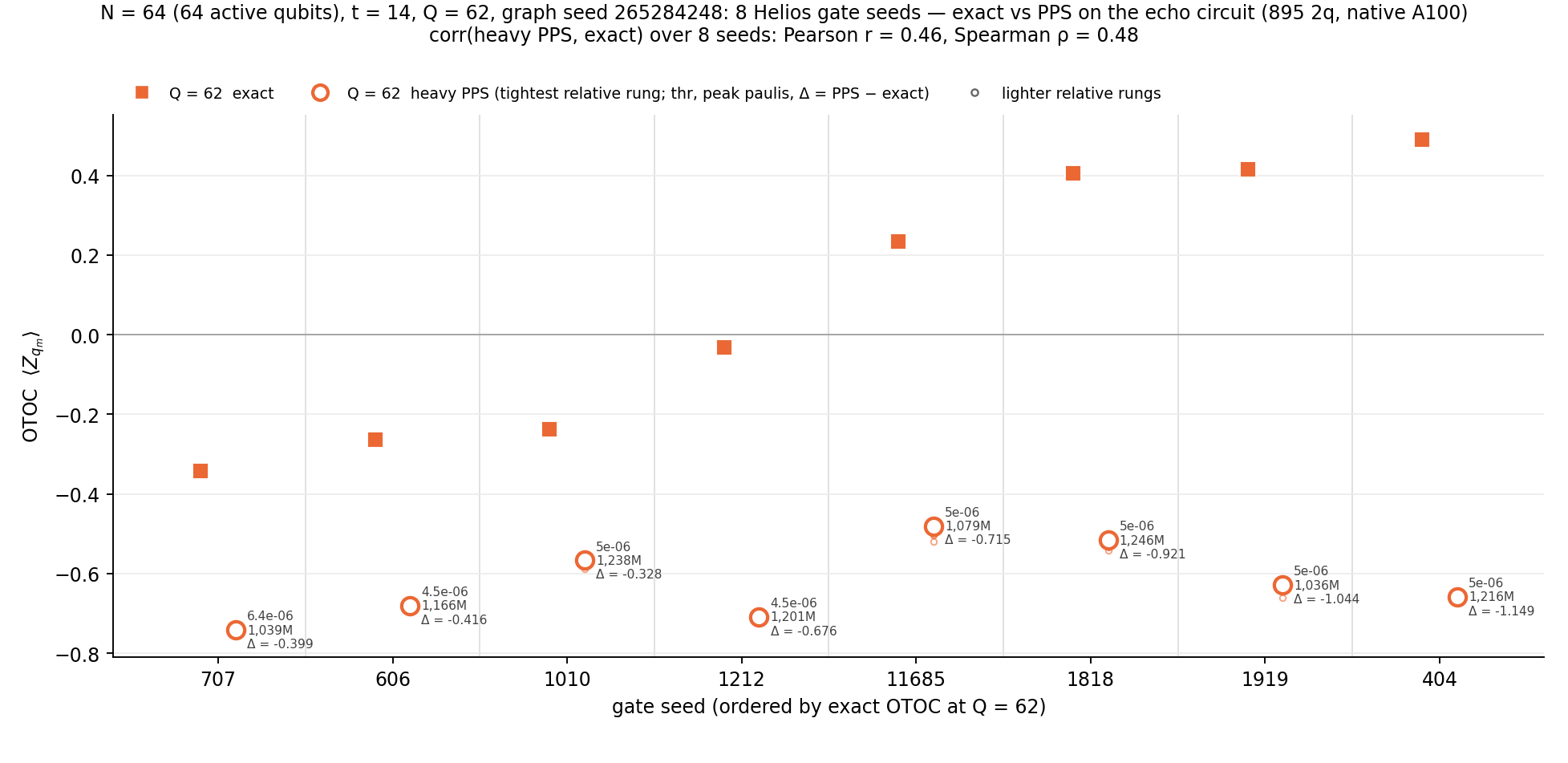}
    \caption{Heavy PPS versus exact values at $N=64$, $t=14$, $q=62$ for eight gate seeds, ordered by exact value.
    Filled squares: exact (charge-sector statevector). Open circles: PPS at the
    tightest relative threshold reached for each seed ($4.5$--$6.4\times10^{-6}$, about $10^{9}$ Pauli strings;
    threshold, string count and error $\Delta = \mathrm{PPS} - \mathrm{exact}$ annotated). PPS lies below the exact
    value for every seed, by $0.33$--$1.15$, and is only weakly correlated with it ($r = 0.46$).}
    \label{fig:pps_vs_exact_N64_T14_Q62}
\end{figure}

\subsection{Benchmark against exact values}
\begin{figure}[t]
    \centering
    \includegraphics[width=\linewidth]{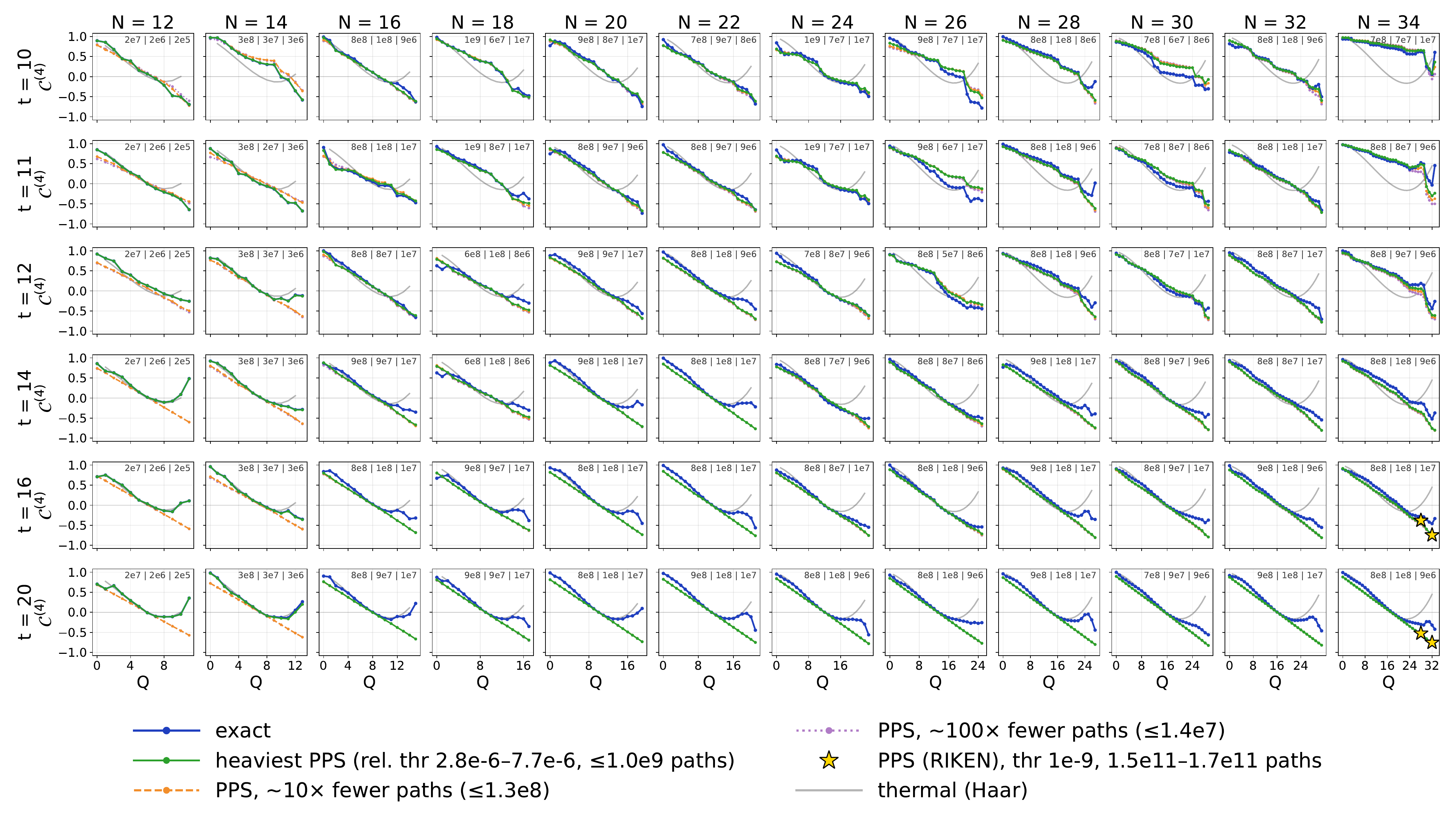}
    \caption{PPS versus exact values of $\mathcal{C}^{(4)}$ for $N = 12$--$34$ (columns) and $t = 10$--$20$
    (rows), gate seed 11685, over the full charge range $q = 0$ to $N-1$. Blue: exact state vector. Every PPS
    curve comes from a single relative-truncation propagation, which gives all $q$ at once. Green: the heaviest
    PPS run (relative thresholds $2.8\times10^{-6}$--$7.7\times10^{-6}$, up to $\sim10^{9}$ Pauli paths). Orange
    dashed and purple dotted: lighter runs with about $10\times$ and $100\times$ fewer Pauli paths; the peak Pauli
    count of each run is printed at the top right of every panel. Gold stars: PPS values from RIKEN at $N=34$,
    $t=16, 20$, $q=28, 32$ (threshold $10^{-9}$, $1.5$--$1.7\times10^{11}$ Pauli paths). Grey: late-time thermal
    (Haar) value. PPS is exact at the smallest $N$, where the whole Pauli space fits, and stays close to the exact
    values at small $q$. At late $q$, as $N$ and $t$ grow, it departs from the exact curve toward a nearly linear
    profile in $q$; a $100\times$ larger Pauli budget barely shifts it, and even $\sim10^{11}$ paths (RIKEN)
    undershoot the exact values.}
    \label{fig:pps_vs_exact}
\end{figure}

We benchmark PPS against exact values across
 $N = 12$--$34$ and $t = 10$--$20$ (\cref{fig:pps_vs_exact}), where exact
statevector results exist at every charge. The systematic trends match the diagonal/off-diagonal analysis of
\cref{app:diag_offdiag}:
\begin{enumerate}
    \item Tracking more Pauli strings improves agreement with exact results, but slowly. At the advantage charge
    $q=50$ of the $N=64$ instance, going from $8\times10^{6}$ to $1.3\times10^{9}$ strings moves the estimate by
    only $0.1$.
    \item For small systems ($N \le 14$) and shallow circuits ($t \le 12$), PPS is accurate across all charges.
    \item As $N$ and $t$ grow, PPS converges toward the diagonal approximation of \cref{app:diag_offdiag}.
    Truncation discards the low-weight strings that carry coherences between bitstrings, so PPS retains the
    classical charge walk but loses the off-diagonal term.
    \item The error is largest at late-$Q$, where the off-diagonal term is of order one and cancels against the
    diagonal term (\cref{app:diag_regimes}). There PPS overshoots toward the negative diagonal value and lies below
    the exact value at every charge beyond the first few.
\end{enumerate}

At $N=64$, $t=14$, exact values exist only in the tails, so we test PPS on the late tail across eight gate seeds
(\cref{fig:pps_vs_exact_N64_T14_Q62}), using the tightest relative threshold each seed reaches (about
$1$--$1.25\times10^{9}$ strings). At $q=62$ PPS lies below the exact value for every seed, by $0.33$ to $1.15$ ($0.71$
on average). It also misses the seed dependence: across seeds the exact values span $[-0.34, +0.49]$, while the PPS
estimates span only $[-0.74, -0.48]$, with correlation $r = 0.46$. At $q=56$, the deepest charge we can still solve
exactly and the closest to the advantage regime, PPS again lies below the exact value for every seed, by $0.04$ to
$0.69$ ($0.34$ on average; $r = 0.67$). The error grows from $q=56$ to $q=62$, in line with the growing off-diagonal
term toward the fully occupied edge. For the advantage instance itself (seed 11685), the best PPS values at
$q = 50$ and $52$ are $-0.248$ and $-0.266$, both well below the $2\sigma$ hardware intervals
(\cref{fig:main}).

\subsection{Large-scale cross-check} As an independent cross-check we compare selected runs with large-scale Pauli-path simulations executed the using the or-represented quantum algebra (ORQA)~\cite{Broers_2026b,Broers_2026} high-performance framework. We perform these calculations for $N=34$, $q = 28$ and $32$ for times $t=16$ and $20$ at a truncation threshold of $\epsilon_0=10^{-9}$, tracking up to $1.7\times10^{11}$ Pauli strings, which is about 150 times more than our GPU runs. These runs perform the truncation under the condition 
\begin{equation}
    |c_I|\leq \epsilon_0 \max_J|c_J| N/N_0,
\end{equation}
where $c_I$ is the coefficient corresponding to the Pauli string $P_I$, and $N$ is the total number of Pauli strings. $N_0$ is a reference parameter fixed to $10^8$. 

These massively parallel runs were executed on the supercomputer Fugaku using 65536 parallel processes distributed over 4096 nodes, and took close to $1.46$ hours each, putting them close to $10^5$ core-hours.
The results remain below the exact values by $0.10$ for $Q=28$ and $0.29$ for $q=32$ at $t=16$, and by $0.22$ for $q=28$ and $0.44$ for $q=32$ at $t=20$. 
Therefore, in these circuit we find that two orders of magnitude more Pauli strings reduce the error only modestly and do not remove the late-$Q$ bias.

\section{Bayesian model extrapolation}
\label{sec:bayesian}

The strongest classical competitor to the hardware is not a single simulation but a statistical model trained on
every exact value we can compute. We build it in two stages. Prior~1 predicts $\mathcal{C}^{(4)}$ at any
$(N, t, q)$ from exact data at smaller $N$. Prior~2 then specializes prior~1 to a given circuit realization by
conditioning on that circuit's own exactly computable charges. Both return a mean and a calibrated uncertainty,
not a point estimate.

\subsection{Training data}
The model is trained on $75{,}311$ exact values of $\mathcal{C}^{(4)}$ on the $z_\psi=+1$ branch, each for one
$(N, t, q, \text{gate seed})$, with $N = 6$--$200$ and $t = 2$--$30$, all on the same 5-regular graph as the hardware
runs. They cover $9{,}606$ distinct $(N, t, q)$, typically with 10 gate seeds each (20 for the $N=64$ tails). Full charge scans exist up to $N = 34$; above that only the early and late tails are
computable, using the charge-sector simulator for $N \le 64$ and a few-particle simulator beyond
(\cref{app:sector-sv}). Producing the table took about $10{,}000$ CPU core-hours and about 110 GPU-hours, almost
all of it on the large-$N$ tails: the 23 hardest values ($N=64$, $q=56, 57$) took a third of the CPU time, while the
$5.5\times10^{4}$ values at $N \le 30$ took about $1\%$. A small set of additional graph realizations at
$N = 20, 22$ fixes the graph-to-graph variance.

\subsection{Dependence on filling and depth}
\begin{figure}[!htbp]
  \centering
  \includegraphics[width=\linewidth]{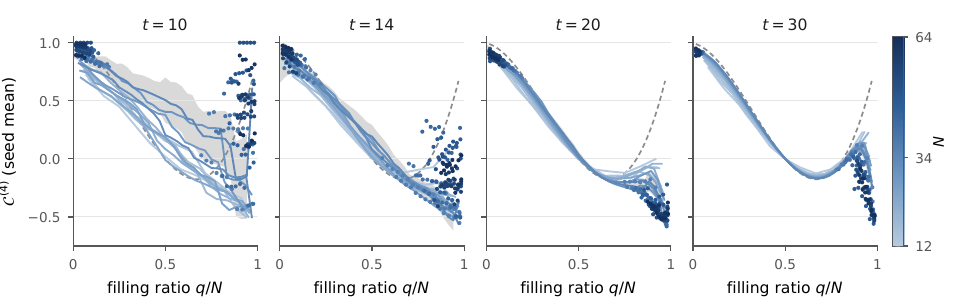}
  \caption{Exact $\mathcal{C}^{(4)}$ (mean over gate seeds) against the filling ratio $q/N$ at $t = 10, 14, 20, 30$,
  colored by $N$. Lines: full charge scans, $N = 12$--$34$. Dots: early and late tails, $N = 36$--$64$. Grey band:
  seed spread ($\pm1\sigma$) at $N = 34$. Dashed: late-time thermal value at $N = 64$. Curves for different $N$
  collapse in $q/N$ once the circuit is well past light-cone contact ($t \ge 20$). At $t = 10$, and in the
  late-filling band at $t = 14$, the large-$N$ circuits are still close to contact and scatter.}
  \label{fig:c4-collapse}
\end{figure}

\Cref{fig:c4-collapse} shows the seed-averaged exact values against the filling ratio $q/N$ at four depths. Curves
for different $N$ fall on top of each other: at fixed depth, $\mathcal{C}^{(4)}$ depends on $N$ mainly through $q/N$.
The collapse is cleanest at late times ($t = 20, 30$), where $N = 12$ to $64$ agree across the bulk, and it degrades
near the edges $q/N \to 0, 1$, where a few particles or holes follow their own physics. At $t = 10$ it fails. The
depth at which the butterfly's light cone first reaches the measured qubit, $t_{\rm contact}$, ranges from 4 to 10
across our circuits, so at a fixed early $t$ circuits of different $N$ are at different stages of the initial
dive. The proper variable is the depth past contact, $\tau = t - t_{\rm contact}(N)$, which is what prior~1 uses
below; the figure is plotted against $t$ to keep it simple.

The late-filling band used for the advantage claim, $q/N \approx 0.75$--$0.9$ at $t = 14$, lies in this transient
regime at large $N$. For $N \le 38$ the seed-to-seed spread there is $0.03$--$0.07$ and the seed means sit near
$-0.3$. For $N = 40$--$64$ the spread grows to $0.1$--$0.4$ and the seed means scatter between $-0.4$ and $+0.3$
from one $N$ to the next. The spread is largest for the sizes where $t = 14$ is only 4--6 layers past contact
($N = 40, 44, 48, 50$, and the hardware size $N = 64$ with $\tau = 5$), where the 20 seeds at $q = 56, 57$ differ
by $0.22$ (standard deviation). The value of a given circuit in the band is therefore not fixed by $N$ and $q/N$; it
has to be inferred instance by instance, which is what prior~2 attempts, and this intrinsic spread is why its band
stays wide (\cref{fig:advantage-prior}).

\subsection{Prior 1: extrapolation in $N$ and $t$}
Two exact facts anchor the model. First, $\mathcal{C}^{(4)} = 1$ identically until the butterfly's light cone
reaches $M$, so we measure depth on the clock $\tau = t - t_{\rm contact}(N)$, with $t_{\rm contact}$ computed
exactly from the circuit. Second, the late-time limit is the closed-form thermal value $H(N, q) = g + f$ of
\cref{thm:c4_stated}, so the model only has to learn how the curve gets there. Plotted against filling $\nu = Q/N$ and
$\tau$, the exact data show the same trajectory at every $N$: a fast dive to a plateau, a delay, and a slow
recovery toward $H$. At the band of interest, $\nu \approx 0.8$, the plateau sits at $-0.32 \pm 0.04$ with no
measurable $N$ dependence. Prior~1 encodes this phenomenology directly,
\begin{equation}
    \mathcal{C}^{(4)}(\tau) \;=\; P + (1-P)\,e^{-(\tau/T_1)^{\beta}} \;+\; (H - P)\,\bigl[1 - e^{-(\tau - t_1)_+/T_2}\bigr],
\end{equation}
where the plateau $P$, dive time $T_1$, delay $t_1$ and recovery time $T_2$ are smooth low-order functions of $q$ and
$\log_2 N$, fitted by weighted least squares. Within a few holes of the fully occupied edge
($h \equiv N - q \le 5$), where the tails follow their own physics, the fit is matched in hole number rather than
filling. The predictive variance is a sum of three named terms,
$\sigma^2 = \sigma^2_{\rm seed} + \sigma^2_{\rm graph} + \sigma^2_{\rm model}$: seed-to-seed spread,
graph-to-graph spread, and model uncertainty. The model term is built from finite differences with respect to the
scaling laws the data cannot pin, so it grows with extrapolation distance. Predictions are truncated to $[-1, 1]$.
We selected this form over two alternatives, a Haar diagonal/off-diagonal mechanism model and a nonparametric
donor ensemble. The three tie on hold-out error, but only this form reproduces the $N$-independent plateau, lands on
the Haar value and keeps its uncertainty growing with extrapolation distance.

We validate prior~1 on seven held-out sets, each removed from the fit: full scans at $N = 32, 34$, the band at
$N = 36, 38$, the $N = 64$ tails, the $N = 72$--$200$ tails, all depths $t \ge 24$, and other graph realizations. Over
about $6\times10^{3}$ held-out points the $1\sigma$ and $2\sigma$ coverages are $0.76$ and $0.97$, against nominal
$0.68$ and $0.95$, so the bands are calibrated to slightly conservative.

\subsection{Prior 2: conditioning on the exact tails}
Prior~1 describes the ensemble; the hardware measures one circuit. The deviation of a given seed from the ensemble
mean is correlated across charges, so the seed's own exact tails carry information about its value in the band. We
model this deviation as a Gaussian process in hole units, with a powered-exponential kernel whose correlation
length (4--10 charges at $N \le 64$, shrinking with $\tau$) and early-time common mode are fitted to the
multi-seed data. Prior~2 is prior~1 conditioned, through this kernel, on the exact values at the seed's early and
late charges. The conditioning is noiseless, so the posterior passes through every conditioned value with zero width.
In leave-one-seed-out validation (290 band points, $N = 28$--$38$, $t = 10$--$20$), conditioning removes half of the
error variance, reducing the RMS error from $0.145$ to $0.102$ at coverages $0.76$ and $0.96$.

\subsection{The advantage instance and larger $N$}
\begin{figure}[!htbp]
  \centering
  \includegraphics[width=\linewidth]{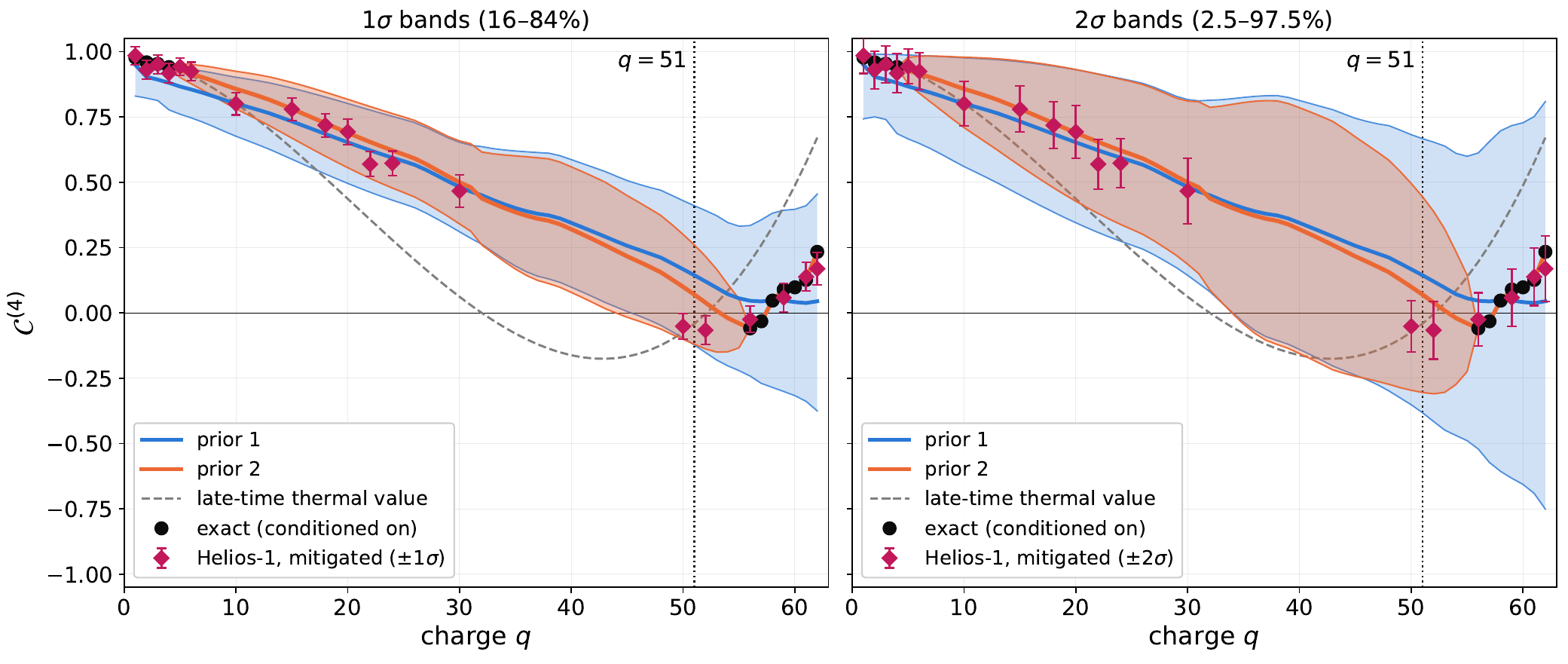}
  \caption{Bayesian prediction for the advantage instance ($N=64$, $t=14$, seed 11685), the ``sperm whale'' plot.
  Blue: prior~1, extrapolated from exact data at smaller $N$. Orange: prior~2, prior~1 conditioned on this seed's exact
  values at $q = 1$--$4$ and $56$--$62$ (black circles), where its band collapses to zero width. Left panel: $1\sigma$
  (16--84\%) bands; right panel: $2\sigma$ (2.5--97.5\%). The dashed grey curve is the late-time thermal value; $q = 51$
  is dotted. At $q=51$ the prediction tightens from $+0.145 \pm 0.268$ (prior~1) to $+0.071 \pm 0.191$ (prior~2),
  still about four times wider than the hardware uncertainty. Diamonds: mitigated Helios-1 values, shown for
  comparison and not used by either prior.}
  \label{fig:advantage-prior}
\end{figure}

\Cref{fig:advantage-prior} shows both priors for the hardware instance, $N=64$, $t=14$, seed 11685, with prior~2
conditioned on the 11 exact charges $q = 1$--$4$ and $56$--$62$. Because the prior~2 band is broad across the bulk of
the charge range and pinches to zero width where it meets the exact values at either end, the figure resembles a
sperm whale, and we refer to it as the ``sperm whale'' plot. At $q = 51$ ($q/N \approx 0.8$) prior~1 gives
$+0.145 \pm 0.268$ and prior~2 gives $+0.071 \pm 0.191$. Conditioning on the tails pulls the mean down and narrows the
band by about $30\%$, but the band remains about four times wider than the hardware uncertainty at $q=50$. The
narrowing is limited because the band at $q \approx 51$ lies 5--8 charges from the nearest exact anchor, about one
correlation length, so the tails constrain it only partially.

This classical competitor weakens as $N$ grows. The exactly computable tails stay a fixed few charges from the
edges, while the advantage band at $\nu = q/N \approx 0.8$ moves $0.2N$ charges away. At $N = 98$--$200$ the tails lie
16--38 charges from the band, and prior~2 reduces to prior~1. 
Prior~1's exact data at $q/N \approx 0.8$ thin out above $N = 38$ (one to three seeds per point up to $N \approx 50$ at
$t = 14$) and stop well short of $N = 64$, so its band values at larger $N$ rest on extrapolating a parametric fit.
Its predictions
for the deep tails at $N \ge 112$, made from $N \le 64$, are already biased by $+0.3$ to $+0.6$. The hardware cost, by
contrast, depends only on the circuit size.

\section{Charge-conserving TNS simulation: method and results}
\label{app:tns-results}

This appendix describes the TNS method and collects the results that support the main-text claims of Section~\ref{sec:classical-tns}: the observed
$\chimin(q, t)$ grid, sensitivity of the extrapolated hardware-target
cost to the convergence tolerance $\delta$ and to the fit window,
runtime and memory extrapolation details, and a discussion of the
sub-exponential regime that limits the extrapolation from above.  All
numbers use the single realization of the $(N=64, k=5)$ random
circuit ensemble that was run on hardware, i.e.\ the same
$(\text{seed}, \text{seed\_graph})$ pair throughout.  We simulate it
on both sides of the charge range: the dilute side, $q = 0$--$20$,
and the late side, $q = 44$--$62$, which contains the advantage band
and the advantage instance $q = 50$ (Section~\ref{sec:quantum_sim}).
On the late side the natural variable is the number of holes
$h \equiv N - q$.  A sector with $h$ holes has the same dimension as
a sector with $h$ charges, so $\chimin$ is expected to depend mainly
on the distance from the nearest edge, but the two sides are not
mirror images of each other on a fixed branch $z_\psi$
(Appendix~\ref{app:diag_regimes}), and we therefore measure the late
side directly.

\subsection{$U(1)$-symmetric tensor network state}
\label{app:tns-method}

We simulate the circuits with an arbitrary-geometry tensor network
state (TNS)~\cite{tns_review, verstraete_cirac_peps_original, tindall_fishman_bp}.  Since every gate of $U(t)$ commutes
with the total charge, we use a $U(1)$-symmetric representation in
which each tensor is stored as a block-sparse object indexed by the
charges flowing through its legs~\cite{u1_tns}, implemented with the
\textsc{symmray}~\cite{symmray} library with contractions dispatched
via \textsc{quimb}~\cite{quimb} on a PyTorch backend~\cite{pytorch}.
Only blocks satisfying local charge conservation are stored or
manipulated, which reduces both memory and floating-point cost per
gate relative to a dense TNS at the same bond dimension.

\subsubsection{Tree topology and circuit transpilation}
\label{app:tns-topology}

Similar to the method in Ref.~\cite{hqap_2025}, we
transpile each circuit onto a tree topology consisting of three
binary subtrees joined at a single shared root, so that the root and
every internal node have degree three.  The transpilation uses the Sabre method~\cite{sabre},
inserting SWAP layers so that every two-qubit gate acts between
nearest neighbours on the tree while preserving the circuit unitary.
The loop-free topology keeps local expectation values exactly
contractible at cost polynomial in $\chi$.  Gates are applied with
the reduced-split scheme~\cite{reduced_split}, with truncation
performed by an SVD that returns each bond to at most $\chi_{\max}$;
all decompositions respect the $U(1)$ block structure.

\subsubsection{Branch decomposition under $X_B$ gates}
\label{app:tns-branching}

The two $X_B$ operators in the OTOC operator string are the only
symmetry-breaking gates in the circuit.  Applied to a state in a
definite charge sector, an $X_B$ splits it into a superposition of
two states with charges $q \pm 1$:
\begin{equation}
    X_B \ket{\psi}
    \;=\;
    X_B\bigl(P^{0}_B + P^{1}_B\bigr) \ket{\psi}
    \;=\;
    \ket{\psi_{+}} \,+\, \ket{\psi_{-}},
    \label{eq:app-x-split}
\end{equation}
where $P^{s}_B$ is the projector onto occupation $s$ at site $B$.
The two resulting kets are orthogonal (they lie in different charge
sectors) and each is manifestly $U(1)$-symmetric with a definite total
charge.  We represent them by two independent tree tensor networks
(``branches''), and continue to evolve each branch separately under
the subsequent symmetric gates.

Applying this procedure at both $X_B$ operators yields up to four
branches by the end of the circuit, labelled by the two sign choices
$s_1, s_2 \in \{+, -\}$ at the first and second $X_B$ respectively,
with total charges
\begin{equation}
    \bigl\{\, q - 2,\; q,\; q,\; q + 2 \,\bigr\}
    \label{eq:app-branch-charges}
\end{equation}
for $(s_1 s_2) = (--), (+-), (-+), (++)$.  Note that the two middle
branches share the same total charge but originate from distinct
histories; they are stored separately.  The per-branch bond dimension
is set globally for a given run, and the truncation error in each
branch is independent, so the simulation cost scales linearly in the
number of branches, giving a factor of $\sim 4$ over a comparable
symmetry-preserving evolution.

At each branching event the two children carry unequal weight.  We
track this weight through the norm ratio
\begin{equation}
    w_{s} \;=\; \bra{\psi} P^{s}_B \ket{\psi}^{1/2},
    \qquad s \in \{+, -\},
    \label{eq:app-branch-weight}
\end{equation}
which is the classical amplitude of measuring $s$ at the branching
site.  Under exact evolution this satisfies $w_+^2 + w_-^2 = 1$; in
practice truncation causes a small deficit which we track.  Each
branch stores its cumulative weight
$W_{s_1 s_2} \equiv w^{(1)}_{s_1} w^{(2)}_{s_2}$, which enters the
weighted estimator defined below.

\subsection{OTOC estimators and the $\Cspread$ convergence diagnostic}
\label{app:tns-estimators}

At the end of the operator string the OTOC is the expectation value
of a single $Z_M$ in the final state
$\ket{\Psi} = \sum_{s_1 s_2} \ket{\psi_{s_1 s_2}}$.  Charge
conservation eliminates most matrix elements: since $Z_M$ commutes
with $Q$, only branch pairs of equal total charge survive.  Among the
charges in Eq.~(\ref{eq:app-branch-charges}) only the two middle
branches share a charge, and the surviving contributions are
\begin{align}
    \mathcal{C}^{(4)}_q(t) \;=\;
       & \sum_{s_1 s_2} \bra{\psi_{s_1 s_2}} Z_M \ket{\psi_{s_1 s_2}}
         \nonumber \\
       &{}+\, 2\,\operatorname{Re} \bra{\psi_{-+}} Z_M \ket{\psi_{+-}}.
    \label{eq:app-otoc-branch-decomp}
\end{align}
The four ``diagonal'' terms are per-branch expectation values,
evaluated independently.  The ``cross term'' couples the two
same-charge branches and requires that they be brought into a common
representation before contraction; in the multi-device implementation
used here we co-locate the two branches on the same device before
evaluating this term.

The truncated evolution can introduce a norm deficit
$\braket{\Psi}{\Psi} < 1$ and a mismatch between the branch norms
returned by the tree tensor networks and the cumulative weights
$W_{s_1 s_2}$ carried through the branching procedure.  To handle
both effects we report three variants of the OTOC estimator:
\begin{itemize}
    \item \emph{Raw OTOC} $C^{\rm raw}$, defined as
        Eq.~(\ref{eq:app-otoc-branch-decomp}) evaluated directly on
        the (unnormalised) branch states as returned by the truncated
        evolution.  Closest to the definition of the OTOC but
        sensitive to truncation-induced norm errors.
    \item \emph{Normalised OTOC} $C^{\rm norm}$, obtained by dividing
        $C^{\rm raw}$ by the full-state norm
        $\braket{\Psi}{\Psi}$ expanded into the same branch structure.
        This removes the leading norm-deficit effect of truncation.
    \item \emph{Weighted OTOC} $C^{\rm wt}$, in which each branch
        expectation value is rescaled by $W_{s_1 s_2}^{2}$ and the
        cross term by $W_{-+} W_{+-}$, making explicit use of the
        amplitude information carried through the branching
        procedure.
\end{itemize}
In the $\chi \to \infty$ limit all three estimators are equal; at
finite $\chi$ they differ by contributions of order the truncation
error.  Their relative spread
\begin{equation}
    \Cspread(\chi; q, t)
    \;\equiv\;
    \frac{\sigma\bigl(C^{(i)}(\chi)\bigr)}{\overline{C^{(i)}(\chi)}}
    \label{eq:app-cspread}
\end{equation}
(with $\sigma$ the standard deviation and the overline the mean over
the three estimators) is therefore a per-run diagnostic that requires
no reference solution.  We define the required bond dimension at
tolerance $\delta$ by
\begin{equation}
    \chimin(q, t;\, \delta)
    \;\equiv\;
    \min\bigl\{\, \chi \,:\, \Cspread(\chi; q, t) < \delta \,\bigr\}.
\end{equation}
The paper uses $\delta = 0.01$; sensitivity to this choice is discussed
in Appendix~\ref{app:tns-results}.

\begin{figure}[t]
    \centering
    \includegraphics[width=0.85\linewidth]{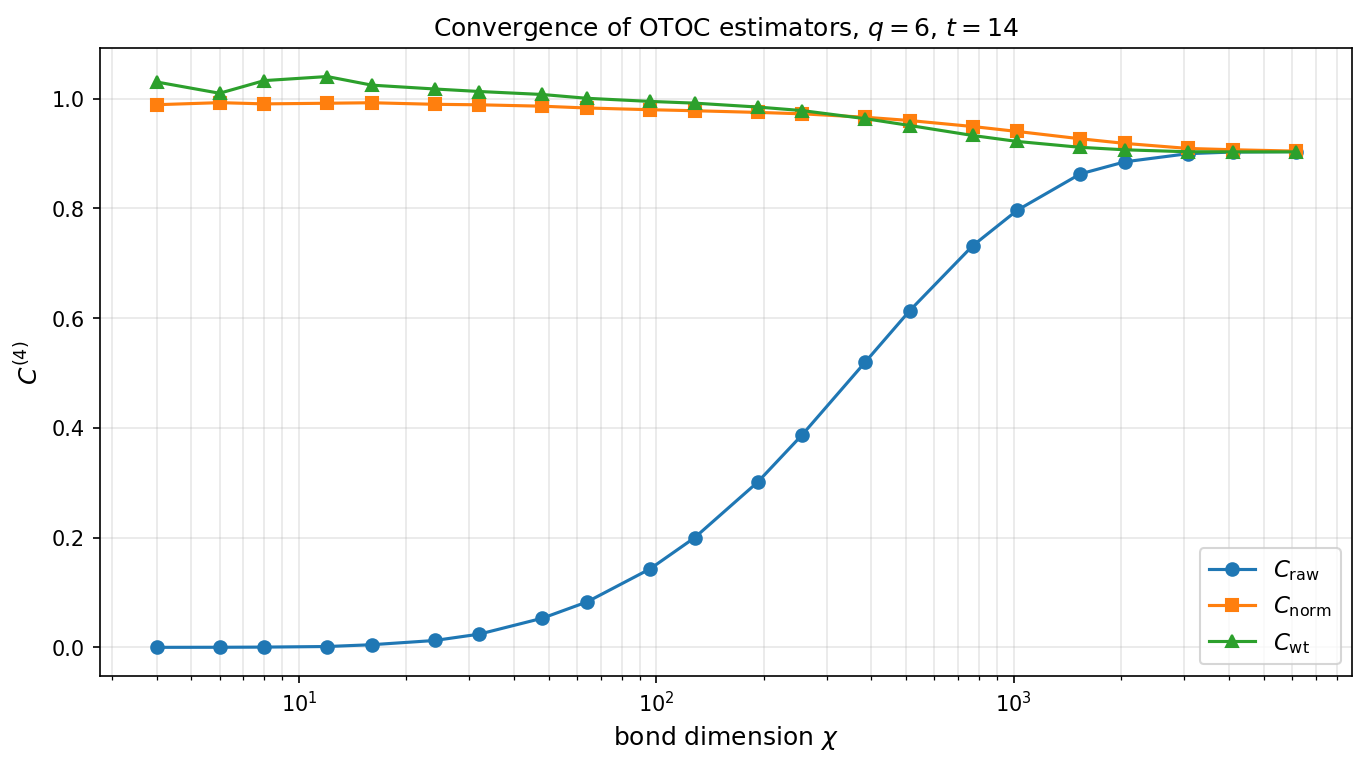}
    \caption{The three OTOC estimators $C_{\rm raw}$, $C_{\rm norm}$,
    and $C_{\rm wt}$ as functions of the bond dimension $\chi$ at
    $(q, t) = (6, 14)$.  At small $\chi$ the estimators disagree by
    order unity; they converge to a common value near
    $\chi \approx 3 \times 10^3$, where $\Cspread$
    (Eq.~\ref{eq:app-cspread}) first drops below $0.01$.  This
    large-$\chi$ convergence is characteristic of the mid-$q$,
    high-$t$ cells that anchor our extrapolation.}
    \label{fig:app-estimators-vs-chi}
\end{figure}

Figure~\ref{fig:app-estimators-vs-chi} shows a representative
convergence trace at $(q, t) = (6, 14)$.  At low $\chi$ the three
estimators disagree by tens of percent (in particular, $C_{\rm norm}$
sits near unity at every $\chi$ tested and would appear ``converged''
if used in isolation).  They collapse onto a common value near
$\chi \approx 3 \times 10^3$, which is the empirical value of
$\chimin$ at this $(q, t)$ under $\delta = 0.01$.  The mutual
agreement across three formulations of the same quantity is the
reason we use $\Cspread$ rather than any single estimator's absolute
value as the convergence criterion.

\subsection{Implementation and cost notes}
\label{app:tns-implementation}

The memory footprint of a single branch is dominated by the site
tensors of the tree, whose dense size grows with both the bond
dimension and the site's coordination number; the $U(1)$ block
structure reduces this substantially in practice.  Empirically, the
persistent state memory grows as $\chi^{p}$ with
$p \approx 1.8$--$2.4$ across the $(q, t)$ range we measured, and
the peak memory during evolution (which additionally includes
transient decomposition workspace) tracks the same power of $\chi$
with a roughly constant overhead factor of $3$ to $7\times$.  The
four-branch decomposition is embarrassingly parallel between the
second $X_B$ gate and the final measurement, and in our multi-GPU
implementation each branch is placed on its own device with a single
cross-branch migration at the end for the cross-term contraction.

\subsection{Summary of results}
\label{app:tns-overview}

The simulator computes three estimators of the OTOC ($C_{\rm raw}$,
$C_{\rm norm}$, and $C_{\rm wt}$) that agree exactly in the
$\chi \to \infty$ limit but differ when truncation is significant.
Their relative spread
$\Cspread \equiv \sigma\bigl(C^{(i)}\bigr) / \overline{C^{(i)}}$
is therefore a per-run diagnostic of convergence that requires no
reference solution.  We say a circuit is converged at bond dimension
$\chi$ when $\Cspread(\chi) < \delta$, and define $\chimin(q, t)$ as
the smallest such $\chi$.  We use $\delta = 0.01$, chosen in the
middle of a plateau where the extrapolated runtime is insensitive to
the exact choice of $\delta$ (Appendix~\ref{app:tns-threshold}).

\begin{figure}[t]
    \centering
    \includegraphics[width=\linewidth]{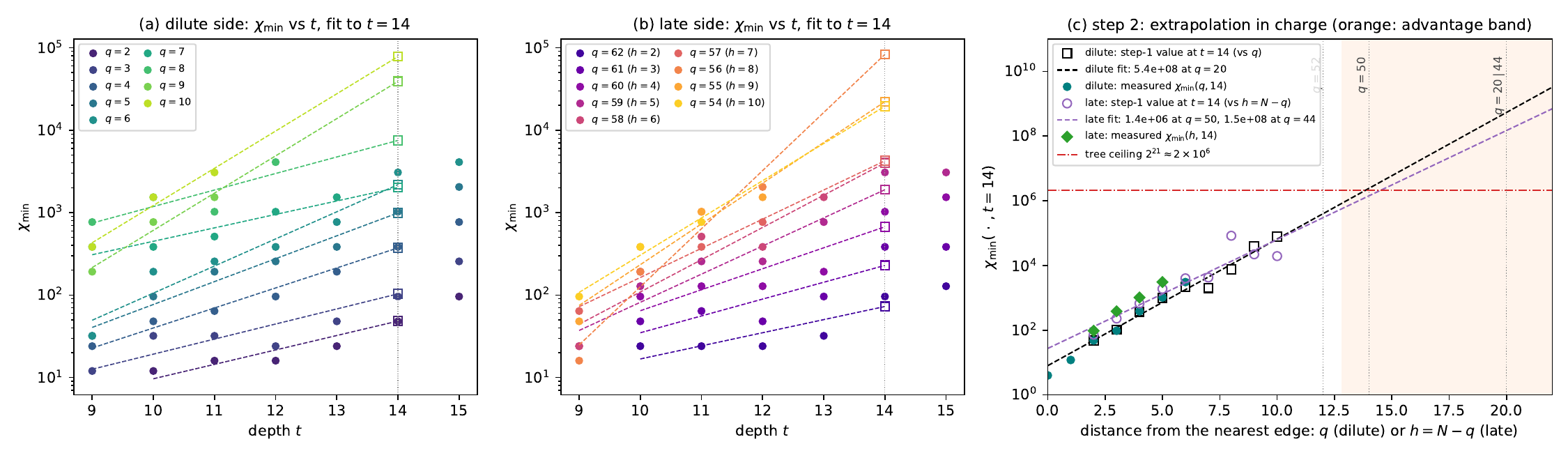}
    \caption{Two-step extrapolation of the required bond dimension to
    the hardware depth $t = 14$ on both sides of the charge range.
    (a) Dilute side: measured $\chimin$ vs $t$ at each $q$ (circles)
    with per-$q$ log-linear fits (dashed) evaluated at $t = 14$
    (open squares).  (b) The same on the late side, $q = 54$--$62$.
    (c) Step-1 values at $t = 14$ against the distance from the
    nearest edge, $q$ (dilute, open squares) or $h = N - q$ (late,
    open circles), with log-linear fits (dashed) and the directly
    measured $\chimin(\cdot, 14)$ (filled markers).  The late fit gives
    $\chimin \approx 1.4 \times 10^{6}$ at the advantage instance
    $q = 50$, close to the tree ceiling $2^{21}$ (dash-dotted); the
    dilute fit gives $5 \times 10^{8}$ at $q = 20$.  Shaded: the
    advantage band $0.6N \le q \le 0.8N$.}
    \label{fig:tns-extrap}
\end{figure}

To quantify the cost of pushing the TNS to the hardware depth
$t = 14$, we fit $\ln \chimin(q, t)$ as a log-linear function of $t$
at each $q$, evaluate at $t = 14$, and then fit a second log-linear
function through the resulting values in the distance from the
nearest edge, $q$ on the dilute side and $h$ on the late side.
Figure~\ref{fig:tns-extrap} shows both steps on both sides.  On the
dilute side this gives $\chimin(20, 14) \approx 5 \times 10^{8}$,
and a per-$(q, t)$ two-term runtime model $\tau(\chi) = A + B \chi^p$
fit to over 1500 single-H100 runs converts this to $\sim 50$ years of
wall-clock time per single OTOC value.  A simpler one-step fit that
is log-linear in $q$ at fixed $t = 14$, using only the low-$q$ data
where the exponential scaling is cleanest, gives
$\chimin \approx 9 \times 10^{9}$ and $\sim 1300$ years.  On the late
side the same two-step procedure gives
$\chimin \approx 1.4 \times 10^{6}$ at the advantage instance
$q = 50$ ($h = 14$) and $1.5 \times 10^{8}$ at the mirror charge
$q = 44$ ($h = 20$) (Appendix~\ref{app:tns-extrap}).  We caution
that entanglement growth is bounded from above by both the circuit
depth and the tree geometry, so $\chimin$ must eventually plateau in
both $q$ and $t$ at values below the geometric ceiling
$\chi \le 2^{\lfloor N/3 \rfloor} = 2^{21} \approx 2 \times 10^{6}$
for our tree; the late-side value at $q = 50$ lies within a factor of
$1.5$ of this ceiling.  Sub-exponential growth in $q$ at fixed $t$ is
already visible in the shallow-depth data
(Appendix~\ref{app:tns-plateau}), and would only reduce the
extrapolated $\chimin$ toward that ceiling; even at the ceiling,
however, the wall-clock cost remains years-scale and the state memory
footprint remains well beyond any existing platform.

\subsection{Direct simulation reach}
\label{app:tns-direct-reach}

\begin{figure}[t]
    \centering
    \includegraphics[width=\linewidth]{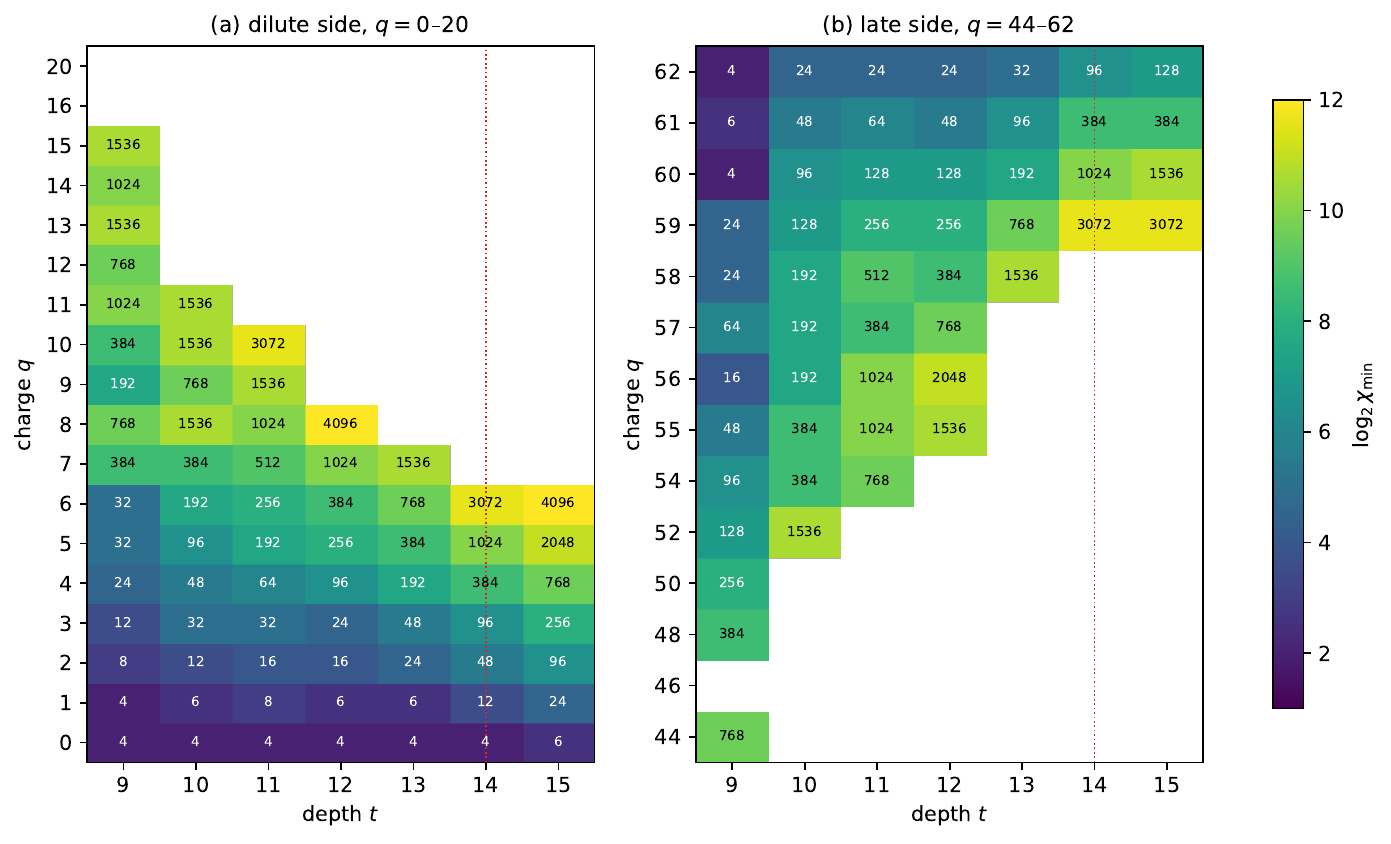}
    \caption{Directly observed $\chimin(q, t)$ at convergence tolerance
    $\delta = 0.01$ over $t \in [9, 15]$, on (a) the dilute side,
    $q \in [0, 20]$, and (b) the late side, $q \in [44, 62]$.  Cells
    are labelled with the smallest converged $\chi$ from our dataset;
    blank cells are non-converged.  The hardware depth $t = 14$
    (dotted) is reached only within five sites of either edge; the
    cost at the dilute target $q = 20$ and at the advantage instance
    $q = 50$ must be extrapolated (Fig.~\ref{fig:tns-extrap}).}
    \label{fig:app-chi-min-heatmap}
\end{figure}

Figure~\ref{fig:app-chi-min-heatmap} shows $\chimin(q, t)$ across the
$(q, t)$ grid at the paper threshold $\delta = 0.01$, on the dilute
side (a) and the late side (b).  Blank cells are non-converged: our largest run at those $(q, t)$ had
$\Cspread > \delta$.  Our dataset spans over 1600 individual runs
across a 64-core AMD CPU, a single H100 GPU, and a $4\times$A100
Azure node, reaching bond dimensions of $\chi \le 2048$ on the H100
(memory-limited), $\chi \le 6144$ on the CPU (time-limited), and
$\chi \le 1536$ on the $4\times$A100 node (bounded by an early-stage
integration issue we plan to address in future work).  The most
memory-intensive individual job is $q = 15$, $t = 14$, $\chi = 1536$
on $4\times$A100 (peak $\approx 293$~GB across four GPUs, wall-clock
$\approx 3$~hours), and the longest single-node job is $q = 10$,
$t = 15$, $\chi = 3072$ on the CPU ($14$~hours, $\approx 105$~GB
persistent state).  These numbers describe the dilute-side dataset;
the late-side runs were made separately on $4\times$A100 nodes, with
$\chi \le 3072$.

On the late side (Fig.~\ref{fig:app-chi-min-heatmap}(b)) the
simulation at $t = 14$ converges only within five holes of the full
edge, with $\chimin = 96$, $384$, $1024$ and $3072$ at $h = 2$--$5$
($q = 62$--$59$), two to four times the dilute-side values at the same
distance from the edge ($48$, $96$, $384$ and $1024$ at
$q = 2$--$5$).  Further from the edge the largest converged depth
falls as holes are added: $t = 13$ at $q = 58$, $t = 12$ at
$q = 55$--$57$, $t = 11$ at $q = 54$, $t = 10$ at $q = 52$, and
$t = 9$ at $q = 50$, $48$ and $44$ (the runs at $q = 46$ did not
converge).  At the advantage instance $q = 50$ the converged
simulations therefore stop five cycles short of the hardware depth.

\subsection{Threshold sensitivity and the $\delta$-plateau}
\label{app:tns-threshold}

The tolerance $\delta$ is the only free parameter in the definition
of $\chimin$.  Tightening $\delta$ demands stricter agreement among
the three estimators, and therefore returns a larger $\chimin$ at
each $(q, t)$.  For the paper we use $\delta = 0.01$, which sits
inside a plateau of stable predictions running roughly
$\delta \in [0.005, 0.02]$.  Within this range the extrapolated
$\chimin(q_{\rm hw}, t_{\rm hw})$ varies by less than a factor of
two.  Below $\delta \approx 0.003$ we run out of converged rows at
moderate $q$ and the extrapolation becomes unstable; above
$\delta \approx 0.05$ the accepted-as-converged rows include values
where the three estimators disagree substantially, and the reported
$\chimin$ drops artificially.  Reporting numbers at $\delta = 0.01$
therefore avoids both failure modes.

\subsection{Extrapolation of $\chimin$ to the hardware target}
\label{app:tns-extrap}

Beyond the reachable region we extrapolate $\chimin$ using a
two-step procedure.  For each $q$ that has at least three measured
$\chimin$ points across $t$, we fit
\begin{equation}
    \ln \chimin(q, t) \;\approx\; m_q\, t \,+\, c_q
    \label{eq:app-chi-min-t-fit}
\end{equation}
by ordinary least squares and evaluate at the target depth
$t = t_{\rm hw} = 14$.  This yields a set of predicted $\chimin$
values, one per measured $q$, which we then fit log-linearly in $q$
and extrapolate to $q = q_{\rm hw} = 20$:
\begin{equation}
    \ln \chimin(q_{\rm hw}, t_{\rm hw})
    \;=\; \alpha\, q_{\rm hw} \,+\, \beta.
    \label{eq:app-chi-min-Q-fit}
\end{equation}
The two-step procedure decouples the well-behaved $t$-dependence
(which we observe over the full window $t = 9$--$15$ at low $q$) from
the noisier $q$-dependence at high $q$, and is more robust than a
single joint fit in $(q, t)$.  We refer to this as the
\emph{two-step} extrapolation.

We also report a simpler \emph{one-step} extrapolation that fits
$\ln \chimin$ log-linearly in $q$ at fixed $t = t_{\rm hw}$, using
only the measured $t = 14$ data with $q \ge 2$ (the $q = 0, 1$ rows
sit at the smallest bond dimensions in our grid and would
artificially steepen the fit).  Since $\chimin(q, t = 14)$ is only
directly observed for $q \le 6$ (at higher $q$ the simulation does
not converge at any bond dimension we can reach), the one-step fit
uses five measured points in a regime where the exponential $q$
scaling is cleanest.  It gives a larger $\chimin$ than the two-step
fit because the two-step version's per-$q$ $t$-fits at mid-$q$
($q = 7$--$10$) are pulled down by finite-$\chi$ effects at high $q$
and shallow $t$, reducing the effective slope of the final
$q$-direction fit.  We report the range
\begin{equation}
    \chimin(20, 14) \;\in\; [\,5 \times 10^{8},\; 9 \times 10^{9}\,],
\end{equation}
with the two endpoints corresponding to the two-step and one-step
extrapolations respectively.

\begin{figure}[t]
    \centering
    \includegraphics[width=0.7\linewidth]{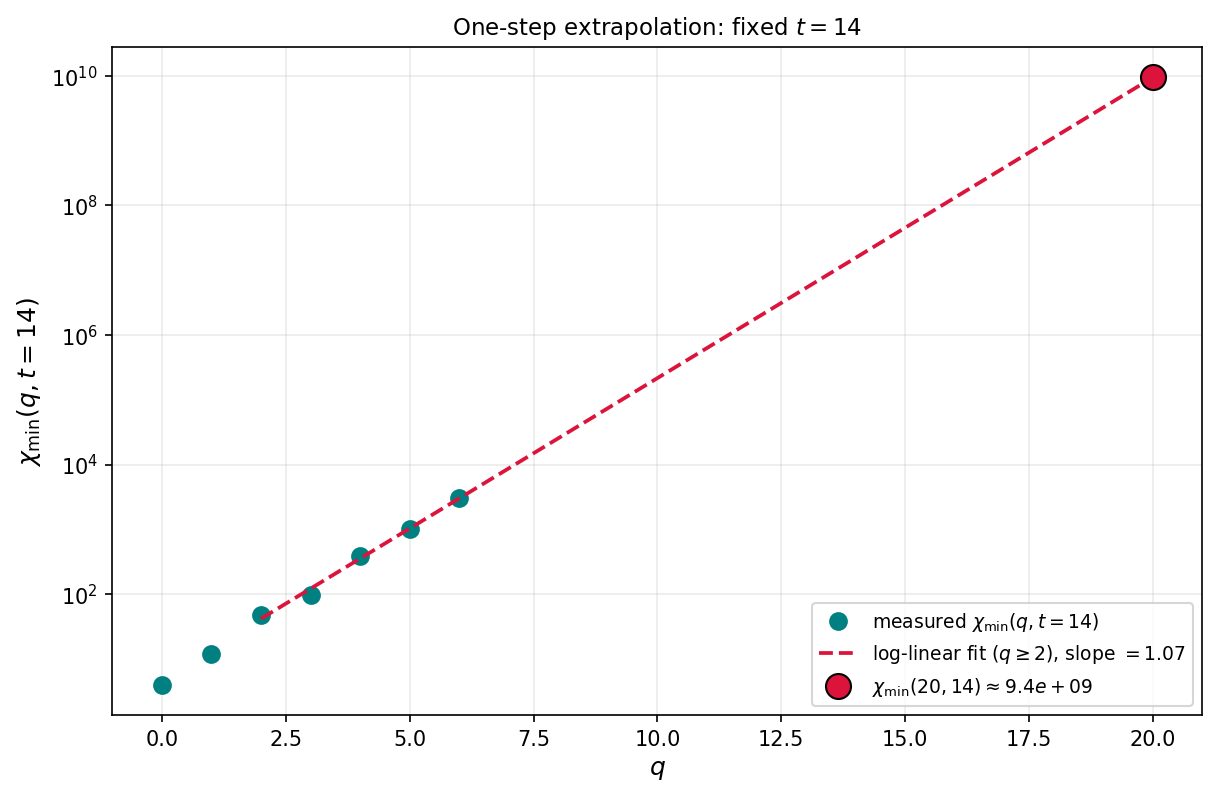}
    \caption{One-step extrapolation: measured $\chimin(q)$ at fixed
    $t = 14$ with a log-linear fit over $q \ge 2$, extrapolated to
    the hardware target.  The steeper slope relative to
    Fig.~\ref{fig:tns-extrap}(c) reflects the fact that the fit uses
    only directly-measured points at the target depth, where the
    exponential scaling in $q$ is cleanest.}
    \label{fig:app-extrap-one-step}
\end{figure}

The two-step extrapolation is shown in
Fig.~\ref{fig:tns-extrap}(a,c); the per-$q$ predicted values follow a
clean log-linear trend through most of the accessible range, and the
final $q$-fit through them extrapolates to
$\chimin \approx 5 \times 10^8$ at the hardware target.
Figure~\ref{fig:app-extrap-one-step} shows the one-step
extrapolation.

On the late side we apply the two-step procedure with $h$ in place of
$q$.  For each $h = 2$--$10$ ($q = 62$--$54$) we fit $\ln \chimin$
linearly in $t$, with the same selection as on the dilute side, and
evaluate the fit at $t = 14$ (Fig.~\ref{fig:tns-extrap}(b)).  A
log-linear fit in $h$ through the nine predictions
(Fig.~\ref{fig:tns-extrap}(c)) grows by a factor of about $2.2$ per
added hole, against $2.5$ per added charge on the dilute side, and
gives $\chimin(\cdot, 14) \approx 1.4 \times 10^{4}$,
$3 \times 10^{5}$, $1.4 \times 10^{6}$ and $1.5 \times 10^{8}$ at
$q = 56$, $52$, $50$ and $44$ ($h = 8$, $12$, $14$ and $20$).  The
late-side fit lies above the dilute-side fit near the edge, by a
factor of about $2.6$ at a distance of two sites, and the two fits
cross at a distance of about ten sites.  At the advantage instance
$q = 50$ the required bond dimension is more than two orders of
magnitude beyond the largest in our dataset and within a factor of
$1.5$ of the tree ceiling (Appendix~\ref{app:tns-plateau}).  We do not
apply the one-step fit on the late side, since $\chimin(h, 14)$ is
measured only at $h = 2$--$5$; these four values rise faster with $h$,
by factors of $2.7$ to $4$ per hole, than the two-step slope.

\subsection{Runtime and memory models}
\label{app:tns-cost-models}

\begin{figure}[t]
    \centering
    \includegraphics[width=\linewidth]{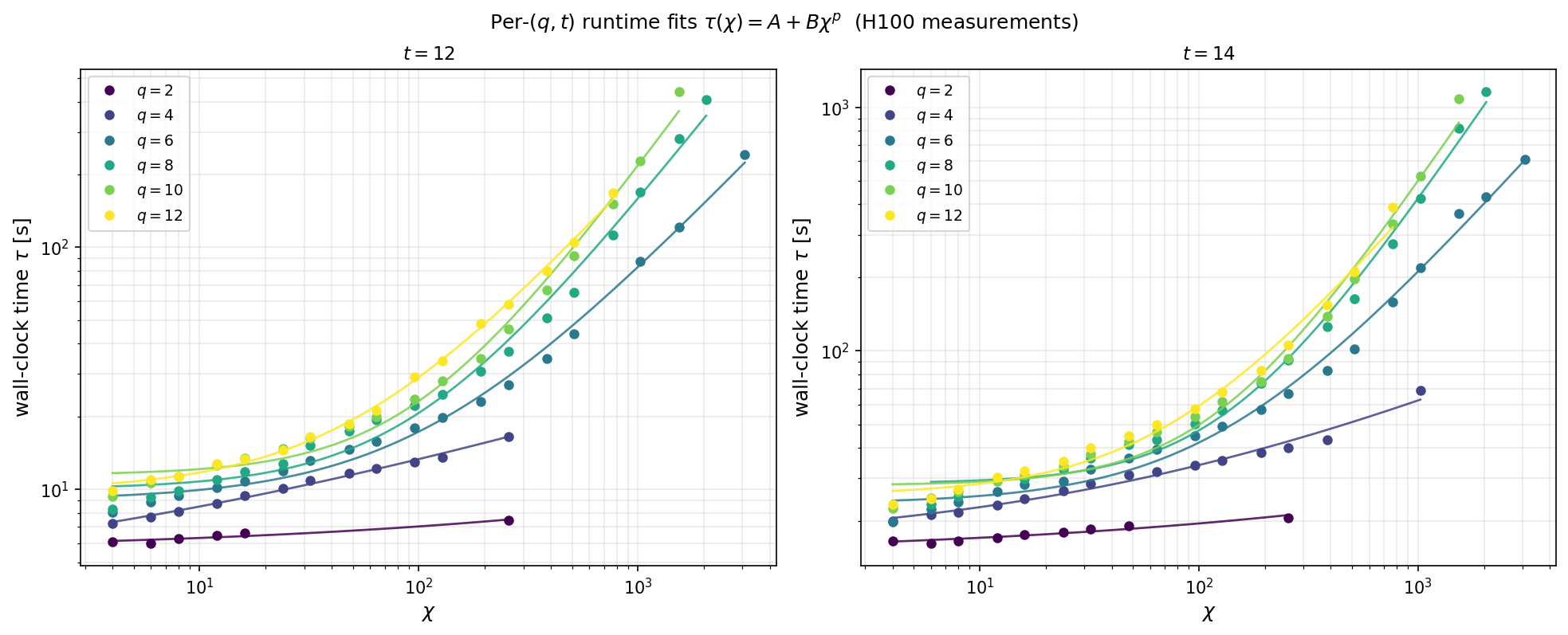}
    \caption{Measured wall-clock simulation time versus bond
    dimension at $t = 12$ (left) and $t = 14$ (right) for a range of
    charges, together with the per-$(q, t)$ two-term fits of
    Eq.~(\ref{eq:app-runtime-fit}).  All measurements are single-H100
    runs.}
    \label{fig:app-runtime-fits}
\end{figure}

To convert $\chimin$ into a wall-clock runtime we fit a two-term
model to the measured full simulation time $\tau(\chi)$ at each
$(q, t)$:
\begin{equation}
    \tau(\chi; q, t) \;=\; A_{q,t} \,+\, B_{q,t}\, \chi^{p_{q,t}}.
    \label{eq:app-runtime-fit}
\end{equation}
All timing data entering these fits comes from runs on a single H100
GPU; runs on other platforms (a large-memory CPU node and a
$4\times$A100 node, used to extend the reach in $\chi$) contribute to
the $\chimin$ grid but are excluded from the timing fits so that the
runtime model reflects a single, consistent device.
Figure~\ref{fig:app-runtime-fits} shows the fits at two depths.  At
small $\chi$ the cost is dominated by per-gate overhead
($p \approx 0.3$); at large $\chi$ it enters a $\chi$-bound regime
with $p_{q,t} \in [1.0, 1.3]$.  For a target $(q, t)$ we evaluate
Eq.~(\ref{eq:app-runtime-fit}) at the extrapolated $\chimin$,
selecting an anchor $q$ close to the target whose fit lies in the
$\chi$-bound regime and rescaling by the two-qubit gate count
$G(q, t) / G(q_{\rm anchor}, t)$ when the anchor lies at lower $q$.
The rescaling matches gate-count differences at fixed $t$ and is
consistent to $\sim 20\%$ with direct measurements at low $q$.  We
use the wall-clock time of the full simulation as the target
quantity, without splitting off the per-branch parallelization gain
that our multi-GPU implementation can exploit; that gain is roughly
a factor of two and would only reduce the reported runtimes.

The same fitting procedure applied to per-branch memory produces the
required per-run memory footprint.  We report two quantities.
\emph{State memory} is the persistent MPS tensors after evolution,
which scales as $\chi^{p_{\rm state}}$ with $p_{\rm state}$ ranging
from $\sim 1.4$ at low $q$ (where the sector dimension bounds the
effective bond) to $\sim 2.5$ at high $q$.  It sets the minimum
memory any faithful classical implementation must hold.
\emph{Peak memory} additionally includes transient SVD workspace
during gate application, and on our multi-GPU runs the peak-to-state
ratio is $\sim 8 \times$ (each of the four GPUs incurs its own
transient during evolution).  For the extrapolation we enforce
peak $\geq$ state as a physical constraint.

At the hardware target these give
\begin{align}
    \tau(q_{\rm hw}, t_{\rm hw})
        \;&\approx\; 50\text{ years},
        &&\text{(two-step $\chimin$)} \\
    \tau(q_{\rm hw}, t_{\rm hw})
        \;&\approx\; 1300\text{ years},
        &&\text{(one-step $\chimin$)}
\end{align}
per single OTOC value, with state memory $\sim 3$~ZB in both cases
(the memory is dominated by $\chimin^{2} N$ at this scale and the
peak-to-state ratio is close to unity in the extrapolation).  The
runtime and memory models were fitted to dilute-side runs and have not
been refitted at late $q$, so for the late side we quote bond
dimensions only.

\subsection{Sub-exponential growth and the geometric ceiling}
\label{app:tns-plateau}

The extrapolations above assume that the log-linear growth observed
at moderate $q$ and $t$ extends unchanged to the hardware target.
Two effects can invalidate this assumption at large $q$ or $t$.
First, the entanglement entropy carried by a single bond is bounded
above by $\log \chi$, and both $q$ and $t$ set the entanglement that
the state can generate, so $\chimin$ must eventually plateau in both
directions.  Second, the tree topology on which we transpile the
circuit imposes a hard geometric ceiling: any state on our tree can
be represented exactly at bond dimension no larger than
$\chi \le 2^{21} \approx 2 \times 10^{6}$ for $N = 64$, since the
bond nearest to the root separates the tree into a subtree of
$21 = \lfloor N/3 \rfloor$ qubits and the remaining $43$.

\begin{figure}[t]
    \centering
    \includegraphics[width=\linewidth]{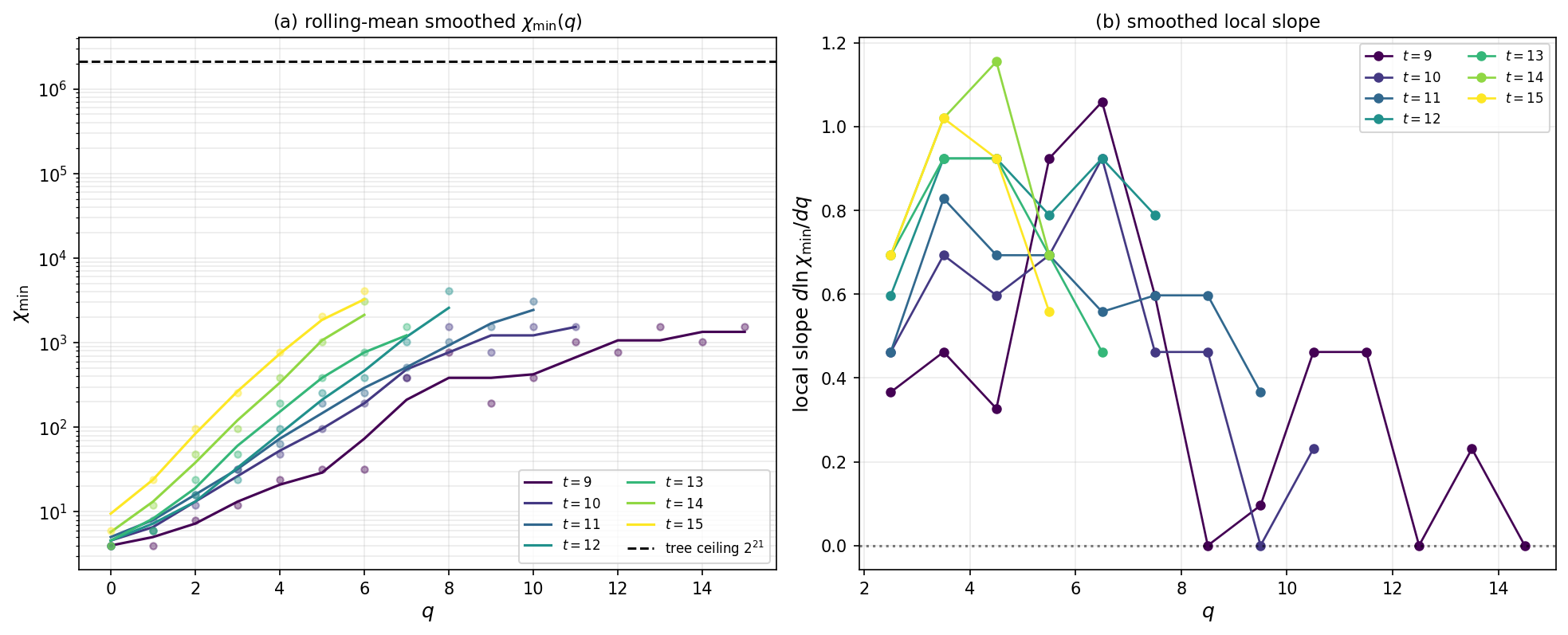}
    \caption{Onset of sub-exponential growth in $\chimin(q)$.
    (a) Measured $\chimin$ (faint circles) with a rolling-mean smooth
    (solid lines) at each depth, compared to the tree-geometry
    ceiling $2^{21}$.  (b) Local slope of the smoothed
    $\ln \chimin$ between adjacent $q$ values.  At $t = 9, 10$ the
    slope falls toward zero beyond $q \approx 8$--$9$, marking the
    exit from the exponential regime; at deeper $t$ the accessible
    $q$ range ends before the onset is reached.}
    \label{fig:app-plateau}
\end{figure}

To probe the onset of sub-exponential growth empirically we compute
a rolling-window local slope of $\ln \chimin$ as a function of $q$
at each $t$, shown in Fig.~\ref{fig:app-plateau}.  We identify the
``exponential regime'' as the range where the local slope stays
close to its low-$q$ value.  At the shallowest depths in our dataset
($t = 9, 10$) the local slope begins to fall around
$q \approx 8$--$9$; at $t \geq 11$ we do not have data at high
enough $q$ to observe the onset directly.  If we extrapolate the two
shallow-depth onset values linearly to $t = 14$, we get a rough
estimate of $q^{*}(t = 14) \approx 13$--$14$; the value of $\chimin$
at this onset extrapolates to $\sim 10^5$ if the crossover is sharp,
and higher if it is gradual.

The upshot is that our two extrapolations of
$\chimin(q_{\rm hw}, t_{\rm hw})$ are consistent with the geometric
ceiling to within a factor of a few.  Whether the true value is
closer to the ceiling or to $\sim 10^5$ can only be settled by
extending the dataset further into the sub-exponential regime, which
requires simulations at $q \ge 12$ and $t \ge 12$ at
$\chi \gtrsim 10^4$.  We view the extrapolated cost as an upper
bound in this sense: even at the ceiling, the wall-clock and memory
requirements of a converged simulation at
$(q_{\rm hw}, t_{\rm hw})$ remain well beyond current classical
capabilities.  The same caveats apply on the late side, where we have
not observed the onset of sub-exponential growth in $h$ at $t = 14$,
since only $h \le 5$ converges there.  Late-side values above the
ceiling, such as the one at $q = 44$, indicate saturation at the
ceiling and not a larger requirement, while the value at the
advantage instance $q = 50$ lies just below it.

\section{Exact tensor-network contraction: cost estimation}
\label{app:exact-tn}

This appendix describes the exact-contraction cost estimation used
for the main-text results of Section~\ref{sec:classical-exact-tn}.
For every circuit in our grid we build the full OTOC tensor network
of Eq.~\eqref{eq:otoc_def} and use cotengra~\cite{Gray_2021} to find
a low-cost contraction plan.  The cost of the resulting plan (both
floating-point operations and peak intermediate size) is reported
directly, without performing the contraction.  We consider two
operating points corresponding to different memory constraints,
following the approach of Ref.~\cite{Abanin2025}: an
\emph{unconstrained} search that ignores memory, and a
\emph{node-sliced} search in which the contraction is sliced until
every intermediate tensor fits within the memory of a single large
compute node.  We report the full $(q, t)$ cost grids on both sides
of the charge range, $q = 0$--$20$ and
$q \in \{44, 48, 50, 52, 56, 60, 62\}$, computed with the same
settings on the same circuit realization, so the classical hardness
of each cell in the paper's parameter window can be read off.

\subsection{Overview}
\label{app:exact-tn-overview}

\begin{figure}[!htbp]
    \centering
    \includegraphics[width=\linewidth]{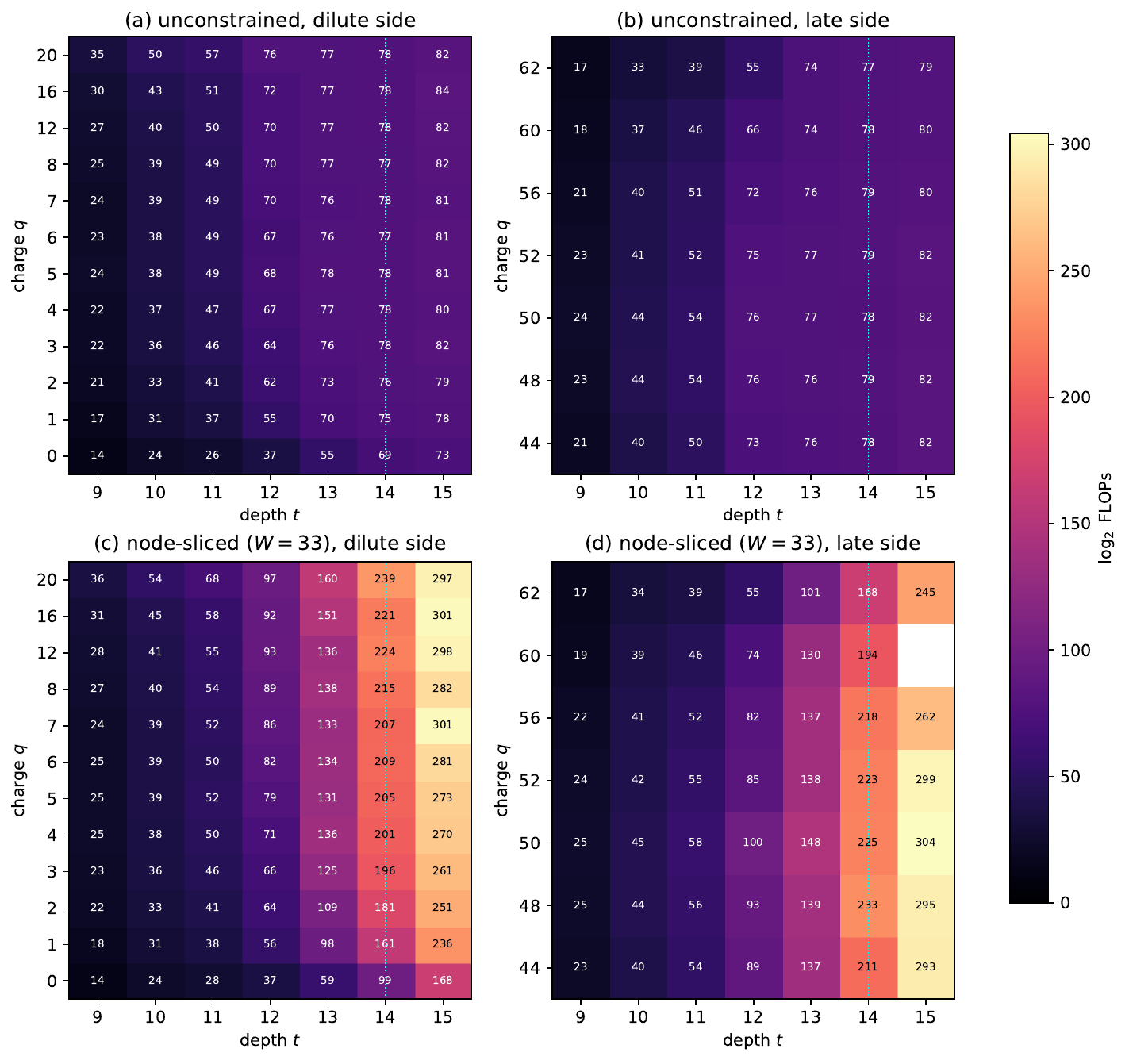}
    \caption{Estimated $\log_2$ FLOPs cost of exactly contracting the
    OTOC tensor network across the $(q, t)$ grid, for the
    unconstrained (a,b) and node-sliced (c,d) contraction plans, on
    the dilute side (a,c; $q \le 20$) and the late side (b,d;
    $q = 44$--$62$).  The unconstrained cost depends only weakly on
    $q$ at fixed $t$ on either side, while the node-sliced cost grows
    super-exponentially with depth once the unconstrained plan no
    longer fits on a single node ($t \gtrsim 12$).  The blank cell
    ($q = 60$, $t = 15$) was not computed.  Dotted: hardware depth
    $t = 14$.}
    \label{fig:exact-tn-heatmaps}
\end{figure}

\begin{figure}[!htbp]
    \centering
    \includegraphics[width=\linewidth]{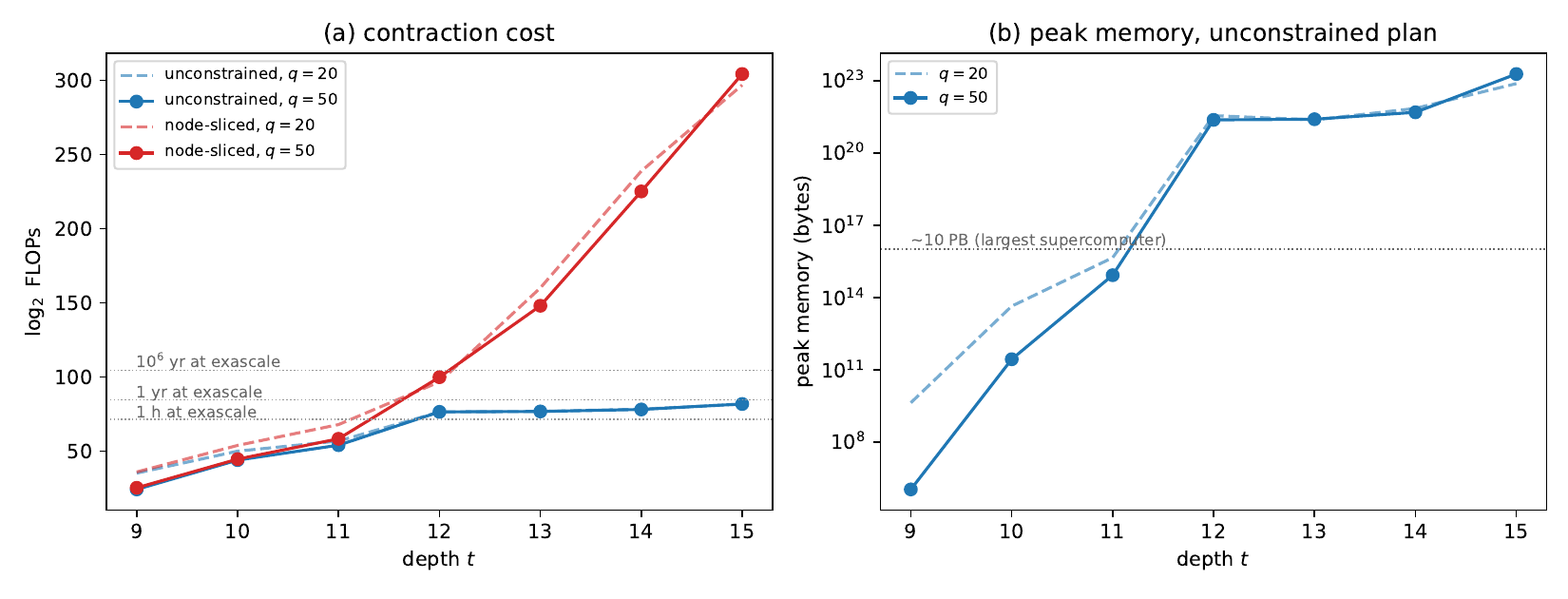}
    \caption{Cost of exactly contracting the OTOC tensor network at the
    advantage instance $q = 50$ (solid) as a function of depth,
    estimated with cotengra~\cite{Gray_2021}, with $q = 20$ (dashed)
    for comparison.  (a) FLOPs cost of the unconstrained and
    node-sliced contraction plans, with exascale
    ($10^{18}$~FLOPs$/$s) reference lines.  The two agree while the
    unconstrained plan fits on a single node ($t \le 11$); beyond
    that the sliced cost grows super-exponentially in depth.
    (b) Peak intermediate memory of the unconstrained plan, which
    crosses the total memory of the largest existing supercomputer
    between $t = 11$ and $t = 12$.}
    \label{fig:exact-tn-frontier}
\end{figure}

Figure~\ref{fig:exact-tn-frontier} shows both estimates at the
advantage instance $q = 50$ and at $q = 20$ as a function of depth,
and Fig.~\ref{fig:exact-tn-heatmaps} shows the full $(q, t)$ grids.
At the hardware depth $t = 14$ the unconstrained optimum requires
$2^{78} \approx 3 \times 10^{23}$ FLOPs at both charges, only a few
days on a hypothetical exascale ($10^{18}$~FLOPs$/$s) machine.  Its
largest intermediate tensor, however, holds $2^{68}$ complex-double
elements, i.e.\ $2^{68} \times 16$ bytes $\approx 5 \times 10^{21}$
bytes of peak memory, roughly a million times the memory of the
largest existing supercomputer.  The node-sliced cost grows to
$2^{225} \approx 6 \times 10^{67}$ FLOPs at $q = 50$ and
$2^{239} \approx 10^{72}$ FLOPs at $q = 20$, or roughly $10^{42}$ and
$10^{46}$ years at exascale.  Exact contraction is therefore blocked
at $t = 14$ twice: by memory along the optimal path, and by time
along any memory-feasible path.  The depth-dependence of this
obstruction is sharp: at $t \le 11$ the sliced cost stays below
$2^{70} \approx 10^{21}$ FLOPs for every charge on either side (about
twenty minutes at exascale), so exact evaluation is genuinely
feasible there, while between $t = 12$ and $t = 14$ the sliced cost
sweeps from $2^{100}$ to $2^{225}$ at $q = 50$ (from $2^{97}$ to
$2^{239}$ at $q = 20$), through and far past the edge of feasibility.

\subsection{Contraction-tree search settings}
\label{app:exact-tn-method}

Each network is first simplified using cotengra's
\texttt{full\_simplify} preprocessing with the sequence
\texttt{ADCRSL}, which exploits both the network connectivity and
the structure of the individual tensors; we refer the reader to
Ref.~\cite{Gray_2021} for details.  The contraction-tree search uses
the \texttt{kahypar} hypergraph partitioning driver followed
by subtree reconfiguration (subtree size $8$), with the combined
\texttt{combo} objective that penalizes both the total
floating-point cost and the size of the largest intermediate
tensor.  Each optimization runs until the best-cost trial has not
improved for 128 iterations, capped at 30{,}000 total trials.

The two profiles differ only in a constraint added to the search.
The \emph{unconstrained} profile places no bound on the size of any
intermediate.  The \emph{node-sliced} profile constrains the largest
intermediate to at most $2^{35}$ complex-double elements
($\sim 500$~GB, the memory of a single large compute node of the
Frontier system), with subtree reconfiguration targeted at $2^{33}$
elements; when the unconstrained optimum exceeds the bound, cotengra
slices the contraction until every piece fits, at a
super-exponential FLOPs cost in the network depth.

\subsection{Unconstrained optimum: FLOPs vs.\ memory tradeoff}
\label{app:exact-tn-unconstrained}

Figure~\ref{fig:exact-tn-heatmaps}(a,b) reports the log-scale FLOPs
cost of the unconstrained optimum across the $(q, t)$ grid.  The cost
grows smoothly and only weakly with $q$ at fixed $t$: at $t = 14$ the
cost sits at $2^{78 \pm 1}$ FLOPs for every $q$ from $0$ to $20$, and
between $2^{76.7}$ and $2^{78.7}$ for $q = 44$--$62$, with $2^{78.1}$
at the advantage instance $q = 50$.  This weak $q$-dependence reflects the
fact that the network structure at fixed $t$ is largely independent
of the initial charge; the residual variation comes from the
light-cone cancellations at the start of the operator string, whose
extent depends on the charge placement and mildly changes the gate
count entering the network.

The bottleneck of the unconstrained profile is not raw FLOPs but
peak memory.  At $t = 14$, at both $q = 20$ and $q = 50$, the
largest intermediate tensor holds $2^{68}$ complex-double elements, i.e.\
$2^{68} \times 16$ bytes $= 2^{72}$ bytes
$\approx 5 \times 10^{21}$ bytes.  Peak memory scales sharply with
$t$ (Fig.~\ref{fig:exact-tn-frontier}(b)): at $q = 20$ it grows from
$4$~GB at $t = 9$ (single-GPU feasible) to $\sim 10^{4}$~GB at
$t = 10$, $\sim 10^{6}$~GB at $t = 11$, and $\sim 10^{12}$~GB at
$t = 12$, already millions of times larger than any single machine;
at $q = 50$ the same steps read $\sim 1$~MB, $\sim 300$~GB,
$\sim 10^{6}$~GB and $\sim 10^{12}$~GB.  From $t = 12$ onward the
unconstrained profile is memory-blocked for every $q \ge 12$ and for
every late charge examined.

\subsection{Node-sliced profile: enforcing single-node memory}
\label{app:exact-tn-sliced}

Figure~\ref{fig:exact-tn-heatmaps}(c,d) reports the log-scale FLOPs
cost with the single-node memory constraint.  Where the
unconstrained optimum already fits in a node (the shallow-depth
cells), the two profiles agree.  Elsewhere the sliced cost grows
sharply above the unconstrained cost, and the gap widens rapidly
with $t$.  At $q = 20$ the sliced FLOPs cost grows from $2^{97}$ at
$t = 12$ to $2^{160}$ at $t = 13$ and $2^{239}$ at $t = 14$; at the
advantage instance $q = 50$ it grows from $2^{100}$ at $t = 12$ to
$2^{148}$ at $t = 13$ and $2^{225}$ at $t = 14$.  At $t = 14$ the
late-side values span $2^{211}$--$2^{233}$ for $q = 44$--$56$ and
fall to $2^{194}$ and $2^{168}$ only at $q = 60$ and $62$.  Both
$(q, t) = (20, 14)$ and $(50, 14)$ are comfortably inside the regime
where slicing costs dominate.

\subsection{Wall-clock conversion and hardware tiers}
\label{app:exact-tn-wall-clock}

We convert FLOPs cost to wall-clock time using representative
sustained rates of $5 \times 10^{13}$ FLOPs$/$s for a single H100
GPU and $10^{18}$ FLOPs$/$s for a full exascale machine.  These are
order-of-magnitude conversions and should be interpreted with the
usual caveats: the reported FLOPs count is a theoretical lower
bound, and real contractions incur additional overhead for memory
access and communication.

At the hardware target $(q, t) = (20, 14)$ the unconstrained
$2^{78} \approx 3 \times 10^{23}$ FLOPs correspond to roughly $200$
years on a single H100 or a few days at exascale.  The peak memory
of $\approx 5 \times 10^{21}$ bytes rules both out.  With
node-sliced FLOPs of $2^{239} \approx 10^{72}$, the same target
requires roughly $10^{50}$ H100-years or $10^{46}$ exascale-years,
both effectively unbounded.  The classical simulation cost is
therefore blocked at $(q, t) = (20, 14)$ by memory along the optimal
FLOPs path and by time along any memory-feasible path.  The same holds
at the advantage instance $(q, t) = (50, 14)$, which has the same
unconstrained cost and peak memory, and whose node-sliced
$2^{225} \approx 6 \times 10^{67}$ FLOPs correspond to roughly
$10^{46}$ H100-years or $10^{42}$ exascale-years.

\subsection{Depth-frontier structure}
\label{app:exact-tn-depth-frontier}

The depth-dependence of the classical-hardness frontier is sharp
enough to define a boundary in the $(q, t)$ plane between feasible
and infeasible cells.  Charges within four sites of either edge,
$q \le 4$ or $q \ge N - 4$, are not a meaningful test of exact
contraction: the echo circuit there visits sectors of dimension at
most $\binom{64}{6} \approx 7.5 \times 10^{7}$, about a gigabyte, and
an exact charge-sector state-vector simulation is routine (our sector
simulator reaches $q \le 6$ and $q \ge 56$,
Section~\ref{sec:quantum_sim}).  We therefore read the frontier off
the non-trivial charges $4 < q < N - 4$ in
Fig.~\ref{fig:exact-tn-heatmaps}(c,d).  For $t \le 11$ every
non-trivial charge contracts in at most minutes at exascale.  One
cycle later, at $t = 12$, the cheapest one already needs about five
days per OTOC value ($2^{79}$ FLOPs at $q = 5$), and from $t = 13$
on the cost lies beyond any practical runtime on both sides of the
charge range.  For every non-trivial charge we examined, exact
contraction therefore turns from feasible to impractical within a
single cycle, between $t = 11$ and $t = 12$, well short of the
hardware depth $t = 14$.  This sharp transition mirrors the analogous
frontier in the TNS simulation of Section~\ref{sec:classical-tns}:
both classical methods encounter their onset of infeasibility in the
same narrow window of circuit depth, corresponding to the physical
scale on which the OTOC operator's support saturates a substantial
fraction of the tree.

\let\section\oldsection

\end{document}